\UseRawInputEncoding
\documentclass[superscriptaddress, twocolumn, amsmath, amssymb, aps,pra, notitlepage,longbibliography]{revtex4-1}
\usepackage{graphicx,graphics,epsfig,subfigure,times,bm,bbm,amssymb,amsmath,amsfonts,amsthm,mathrsfs,MnSymbol,physics}
\usepackage[matrix,frame,arrow]{xypic}
\usepackage[normalem]{ulem}
\usepackage{slashed}
\usepackage{dcolumn}
\usepackage{color}
\usepackage[usenames,dvipsnames,svgnames,table]{xcolor}
\usepackage[english]{babel}
\usepackage{verbatim}
\definecolor{darkblue}{rgb}{0.0,0.0,0.3}
\usepackage[colorlinks=true,
            linkcolor=red,
            urlcolor= darkblue,
            citecolor=blue]{hyperref}

\newcommand{\bea}{\begin{eqnarray}}
\newcommand{\eea}{\end{eqnarray}}

\begin{document}

\title{Wigner entropy production in Gaussian continuous-variable systems: Geometric decomposition and relaxation time bound}

\author{Hao Xu}
\altaffiliation{These authors contributed equally to this work.}
\affiliation{Department of Physics, Institute for Quantum Science and Technology, Shanghai Key Laboratory of High Temperature Superconductors, International Center of Quantum and Molecular Structures, Shanghai University, Shanghai, 200444, China}
\author{Ziyu Xie}
\altaffiliation{These authors contributed equally to this work.}
\affiliation{Department of Physics, Institute for Quantum Science and Technology, Shanghai Key Laboratory of High Temperature Superconductors, International Center of Quantum and Molecular Structures, Shanghai University, Shanghai, 200444, China}
\author{Junjie Liu}
\email{jj\_liu@shu.edu.cn}
\affiliation{Department of Physics, Institute for Quantum Science and Technology, Shanghai Key Laboratory of High Temperature Superconductors, International Center of Quantum and Molecular Structures, Shanghai University, Shanghai, 200444, China}

\begin{abstract}
Although the dynamics of Gaussian systems is fully determined by the first-order and second-order moments, how each moment contributes to the overall entropy production has remained unclear. We show that the Wigner entropy production, a phase-space measure of irreversibility for Gaussian continuous-variable systems, decomposes into two terms that depend separately on the first-order and second-order moments and have clear geometric interpretations. Specifically, the first-moment term captures the displacement of the center of the Wigner function during the evolution, whereas the second-moment term captures its deformation. Both contributions are nonnegative and decay monotonically, yielding a geometric decomposition of the Wigner entropy production. Moreover, using the monotonic decay of these two contributions, we introduce the mean relaxation times of the two channels to characterize the relaxation timescales of the corresponding Gaussian relaxation dynamics. We further derive upper and lower bounds on the mean relaxation times of the two channels. These bounds connect the relaxation timescales to diffusion and steady-state fluctuations. We illustrate these results in three representative models. Our findings provide a geometric description of Gaussian relaxation and relate its irreversible character to the displacement and deformation processes in the phase space.
\end{abstract}

\date{\today}

\maketitle

\section{Introduction}
Gaussian continuous-variable quantum systems provide a versatile framework for quantum science and technology~\cite{Weedbrook.RMP.12,Braunstein.RMP.05,Adesso.OSID.14,Serafini.QCV.17,Uola.RMP.20}. Their preparation, manipulation, and characterization using established optical techniques make them attractive for quantum communication, quantum sensing, and quantum information processing~\cite{Weedbrook.RMP.12,Braunstein.RMP.05,Huang.PRA.18,Qi.PRA.18,Hajomer.LSA.24,Pan.Optica.25}. Representative applications include continuous-variable quantum key distribution, the generation of squeezed and entangled states, and the preparation of large-scale Gaussian cluster states for measurement-based processing~\cite{Navascu.PRL.06,Zhan.PRL.26,Huang.PRApplied.21,Grosshans.PRL.02,Weedbrook.PRL.04,Weedbrook.RMP.12,Gehring.NC.15,Walk.Optica.16,Hajomer.PRL.25,Madsen.Nature.21,Jia.Nature.25,Nielsen.npj.25,Mahmoud.Science.25,Longhi.OptLett.25,Millican.PRL.25}. Despite their diversity, these applications all involve finite-time evolution in the presence of environmental noise and dissipation. Relaxation toward a stationary state is therefore a generic form of such finite-time processes, and studying it is of fundamental importance~\cite{Zhu.PRL.18,Goyal.PRA.10,Liu.PRL.24}.

Understanding finite-time Gaussian relaxation requires characterizing the irreversibility associated with environmental noise and dissipation. The total entropy production provides a thermodynamic measure of irreversibility~\cite{Spohn.JMP.78,Landi.RMP.21}. For Gaussian continuous-variable quantum systems, Wigner entropy production, built upon the Wigner relative entropy of the evolving Wigner function with respect to its stationary reference, provides a phase-space framework for quantifying the total entropy production of these irreversible processes~\cite{Santos.PRL.17}. This formulation accommodates thermal and squeezed reservoirs and remains well defined in the zero-temperature limit, avoiding the divergences that can arise in entropy-production rates based on the von Neumann entropy~\cite{Santos.PRL.17}. Consequently, this framework has found applications across several areas of continuous-variable nonequilibrium physics. In bosonic systems coupled to squeezed reservoirs, it characterizes entropy production and entropy flux beyond the description provided by energy exchange with a thermal bath~\cite{Santos.PRL.17}. In networks of coupled harmonic oscillators, Wigner entropy production connects stationary heat currents to the irreversible cost of transport and distinguishes the scaling behavior of ballistic and diffusive regimes~\cite{malouf.PRA.19}. Its extension to continuously monitored Gaussian systems incorporates measurement backaction and information gain into the entropy balance, yielding refined second-law relations for harmonic and optical parametric oscillators~\cite{belenchia.npj.20}. The experimental assessment of entropy production in a continuously measured mechanical resonator further demonstrates its relevance to accessible quantum platforms~\cite{rossi.PRL.20}.

\begin{figure}[bth!]
\centering
\includegraphics[width=0.85\columnwidth]{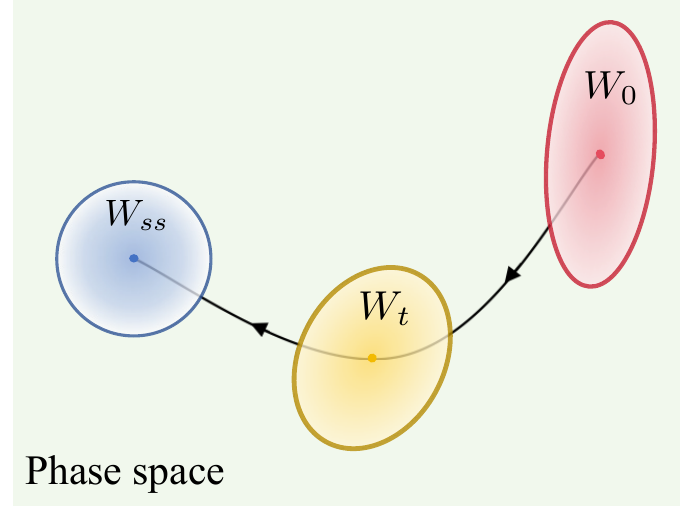} 
\caption{As Gaussian Wigner functions $W_t$ evolve irreversibly to the stationary form $W_{ss}$, the typical dynamics manifest geometrically through both a deformation of the covariance ellipsoid and a shift of the centroid. Crucially, we show that the Wigner relative entropy between $W_t$ and $W_{ss}$--a measure of irreversibility--splits additively into two independent terms, each arising uniquely from one of these geometric transformations.}
\protect\label{fig:Dynamics}
\end{figure}

These developments motivate a closer examination of the geometric origin of irreversibility in Gaussian relaxation. Under Gaussian-preserving dynamics, a Gaussian state is fully specified by its first-order moment and covariance matrix (second-order moment)~\cite{Serafini.QCV.17}. In phase space, their evolution manifests as a displacement of the center of the Wigner function and a deformation of its covariance profile (see Fig.~\ref{fig:Dynamics} for a sketch). Recent studies of quantum speed limits~\cite{Poggi.PRXQ.21}, ergotropy~\cite{Goold.PRL.25}, and quantum Fisher information~\cite{Atmadev.26.A} in Gaussian systems have identified distinct contributions associated with the first-order and second-order moments. This naturally raises the question of whether the Wigner entropy production can likewise be decomposed into contributions from these two geometric processes, how each process contributes to entropy production, and how the two together determine the relaxation timescale.

In this work, we address these questions for generic multimode Gaussian continuous-variable systems undergoing Markovian dissipative dynamics. We decompose the Wigner relative entropy into nonnegative contributions governed by the first-order and second-order moments, respectively. We show that these two contributions capture exactly the displacement of the center of the Wigner function and the deformation of its covariance profile, respectively, and thus admit clear geometric interpretations. We further prove that both contributions decrease monotonically, yielding two separately nonnegative contributions to the Wigner entropy production rate associated with relaxation. Hence, we demonstrate that the evolution of the first-order and second-order moments indeed constitutes two independent channels through which irreversibility is induced in Gaussian relaxation processes. From their monotonicity, we introduce mean relaxation times based on the instantaneous decay rates of both channels. We derive general upper and lower bounds on the instantaneous decay rates and mean relaxation times of the two channels. These bounds connect the relaxation timescales to diffusion and steady-state fluctuations. We illustrate the general results in both single-mode and two-mode Gaussian systems immersed in either vacuum or thermal environments. Our findings provide a geometric understanding of irreversible Gaussian relaxation processes.

The remainder of this paper is organized as follows. Sec.~\ref{sec:setting} introduces the setting, essential equations, and definitions, including the quantum Lindblad master equation, the moment equations, the Wigner function, and the Wigner relative entropy. Sec.~\ref{sec:geo} presents a decomposition of the Wigner relative entropy with a geometric interpretation in whitened phase space, proves that its two contributions decay monotonically and independently, and extends this decomposition to the Wigner entropy production rate. Sec.~\ref{sec:bound} introduces mean relaxation times that characterize the timescale of the irreversible process and establishes upper and lower bounds on them. Sec.~\ref{sec:example} illustrates our results with three representative examples. Finally, Sec.~\ref{sec:conclusion} summarizes our findings. Detailed derivations are provided in the appendices.

\section{Setting}\label{sec:setting}
In this section, we present the preliminaries on Gaussian continuous-variable systems and summarize the notation and terminology used in the subsequent sections.

\subsection{Equation of motion}
We consider a generic quantum Gaussian continuous-variable system with $N$ bosonic modes. Its density matrix $\hat{\rho}_t$ evolves under the quantum Lindblad master equation~\cite{Breuer.02.NULL} (we set $k_B=1$ and $\hbar=1$ hereafter),
\begin{equation}\label{eq:lindblad}
    \frac{d\hat{\rho}_t}{dt}~=~-i[\hat{H}, \hat{\rho}_t] + \sum_\alpha \mathcal{D}[\hat{L}_\alpha]\hat{\rho}_t,
\end{equation}
where $\hat{H}$ is the system Hamiltonian and the dissipator is defined as $\mathcal{D}[\hat{L}]\hat{\rho}_t = \hat{L}\hat{\rho}_t \hat{L}^\dagger - \{\hat{L}^\dagger \hat{L}, \hat{\rho}_t\}/2$ for jump operators $\hat{L}_\alpha$, with $\{\hat{X},\hat{Y}\}= \hat{X}\hat{Y} + \hat{Y}\hat{X}$. For bosonic systems, we collect the quadratures into the vector $\hat{\bm{r}}\equiv[\hat{x}_1,\hat{p}_1,\dots,\hat{x}_N,\hat{p}_N]^T$, where $\hat{x}_k$ and $\hat{p}_k$ are the position and momentum operators of the $k$-th bosonic mode \cite{Weedbrook.RMP.12, Santos.PRL.17,Goold.PRL.25, Zhao.NC.25, Mele.NP.25,Feldman.PRXQ.26}. These operators satisfy the commutation relation $[\hat{r}_m,\hat{r}_n]=i\Omega_{mn}$, where $\hat r_m$ is the $m$th component of $\hat{\bm r}$ and $\Omega_{mn}$ are the elements of the symplectic matrix~\cite{Zhou.PRB.21}
\begin{equation}\label{eq:sym_m}
\Omega~=~\bigoplus_{k=1}^N \begin{pmatrix}0&1\\-1&0\end{pmatrix}.
\end{equation}
For Gaussian systems, the Hamiltonian is quadratic and the jump operators are linear in the quadratures, $\hat{H}=\hat{\bm{r}}^T G\, \hat{\bm{r}}/2$ and $\hat{L}_\alpha=\bm{l}_\alpha^T \hat{\bm{r}}$~\cite{Koga.PRA.12, Rudnicki.PRA.18, Linowski.PRA.22}, where $G\in\mathbb{R}^{2N\times2N}$ is real and symmetric and $\bm{l}_\alpha\in\mathbb{C}^{2N}$ are complex vectors. Such dynamics preserves the Gaussianity of the state.

\subsection{Moments and conserved quantity}
A Gaussian state is fully characterized by its time-dependent first-order moment $\bm{\mu}_t\equiv\langle\hat{\bm{r}}\rangle$ and covariance matrix (second-order moment) $\Sigma_t$ with elements
\begin{equation}\label{eq:covdef}
(\Sigma_t)_{mn}\equiv\frac{1}{2}\langle\{\hat{r}_m,\hat{r}_n\}\rangle-\langle\hat{r}_m\rangle\langle\hat{r}_n\rangle,
\end{equation}
where $\langle \hat{X} \rangle \equiv \mathrm{Tr}(\hat{\rho}_t \hat{X})$ and $\Sigma_t$ is a $2N\times2N$ real symmetric matrix. For the master equation of Eq.~\eqref{eq:lindblad}, the two moments obey the equations of motion~\cite{Chiara.NJP.18, Mancini.PRA.07,Genoni.CP.16}
\begin{align}\label{eq:moments}
 \frac{d \bm{\mu}_t}{dt} &~=~ A\bm{\mu}_t,\nonumber\\ 
 \frac{d \Sigma_t}{dt} &~=~ A\Sigma_t + \Sigma_t A^T + D,
\end{align}
where
\begin{equation}\label{eq:AD}
A = \Omega\left[G + \sum_\alpha\mathrm{Im}\left(\bm{l}_\alpha^* \bm{l}_\alpha^T\right)\right],\quad
D = \sum_\alpha \Omega\,\mathrm{Re}\left(\bm{l}_\alpha^* \bm{l}_\alpha^T\right)\Omega^{T}
\end{equation}
are the drift and diffusion matrices, respectively, with $\mathrm{Re}(\cdot)$ and $\mathrm{Im}(\cdot)$ denoting real and imaginary parts. The diffusion matrix is symmetric and positive semidefinite, namely, $D=D^T\ge0$. In the absence of dissipation, all jump operators vanish, $\bm{l}_\alpha=0$, and consequently $D=0$, so that the dynamics reduces to that of a closed quantum system. Here we focus on dissipative Gaussian dynamics, for which $D>0$. Being a covariance matrix of a Gaussian quantum state, $\Sigma_t$ obeys the uncertainty principle~\cite{Weedbrook.RMP.12,Braunstein.RMP.05}
\begin{equation}\label{eq:uncertainty}
\Sigma_t+\frac{i}{2}\Omega~\ge~0,
\end{equation}
which is the matrix form of the Robertson-Schr\"odinger relation.

When the drift matrix $A$ is Hurwitz stable as considered here, all its eigenvalues have negative real parts, and the system relaxes to a unique Gaussian steady state in the long-time limit~\cite{Koga.PRA.12}. This steady state is entirely determined by $A$ and $D$ and is independent of the initial condition. At steady state, the first-order moment vanishes, $\bm{\mu}_{ss}=0$, and the covariance matrix $\Sigma_{ss}$ is the unique positive-definite solution of the Lyapunov equation
\begin{equation}\label{eq:stationarity}
A\Sigma_{ss} + \Sigma_{ss} A^T + D~=~0.
\end{equation}
Interestingly, provided $\Sigma_0-\Sigma_{ss}$ is invertible, this relation implies the existence of a conserved quantity (see Appendix~\ref{app:proof_CQ} for a detailed derivation),
\begin{equation}\label{eq:Qdef}
    \mathcal{Q} ~\equiv~ (\bm{\mu}_t - \bm{\mu}_{ss})^T\left(\Sigma_t - \Sigma_{ss}\right)^{-1}(\bm{\mu}_t - \bm{\mu}_{ss}),
\end{equation}
which remains constant along the dynamics. This reveals the interplay between the first-order and second-order moments in Gaussian relaxation dynamics, even though their equations of motion are decoupled. 


\subsection{Wigner entropy production}
To pursue a decomposition of irreversibility into contributions from the first- and second-order moments, we employ the Wigner function of quantum states~\cite{Wigner.PR.32} (see Fig.~\ref{fig:Dynamics}). For a time-dependent Gaussian state, the Wigner function is Gaussian and takes the form~\cite{Weedbrook.RMP.12}
\begin{equation}\label{eq:Wigner}
W_t(\bm{r})~=~\frac{1}{(2\pi)^N\sqrt{\det(\Sigma_t)}}\exp\left[-\frac{1}{2}(\bm{r}-\bm{\mu}_t)^{T}\Sigma_t^{-1}(\bm{r}-\bm{\mu}_t)\right],
\end{equation}
where $\bm{r}=(x_1,p_1,\dots,x_N,p_N)^T$ denotes the phase-space coordinate vector and $\mathrm{det}(\cdot)$ denotes the matrix determinant. This distribution is strictly positive for all finite $\bm r$, and normalized as $\int_{\mathbb{R}^{2N}} d^{2N}\bm{r}\, W_t(\bm{r})=1$. Hence, it can be treated as a genuine probability density on phase space.

In the steady state, Eq.~\eqref{eq:Wigner} reduces to $W_{ss}(\bm{r})$ with $\bm{\mu}_{ss}=0$ and a positive-definite covariance matrix $\Sigma_{ss}$. To quantify the deviation from the steady state, we use the Wigner relative entropy between $W_t$ and $W_{ss}$~\cite{Adesso.PRL.12, Santos.PRL.17, Goold.PRL.25},
\begin{equation}\label{eq:WRE_def}
\mathcal{K}_W\left[W_t\|W_{ss}\right]~\equiv~\int_{\mathbb{R}^{2N}} W_t(\bm{r})\ln\frac{W_t(\bm{r})}{W_{ss}(\bm{r})} d^{2N}\bm{r},
\end{equation}
which is a phase-space generalization of the Kullback-Leibler divergence to probability distributions~\cite{Nielsen.SBH.09}. For later convenience, we denote $\mathcal{K}_W(t)\equiv \mathcal{K}_W\left[W_t\|W_{ss}\right]$. Since $W_t(\bm{r})>0$, the logarithm is defined everywhere and $\mathcal{K}_W(t)\ge0$, with $\mathcal{K}_W(t)=0$ if and only if $W_t=W_{ss}$.

$\mathcal{K}_W$ tracks the relaxation of an arbitrary initial Gaussian state toward the steady state. Since this relaxation is irreversible for an open system, the second law of thermodynamics requires positive entropy production. The negative time derivative of $\mathcal{K}_W$ is always nonnegative, and it was identified in Ref.~\cite{Santos.PRL.17} as a measure of the entropy-production rate, which defines the Wigner entropy production rate,
\begin{equation}\label{eq:PiW_def}
    \Pi_W~\equiv~-\frac{d}{dt}\mathcal{K}_W(t)~\ge~0,
\end{equation}
and vanishes only at the steady state. Accordingly, the decay of the Wigner relative entropy itself provides a measure of entropy production. To clarify how the first- and second-order moments contribute to the entropy production of Gaussian dissipative processes, we focus on the Wigner relative entropy and the Wigner entropy production rate as the quantities of interest in this work.

\section{Geometric decomposition of Wigner entropy production}\label{sec:geo}
In this section, we establish a geometric decomposition of the Wigner entropy production. We first show that the Wigner relative entropy separates exactly into two contributions governed by the first- and second-order moments, respectively, and clarify their geometric interpretations. We then prove that both contributions decay monotonically during relaxation, which allows us to promote the decomposition from the relative entropy itself to the Wigner entropy production rate and thereby identify two independent channels of irreversibility. Finally, we extend the decomposition to linearly driven Gaussian continuous-variable systems.

\subsection{Decomposition of the Wigner relative entropy}
As our first main result, we show that the Wigner relative entropy admits the following decomposition (see Appendix~\ref{app:WRE} for a detailed derivation)
\begin{equation}\label{eq:decomposition}
\mathcal{K}_W(t)=\frac{1}{2}\left[\mathcal{M}_t+\Phi_t\right],
\end{equation}
where
\begin{equation}\label{eq:Mdef}
\mathcal{M}_t~\equiv~\bm{\mu}_t^T\Sigma_{ss}^{-1}\bm{\mu}_t
\end{equation}
is a term whose dynamics is governed entirely by the first-order moment $\bm{\mu}_t$, and
\begin{equation}\label{eq:Phidef}
\Phi_t~\equiv~\mathrm{Tr}\left(\Sigma_{ss}^{-1}\Sigma_t\right)-\ln\det\left(\Sigma_{ss}^{-1}\Sigma_t\right)-2N
\end{equation}
is a term whose dynamics is induced purely by the second-order moment $\Sigma_t$. Both terms vanish at the steady state, where $\bm{\mu}_{ss}=0$ and $\Sigma_t=\Sigma_{ss}$.

The decomposition in Eq.~\eqref{eq:decomposition} has a clear statistical origin: the Kullback-Leibler divergence between two static multivariate Gaussians is known to separate into a mean-dependent term and a covariance-dependent term~\cite{Nielsen.SBH.09}. Here, however, we elevate this static statistical identity to a dynamical decomposition of Gaussian irreversibility. The two terms on the right-hand-side of Eq.~\eqref{eq:decomposition} then acquire direct phase-space meanings: the first-order-moment term $\mathcal{M}$ is the squared Mahalanobis distance~\cite{Mahalanobis.IndianJS.18} of the transient centroid relative to the steady-state centroid, measured with $\Sigma_{ss}$, whereas the second-order-moment term $\Phi$ is the Itakura--Saito divergence~\cite{Itakura.Rep.68,Cichocki.Entropy.15} between the transient and steady-state covariance matrices.

This decomposition is conceptually parallel to existing separations of other quantities in Gaussian systems~\cite{Poggi.PRXQ.21, Goold.PRL.25, Atmadev.26.A}. Poggi \textit{et al.}~\cite{Poggi.PRXQ.21} studied the quantum speed limit of Gaussian dynamics at the quantum-to-classical crossover and found that the speed separates into contributions from the displacement and squeezing of the state, with the two contributions exhibiting different behavior in different classical limits. Medina \textit{et al.}~\cite{Goold.PRL.25} studied the discharge of a Gaussian quantum battery and showed that the ergotropy separates into a mean-vector contribution and a covariance contribution, with the corresponding charging protocols exhibiting different discharge rates. Rai \textit{et al.}~\cite{Atmadev.26.A} bounded the number of parameter combinations that retain Heisenberg scaling in multimode interferometry and found that the bound separates into a first-moment contribution and a covariance contribution, corresponding to different numbers of parameter combinations. In the Gaussian relaxation dynamics considered here, the unique steady state is selected as the reference state, and the decomposition of Eq.~\eqref{eq:decomposition} follows naturally, with the two contributions independently capturing the distinct relaxation behavior of the Wigner function in phase space.

\subsection{Geometric significance and entropy production rate}
To highlight the geometric interpretation behind Eq.~\eqref{eq:decomposition}, we introduce the whitening transformation~\cite{Kessy.TAS.18,Ito.26.A, Atmadev.26.A}
\begin{equation}\label{eq:whitening}
\tilde{\bm{r}}~\equiv~\Sigma_{ss}^{-1/2}\bm{r},
\end{equation}
which is a linear transformation with Jacobian $\sqrt{\det\Sigma_{ss}}$, so that $d^{2N}\bm{r}=\sqrt{\det\Sigma_{ss}}\,d^{2N}\tilde{\bm{r}}$. The Wigner functions in the whitened and original coordinates are related by this Jacobian, $\tilde{W}_t(\tilde{\bm{r}})=\sqrt{\det\Sigma_{ss}}\,W_t(\bm{r})$. In whitened phase space, we therefore have
\begin{equation}\label{eq:Wigner_whitened}
\tilde{W}_t(\tilde{\bm{r}})~=~\frac{1}{(2\pi)^{N}\sqrt{\det\tilde{\Sigma}_t}}\exp\left[-\frac{1}{2}(\tilde{\bm{r}}-\tilde{\bm{\mu}}_t)^T\tilde{\Sigma}_t^{-1}(\tilde{\bm{r}}-\tilde{\bm{\mu}}_t)\right]
\end{equation}
and $\tilde{W}_{ss}(\tilde{\bm{r}})=(2\pi)^{-N}\exp\left[-\|\tilde{\bm{r}}\|^2/2\right]$, where $\|\bm{v}\|^2\equiv\bm{v}^T\bm{v}$ is the squared Euclidean norm, $\tilde{\bm{\mu}}_t=\Sigma_{ss}^{-1/2}\bm{\mu}_t$ and $\tilde{\Sigma}_t=\Sigma_{ss}^{-1/2}\Sigma_t\Sigma_{ss}^{-1/2}$ are the whitened first-order moment and covariance matrix, and the steady state is mapped to $\tilde{\bm{\mu}}_{ss}=0$ and $\tilde{\Sigma}_{ss}=\mathbb{I}$ with $\mathbb{I}$ the identity matrix. The transformed steady-state Wigner function $\tilde{W}_{ss}(\tilde{\bm{r}})$ is thus the isotropic distribution centered at the origin, with unit variance in every direction.

Under the same transformation, the two terms of Eq.~\eqref{eq:decomposition} become (see Appendix~\ref{app:whitened} for a detailed derivation)
\begin{equation}\label{eq:M_whitened}
\mathcal{M}_t~=~\|\tilde{\bm{\mu}}_t\|^2~\ge~0
\end{equation}
and
\begin{equation}\label{eq:Phi_whitened}
\Phi_t~=~\sum_{m=1}^{2N}\left(\lambda_m-\ln\lambda_m-1\right)~\ge~0,
\end{equation}
where $\{\lambda_m\}$ are the eigenvalues of the finite-time whitened covariance matrix $\tilde{\Sigma}_t$, whose time dependence is suppressed for simplicity. The transformed expressions make the geometric meaning of the two terms explicit. The first-order-moment term $\mathcal{M}_t$ measures the distance of the center of the Wigner function at finite times from the origin, since Eq.~\eqref{eq:M_whitened} involves only the norm of $\tilde{\bm{\mu}}_t$, not its direction. The covariance term $\Phi_t$ measures the difference in shape between the transient and steady-state Wigner functions, since Eq.~\eqref{eq:Phi_whitened} involves only the eigenvalues of $\tilde{\Sigma}_t$, not its orientation.


The two contributions in Eq.~\eqref{eq:decomposition} are not merely geometric quantities; they are also Lyapunov functions for the relaxation. Differentiating Eqs.~\eqref{eq:M_whitened} and~\eqref{eq:Phi_whitened} yields (see Appendix~\ref{app:whitened} for a detailed derivation)
\begin{equation}\label{eq:dMdt}
\frac{d\mathcal{M}_t}{dt}~=~-\|\tilde{D}^{1/2}\tilde{\bm{\mu}}_t\|^2~\le~0
\end{equation}
and
\begin{equation}\label{eq:dPhidt}
\frac{d\Phi_t}{dt}~=~-\|\tilde{D}^{1/2}(\tilde{\Sigma}_t^{-1/2}-\tilde{\Sigma}_t^{1/2})\|_F^2~\le~0,
\end{equation}
where $\|M\|_F^2\equiv \mathrm{Tr}(M^TM)$ denotes the squared Frobenius norm, and $\tilde{D} = \Sigma_{ss}^{-1/2}D\,\Sigma_{ss}^{-1/2}$ is positive definite by the assumption $D>0$. Both derivatives vanish only at the steady state, with Eq.~\eqref{eq:dMdt} requiring $\tilde{\bm{\mu}}_t=0$ and Eq.~\eqref{eq:dPhidt} requiring $\tilde{\Sigma}_t=\mathbb{I}$. Consequently, the centroid of the Wigner function moves monotonically toward the origin of whitened phase space, while each principal axis of the covariance ellipsoid monotonically contracts or expands until its squared length reaches unity (see Appendix~\ref{app:whitened} for details).

Hence, the decomposition dictates that Gaussian irreversibility quantified by Wigner entropy production is determined solely by the evolution of the position of the centroid and the shape of the covariance ellipsoid of the Wigner function, irrespective of its orientation in phase space. More explicitly, in whitened coordinates these two processes reduce to the displacement of the centroid toward the origin and the deformation of the covariance ellipsoid toward isotropy, each with its own monotonic decay.

Using the decomposition of the Wigner relative entropy in Eq.~\eqref{eq:decomposition}, we find that the Wigner entropy production rate in Eq.~\eqref{eq:PiW_def} inherits the following two-channel decomposition,
\begin{equation}\label{eq:PiW_channels}
    \Pi_W(t)~=~\frac{1}{2}\left[\Pi_{\mathcal{M}}(t)+\Pi_{\Phi}(t)\right],
\end{equation}
where
\begin{equation}\label{eq:def_PiM}
\Pi_{\mathcal{M}}(t)~\equiv~-\frac{d\mathcal{M}_t}{dt}~\ge~0
\end{equation}
is the entropy production rate associated with the irreversible evolution of the first-order moment, and
\begin{equation}\label{eq:def_PiPhi}
\Pi_{\Phi}(t)~\equiv~-\frac{d\Phi_t}{dt}~\ge~0
\end{equation}
is that associated with the irreversible evolution of the second-order moment. The nonnegativity of both rates follows directly from Eqs.~\eqref{eq:dMdt} and~\eqref{eq:dPhidt}.

\subsection{Generalization to Gaussian systems with constant linear shift}
We now show that the above decomposition extends to Gaussian systems subject to time-independent linear driving, as described by the general Hamiltonian~\cite{Mancini.PRA.07}
\begin{equation}\label{eq:H_driven}
\hat{H}~=~\frac{1}{2}\hat{\bm{r}}^T G\,\hat{\bm{r}}+\bm{h}^T\hat{\bm{r}},
\end{equation}
where $\bm{h}\in\mathbb{R}^{2N}$ is an arbitrary constant driving vector. We still consider linear Lindblad jump operators as in Eq.~\eqref{eq:lindblad}, so that the drift and diffusion matrices $A$ and $D$ remain unchanged and are given by Eq.~\eqref{eq:AD}. Hence, the equation of motion for the covariance matrix $\Sigma_t$ remains the same [cf. Eq.~(\ref{eq:moments})], whereas the equation of motion for the first-order moment $\bm{\mu}_t$ acquires an additional constant term due to the linear driving,
\begin{equation}\label{eq:moments_driven}
\frac{d\bm{\mu}_t}{dt}~=~A\bm{\mu}_t+\Omega\bm{h}.
\end{equation}
As a result, the steady-state covariance matrix remains the solution of Eq.~\eqref{eq:stationarity}, while the steady-state first-order moment is shifted from zero to
\begin{equation}\label{eq:mu_ss_driven}
\bm{\mu}_{ss}~=~-A^{-1}\Omega\bm{h},
\end{equation}
which is in general nonvanishing.

We find that the decomposition in Eq.~\eqref{eq:decomposition} can be restored in the presence of constant linear driving by generalizing the term $\mathcal{M}_t$ in Eq.~\eqref{eq:Mdef} to account for the shift in $\bm{\mu}_{ss}$,
\begin{equation}
\mathcal{M}_t~=~(\bm{\mu}_t-\bm{\mu}_{ss})^T\Sigma_{ss}^{-1}(\bm{\mu}_t-\bm{\mu}_{ss}),
\end{equation}
whereas the term $\Phi_t$ in Eq.~\eqref{eq:Phidef} remains unchanged. To show that the geometric interpretations of $\mathcal{M}_t$ and $\Phi_t$ still apply, we introduce a modified whitening transformation
\begin{equation}\label{eq:whitening_driven}
\tilde{\bm{r}}~\equiv~\Sigma_{ss}^{-1/2}\left(\bm{r}-\bm{\mu}_{ss}\right),
\end{equation}
which incorporates the shift in the steady-state mean. Using this transformation together with the definitions $\tilde{\bm{\mu}}_t=\Sigma_{ss}^{-1/2}(\bm{\mu}_t-\bm{\mu}_{ss})$ and $\tilde{\Sigma}_t=\Sigma_{ss}^{-1/2}\Sigma_t\Sigma_{ss}^{-1/2}$, we find that the steady-state Wigner function in whitened phase space is still characterized by a vanishing first-order moment, $\tilde{\bm{\mu}}_{ss}=0$, and a unit second-order moment, $\tilde{\Sigma}_{ss}=\mathbb{I}$. Since the shift by $\bm{\mu}_{ss}$ has unit Jacobian, the transformed measure remains $d^{2N}\bm{r}=\sqrt{\det\Sigma_{ss}}\,d^{2N}\tilde{\bm{r}}$. Consequently, the expressions in Eqs.~\eqref{eq:M_whitened} and~\eqref{eq:Phi_whitened} retain the same form, with $\mathcal{M}_t=\|\tilde{\bm{\mu}}_t\|^2$ and $\Phi_t=\sum_{m=1}^{2N}\left(\lambda_m-\ln\lambda_m-1\right)$.

Since the equations of motion for $\tilde{\bm{\mu}}_t$ and $\tilde{\Sigma}_t$ retain the same forms as in Appendix~\ref{app:whitened}, we immediately infer that both $\mathcal{M}_t$ and $\Phi_t$ remain nonnegative and decrease monotonically. Therefore, constant linear driving shifts the reference state and the associated whitening transformation, but leaves the geometric decomposition of Gaussian irreversibility unchanged.

\section{Relaxation time scale: Definition and bounds}\label{sec:bound}
The preceding analysis shows that the Wigner entropy production can be decomposed into two independent channels, each of which decays monotonically. Monotonicity, however, determines only the direction of relaxation, namely, the direction required by the second law of thermodynamics; it does not by itself quantify how fast the relaxation proceeds. This naturally raises the question of the relaxation timescale: how fast does the Gaussian relaxation proceed, and, given that both channels decay monotonically, how do the displacement and deformation channels contribute to the overall relaxation time? Answering this question requires a quantitative characterization of the decay rate of each channel and of their combination, which we develop a survival-probability description in this section.

\subsection{Relaxation rates and times}
Motivated by the need to quantify how fast each channel decays and how the two channels jointly determine the overall relaxation, we normalize the corresponding monotone quantities by their initial values. Since $\mathcal{M}_t$ and $\Phi_t$ are nonnegative and decrease monotonically, for channels that are initially active, namely those satisfying $\mathcal M_0>0$ and $\Phi_0>0$, we define the ratios
\begin{equation}
p_{\mathcal{M}}(t)~\equiv~ \frac{\mathcal{M}_t}{\mathcal{M}_0},\quad
p_{\Phi}(t)~\equiv~ \frac{\Phi_t}{\Phi_0},
\end{equation}
which are dimensionless decreasing functions that start at unity and tend to zero. These normalized functions therefore provide a natural common scale for comparing the two channels, and they can be interpreted as survival probabilities~\cite{klein.B.03}: at time $t$, $p_{\mathcal{M}}(t)$ and $p_{\Phi}(t)$ measure the fractions of the initial values $\mathcal{M}_0$ and $\Phi_0$ that have not yet decayed.

With these survival probabilities at hand, we can quantify how fast the decay proceeds at any given instant. For a normalized decreasing quantity $p(t)$, a standard measure of its instantaneous relaxation rate is ($i\in {\mathcal{M},\Phi}$)~\cite{Forbes.SD.11}
\begin{equation}\label{eq:def_r}
    r_i(t)~\equiv~-\frac{1}{p_i(t)}\frac{dp_i(t)}{dt},
\end{equation}
which measures the relative decrease of $p_i(t)$ per unit time and is independent of its initial normalization. Applying this definition to the two channels, and noting that the initial values $\mathcal{M}_0$ and $\Phi_0$ cancel out, we introduce
\begin{equation}\label{eq:rM}
    r_{\mathcal{M}}(t)~\equiv~-\frac{1}{\mathcal{M}_t}\frac{d\mathcal{M}_t}{dt}
    ~=~\frac{\Pi_{\mathcal{M}}(t)}{\mathcal{M}_t}
\end{equation}
and
\begin{equation}\label{eq:rPhi}
    r_{\Phi}(t)~\equiv~-\frac{1}{\Phi_t}\frac{d\Phi_t}{dt}
    ~=~\frac{\Pi_{\Phi}(t)}{\Phi_t},
\end{equation}
where $\Pi_{\mathcal{M}}(t)$ and $\Pi_{\Phi}(t)$ are the entropy-production rates of the two channels, as given in Eqs.~\eqref{eq:def_PiM} and~\eqref{eq:def_PiPhi}. These channel-resolved relaxation rates thus translate the monotonic decay of $\mathcal{M}_t$ and $\Phi_t$ into quantitative measures of how fast each channel decays, and reveal their connection with the entropy-production rates.

For the Wigner relative entropy, we likewise define the corresponding survival probability 
\begin{equation}
    p_W(t)~\equiv~\frac{\mathcal{K}_W(t)}{\mathcal{K}_W(0)}~=~\frac{\mathcal{M}_0 p_{\mathcal{M}}(t) + \Phi_0 p_{\Phi}(t)}{\mathcal{M}_0 + \Phi_0}
\end{equation}
and its instantaneous rate
\begin{equation}\label{eq:rW}
    r_W(t)~\equiv~-\frac{1}{\mathcal{K}_W(t)}\frac{d\mathcal{K}_W(t)}{dt}.
\end{equation}
Furthermore, since $\mathcal{K}_W=(\mathcal{M}+\Phi)/2$ and $\Pi_W=(\Pi_{\mathcal{M}}+\Pi_{\Phi})/2$, it follows that
\begin{equation}\label{eq:rW_average}
    r_W(t)~=~\frac{\mathcal{M}_t\,r_{\mathcal{M}}(t)+\Phi_t\,r_{\Phi}(t)}
    {\mathcal{M}_t+\Phi_t},
\end{equation}
which shows that the total instantaneous relaxation rate is the weighted average of the relaxation rates of the two channels, with weights given by the relative contributions of the two channels to $\mathcal{K}_W$. In particular, when one of the two contributions is absent, for instance $\Phi_t=0$ with $\mathcal{M}_t>0$, the total rate reduces to that of the other channel, $r_W(t)=r_{\mathcal{M}}(t)$; likewise, $\mathcal{M}_t=0$ with $\Phi_t>0$ gives $r_W(t)=r_{\Phi}(t)$.  When both contributions vanish, $\mathcal{M}_t=\Phi_t=\mathcal{K}_W(t)=0$, the denominator in Eqs.~\eqref{eq:rW} and~\eqref{eq:rW_average} is zero and the total rate is undefined.

While the instantaneous rates characterize the local speed of relaxation, they do not by themselves provide an overall duration for the process. To obtain a global timescale, we note that $\mathcal{P}_i(t)\equiv r_i(t)p_i(t)$ ($i\in {\mathcal{M},\Phi}$) plays the role of a probability distribution over time: $p_i(t)$ is the fraction not yet decayed and $r_i(t)$ is the relative decay rate, so their product gives the absolute decay rate at time $t$. Since $r_i(t)p_i(t)=-dp_i(t)/dt$, it follows that $\int_0^\infty \mathcal{P}_i(t)\,dt=p_i(0)-p_i(\infty)=1$, so $\mathcal{P}_i(t)$ is a normalized probability distribution.

For such a distribution, the first moment with respect to time naturally provides a global characteristic timescale ($i\in {\mathcal{M},\Phi}$)~\cite{Falasco.PRL.20}
\begin{equation}\label{eq:mean_time}
    \mathcal{T}_i~\equiv~\int_0^\infty t\,\mathcal{P}_i(t)\,dt,
\end{equation}
which represents the time on which the decay is centered on average, i.e., the mean time over which the process proceeds. Using the natural boundary conditions at $t=0$ and $t\to\infty$, integration by parts gives a simple expression for this mean time,
\begin{equation}\label{eq:mean_time_p}
    \mathcal{T}_i~=~\int_0^\infty p_i(t)\,dt.
\end{equation}
When the corresponding rate is constant, $p_i(t)=e^{-rt}$ and Eq.~\eqref{eq:mean_time_p} reduces to $\mathcal{T}_i=1/r$.

Since $r_W(t)$ is the weighted average of the two channel rates, as shown in Eq.~\eqref{eq:rW_average}, the overall relaxation cannot proceed faster than the faster channel nor slower than the slower one. Consequently, the corresponding mean times satisfy
\begin{equation}
    \mathcal{T}_W~=~\frac{\mathcal{M}_0 \mathcal{T}_{\mathcal{M}} + \Phi_0 \mathcal{T}_{\Phi}}{\mathcal{M}_0 + \Phi_0}
\end{equation}
and thus
\begin{equation}\label{eq:TW_channel}
    \min\left(\mathcal{T}_{\mathcal{M}},\mathcal{T}_{\Phi}\right)
    ~\le~\mathcal{T}_W~\le~
    \max\left(\mathcal{T}_{\mathcal{M}},\mathcal{T}_{\Phi}\right).
\end{equation}
This bound shows that the overall relaxation time is bracketed by the two channel times and interpolates between them, so that the displacement and deformation channels jointly set the global timescale. When considering the total quantities, terms associated with inactive channels are omitted from both the numerator and the denominator.

\subsection{General bounds on relaxation rates and times}
Here, we further show that the relaxation rates and times derived above are subject to universal bounds determined solely by the drift and diffusion matrices, which constrain the relaxation of the Wigner relative entropy for a given Gaussian dynamics.

Introducing the transformed diffusion matrix $\tilde{D}\equiv \Sigma_{ss}^{-1/2}D\,\Sigma_{ss}^{-1/2}$, let $\xi_{\min}$ and $\xi_{\max}$ be its smallest and largest eigenvalues. Since $\Sigma_{ss}$ is uniquely determined by $A$ and $D$ through the stationarity relation in Eq.~\eqref{eq:stationarity}, $\tilde{D}$ depends on the drift and diffusion matrices alone. We find that the instantaneous relaxation rates of the two channels satisfy
\begin{equation}\label{eq:rM_bound}
    \xi_{\min}~\le~r_{\mathcal{M}}(t)~\le~\xi_{\max},
\end{equation}
and
\begin{equation}\label{eq:rPhi_bound}
    \xi_{\min}~\le~r_{\Phi}(t)~\le~
    \left[1+4\left(\nu^{ss}_{\max}\right)^2\right]\xi_{\max},
\end{equation}
where $\nu^{ss}_{\max}$ is the largest symplectic eigenvalue of $\Sigma_{ss}$. Since $r_W(t)$ is the weighted average of $r_{\mathcal{M}}(t)$ and $r_{\Phi}(t)$, Eq.~\eqref{eq:rW_average} immediately yields
\begin{equation}\label{eq:rW_bound}
    \xi_{\min}~\le~r_W(t)~\le~
    \left[1+4\left(\nu^{ss}_{\max}\right)^2\right]\xi_{\max}.
\end{equation}
The derivation of these bounds is given in Appendix~\ref{app:time}. Notably, these bounds are time-independent, since they are derived from the time-independent drift and diffusion matrices $A$ and $D$, which characterize the dynamics as a whole, and are then used to constrain the time-dependent rates. Consequently, we expect these bounds to be loose at finite times (see the analysis in Appendix~\ref{app:time}).

We highlight that the upper bound on $r_W(t)$ originates from the quantum uncertainty relation in Eq.~\eqref{eq:uncertainty}, implying that quantum Gaussian continuous-variable systems cannot relax arbitrarily fast. To see this, it is instructive to compare with a classical $N$-dimensional Ornstein--Uhlenbeck process~\cite{Uhlenbeck.PR.30, Uhlenbeck.RMP.45} sharing the same drift and diffusion matrices. The steady-state covariance of such a classical process remains positive definite and hence still admits a symplectic spectrum, so that $\nu^{ss}_{\max}$ remains well defined. The key difference from the quantum case is that a classical covariance is not constrained by the uncertainty relation in Eq.~\eqref{eq:uncertainty}: its symplectic eigenvalues can be arbitrarily close to zero, whereas every quantum covariance satisfies $\nu_{k}^{ss}\ge 1/2$, where the $\nu_{k}^{ss}$ denote the symplectic eigenvalues of $\Sigma_{ss}$. This is precisely the origin of the factor $4$ in Eqs.~\eqref{eq:rPhi_bound} and~\eqref{eq:rW_bound}—the uncertainty relation requires $\nu^{ss}_{k}\ge 1/2$, and the factor $4$ is simply $1/(1/2)^2$. As shown in Appendix~\ref{app:time}, without this constraint the smallest symplectic eigenvalue can approach zero, so the factor $4$ is replaced by one that tends to infinity. Accordingly, the upper bounds in Eqs.~\eqref{eq:rPhi_bound} and~\eqref{eq:rW_bound} diverge rather than remain finite, implying that classical Gaussian systems can relax arbitrarily fast.

These bounds on the instantaneous rates are not merely a local statement: through the relation in Eq.~\eqref{eq:mean_time_p}, they propagate to the mean relaxation times and thereby yield global timescales that are again intrinsic to the dynamics. Solving Eq.~\eqref{eq:def_r} with $p_i(0)=1$ gives $p_i(t)=\exp[-\int_0^t r_i(\tau)\,d\tau]$. Consider a rate $r_i(t)$ satisfying ($i\in {\mathcal{M},\Phi}$)
\begin{equation}\label{eq:D_rbound}
    r_{i,\min}~\le~r_i(t)~\le~r_{i,\max},
\end{equation}
where the bounds are taken over the whole relaxation, with $r_{i,\min}=\inf_{t\in[0,\infty)}r_i(t)$ and $r_{i,\max}=\sup_{t\in[0,\infty)}r_i(t)$ denoting, respectively, the infimum (greatest lower bound) and the supremum (least upper bound) of the rate, i.e., the smallest and largest values it attains or approaches during the relaxation. It then follows that $\exp(-r_{i,\max}t)\le p_i(t)\le\exp(-r_{i,\min}t)$ at every instant, and integrating over time yields
\begin{equation}\label{eq:D_Tbound}
    \frac{1}{r_{i,\max}}~\le~\mathcal{T}_i~\le~\frac{1}{r_{i,\min}}.
\end{equation}
These inequalities become equalities if and only if $r_i(t)$ is constant, in which case $r_{i,\min}=r_{i,\max}=r_i$ and both bounds reduce to $\mathcal{T}_i=1/r_i$. Applying this strategy to Eqs.~\eqref{eq:rM_bound}--\eqref{eq:rW_bound} gives
\begin{equation}\label{eq:TM_bound}
    \frac{1}{\xi_{\max}}~\le~\mathcal{T}_{\mathcal{M}}~\le~
    \frac{1}{\xi_{\min}},
\end{equation}
\begin{equation}\label{eq:TPhi_bound}
    \frac{1}{\left[1+4(\nu^{ss}_{\max})^2\right]\xi_{\max}}
    ~\le~\mathcal{T}_{\Phi}~\le~\frac{1}{\xi_{\min}},
\end{equation}
and
\begin{equation}\label{eq:TW_bound}
    \frac{1}{\left[1+4(\nu^{ss}_{\max})^2\right]\xi_{\max}}
    ~\le~\mathcal{T}_{W}~\le~\frac{1}{\xi_{\min}}.
\end{equation}
Thus the mean relaxation time is jointly constrained by the two channels: the process cannot be faster than the fastest channel nor slower than the slowest one. As analyzed above, the lower bound in Eq.~\eqref{eq:TW_bound} is set by the uncertainty relation in Eq.~\eqref{eq:uncertainty}, reflecting that a minimum amount of time is required for a quantum Gaussian system to relax.

\section{Numerical examples}\label{sec:example}
In this section, we provide numerical examples to illustrate the geometric decomposition of the Wigner relative entropy and to examine the behavior of the relaxation rates and times together with their bounds.


\subsection{Example I: Single-mode relaxation model}

We first consider a single bosonic mode weakly coupled to a vacuum reservoir. We assume that the dissipative dynamics is Markovian and can be described by the following quantum Lindblad master equation~\cite{Santos.PRL.17,Serafini.JOB.05}
\begin{equation}\label{eq:lindblad1}
    \frac{d\hat{\rho}_t}{dt}~=~-i[\hat{H},\hat{\rho}_t]+\gamma \mathcal{D}[\hat{a}]\hat{\rho}_t,
\end{equation}
where $\hat{H}=\omega(\hat{a}^\dagger\hat{a}+1/2)$ is the system Hamiltonian with frequency $\omega$ and annihilation operator $\hat{a}$, and $\gamma$ denotes the damping rate. For this model, the quadrature vector reads $\hat{\bm{r}}=[\hat{x},\hat{p}]^T$, where $\hat{x}$ and $\hat{p}$ are expressed in terms of the annihilation and creation operators through $\hat{a}=(\hat{x}+i\hat{p})/\sqrt{2}$. The drift and diffusion matrices defined in Eq.~\eqref{eq:AD} take the explicit forms
\begin{equation}\label{eq:ex1_AD}
A~=~-\frac{\gamma}{2}\mathbb{I}_2+\omega\Omega,
\quad
D~=~\frac{\gamma}{2}\mathbb{I}_2,
\end{equation}
where $\Omega$ is the symplectic matrix defined in Eq.~\eqref{eq:sym_m} with $N=1$. The eigenvalues of $A$, $-\gamma/2\pm i\omega$, have negative real parts, so $A$ is Hurwitz stable and the system relaxes to the unique steady state with $\bm{\mu}_{ss}=0$ and $\Sigma_{ss}=\mathbb{I}_2/2$; here $\mathbb{I}_2$ denotes the $2\times 2$ identity matrix, which also solves the Lyapunov equation in Eq.~\eqref{eq:stationarity}.

We prepare the mode in a coherent initial state $\ket{\alpha_0}=\mathcal{U}(\alpha_0)\ket{0}$, where $\ket{0}$ denotes the vacuum state and $\mathcal{U}(\alpha_0)=\exp(\alpha_0\hat a^\dagger-\alpha_0^*\hat a)$ is the displacement operator with complex amplitude $\alpha_0\in\mathbb{C}$ defined by $\hat a\ket{\alpha_0}=\alpha_0\ket{\alpha_0}$. The corresponding initial values of the first- and second-order moments read
\begin{equation}\label{eq:ex1_init}
    \bm{\mu}_0~=~\sqrt{2}\,\left[\mathrm{Re}(\alpha_0), \mathrm{Im}(\alpha_0)\right]^T,
    \quad 
    \Sigma_0~=~\frac{1}{2}\mathbb{I}_2.
\end{equation}
Given the drift and diffusion matrices in Eq.~\eqref{eq:ex1_AD}, Eq.~\eqref{eq:moments} can be solved analytically, yielding
\begin{equation}\label{eq:ex1_sol}
\bm{\mu}_t~=~e^{-\gamma t/2}R(\omega t)\,\bm{\mu}_0,\quad \Sigma_t~=~\frac{1}{2}\mathbb{I}_2,
\end{equation}
with $R(\cdot)=\cos(\cdot)\mathbb{I}_2+\sin(\cdot)\Omega$. The dissipative evolution in Eq.~\eqref{eq:lindblad1} thus attenuates the first-order moment while leaving the covariance unchanged.

Since $\Sigma_{ss}^{-1/2}=\sqrt{2}\,\mathbb{I}_2$, the whitening transformation reduces to a scaling transformation in this model, $\tilde{\bm{r}}=\sqrt{2}\bm{r}$. The two geometric contributions to the Wigner relative entropy therefore take the explicit forms
\begin{equation}\label{eq:ex1_M}
\mathcal{M}_t~=~\bm{\mu}_t^T\Sigma_{ss}^{-1}\bm{\mu}_t~=~2\|\bm{\mu}_t\|^2~=~4|\alpha_0|^2e^{-\gamma t}
\end{equation}
and
\begin{equation}\label{eq:ex1_Phi}
\Phi_t~=~\mathrm{Tr}\left(\Sigma_{ss}^{-1}\Sigma_t\right)-\ln\det\left(\Sigma_{ss}^{-1}\Sigma_t\right)-2~=~0,
\end{equation}
where the last equality follows from $\Sigma_{ss}^{-1}\Sigma_t=\mathbb{I}_2$. From these results, it is clear that the shape of the Wigner function never changes, and the Gaussian irreversibility is induced solely by the displacement of the centroid, with $\mathcal{K}_W(t)=\frac{1}{2}\mathcal{M}_t=2|\alpha_0|^2e^{-\gamma t}$.

From the exponential form in Eq.~\eqref{eq:ex1_M}, the corresponding relaxation rate is constant during the evolution,
\begin{equation}\label{eq:ex1_rate}
r_{\mathcal{M}}(t)~=~-\frac{1}{\mathcal{M}_t}\frac{d\mathcal{M}_t}{dt}~=~\gamma,
\end{equation}
and since $\Phi_t=0$, Eq.~\eqref{eq:rW_average} gives $r_W(t)=r_{\mathcal{M}}(t)=\gamma$. The survival probabilities are therefore $p_W(t)=p_{\mathcal{M}}(t)=e^{-\gamma t}$, which together with Eq.~\eqref{eq:mean_time_p} yield
\begin{equation}\label{eq:ex1_T}
\mathcal{T}_{\mathcal{M}}~=~\mathcal{T}_W~=~\frac{1}{\gamma}.
\end{equation}
Interestingly, for this model, the lower and upper bounds $\xi_{\min}$ and $\xi_{\max}$ on the relaxation rate coincide and take exactly the value $\gamma$, due to the relation $\tilde{D}=\Sigma_{ss}^{-1/2}D\,\Sigma_{ss}^{-1/2}=\gamma\mathbb{I}_2$. Hence, in this model, the bounds on the relaxation rates and times are saturated from both sides.

\begin{figure}[t!]
\centering
\includegraphics[width=1\columnwidth]{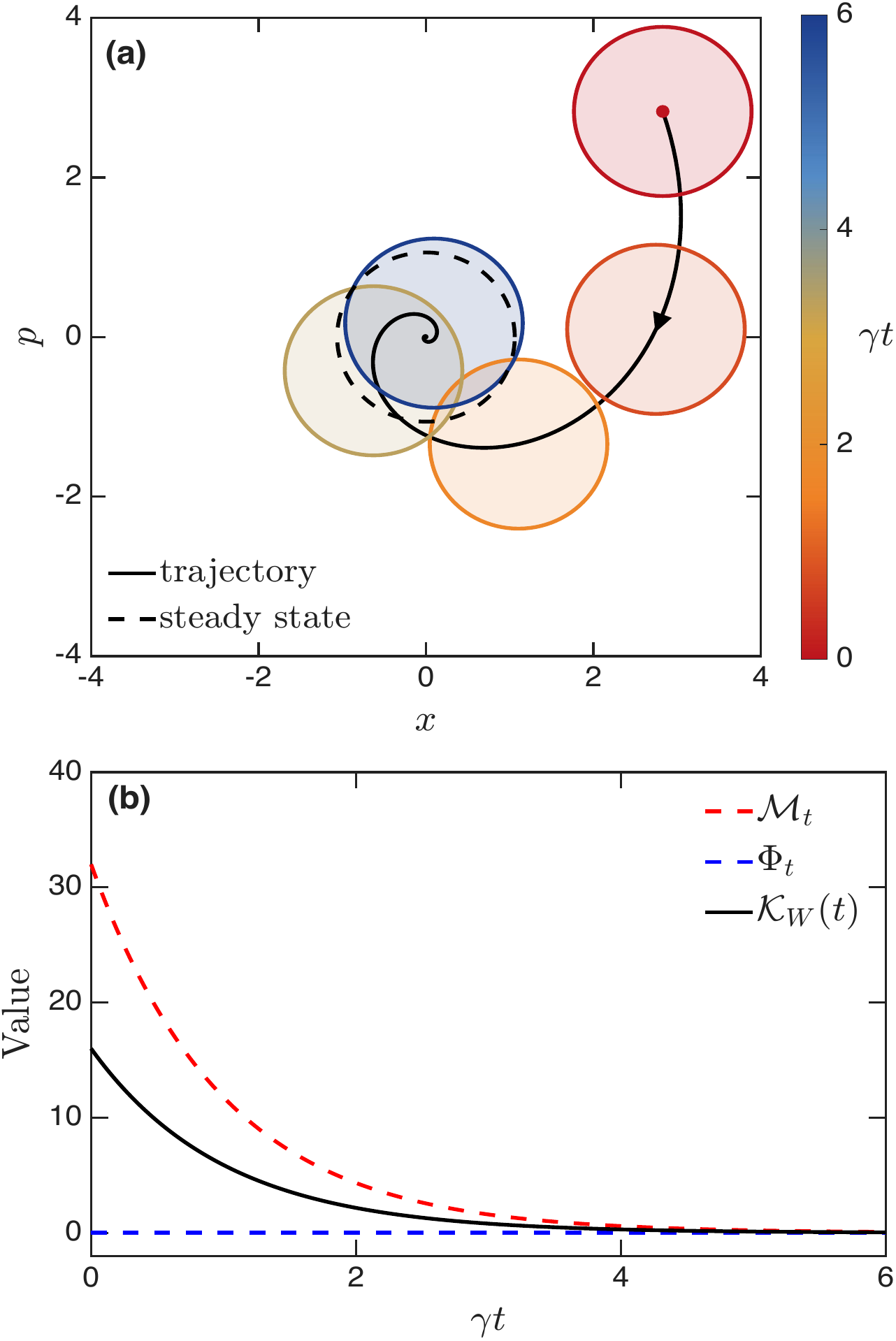}
\caption{Evolution of single mode coupled to a vacuum reservoir. (a) Evolution of the Wigner function $W_{t}$ in phase space [cf. Eq.~(\ref{eq:Wigner})], with the color bar denoting the evolution time. The solid black curve is the centroid trajectory, and the dashed black circle marks the steady state $W_{ss}$. (b) Dynamics of the Wigner relative entropy $\mathcal{K}_W(t)$ (black solid curve), together with the contributions $\mathcal{M}_t$ (red dashed curve) and $\Phi_t$ (blue dashed curve). We adopt an initial coherent state $|\alpha_0\rangle$ with $\alpha_0=2+2i$. Other parameters are $\omega=\gamma=1$.}
\protect\label{fig:ExampleI_A} 
\end{figure}

To visualize these results, we present a set of dynamical results in Fig.~\ref{fig:ExampleI_A}. Figure~\ref{fig:ExampleI_A} (a) shows the evolution of the Wigner function $W_t$ in phase space. Since the initial coherent state satisfies $\Sigma_0=\mathbb{I}_2/2=\Sigma_{ss}$, the covariance remains fixed throughout the evolution, so the shape of the Wigner function remains fixed and only its centroid is displaced, as can be seen from Fig.~\ref{fig:ExampleI_A} (a). 
Figure~\ref{fig:ExampleI_A} (b) depicts the dynamics of the Wigner relative entropy and its two geometric contributions. We observe that the contribution from the second-order moment vanishes identically, in accordance with the previous analytical analysis, so the relaxation is entirely determined by the displacement of the centroid of the Wigner function.


\subsection{Example II: Single-mode thermal damping model}\label{Example_II}
We next consider a single bosonic mode weakly coupled to a thermal reservoir. We assume that the dissipative dynamics is Markovian and can be described by the following quantum Lindblad master equation~\cite{Paris.PRA.03,Santos.PRL.17}
\begin{equation}\label{eq:lindblad2}
    \frac{d\hat{\rho}_t}{dt}~=~-i[\hat{H},\hat{\rho}_t]+\gamma(\bar n+1)\mathcal{D}[\hat{a}]\hat{\rho}_t+\gamma\bar n\,\mathcal{D}[\hat{a}^\dagger]\hat{\rho}_t,
\end{equation}
where $\hat{H}=\omega(\hat{a}^\dagger\hat{a}+1/2)$ is the system Hamiltonian with frequency $\omega$ and annihilation operator $\hat{a}$, $\gamma$ denotes the damping rate, and $\bar n=[\exp(\beta\omega)-1]^{-1}$ is the mean occupation number of the reservoir at inverse temperature $\beta=1/T$. For the quadrature vector $\hat{\bm{r}}=[\hat{x},\hat{p}]^T$, the associated drift and diffusion matrices defined in Eq.~\eqref{eq:AD} read
\begin{equation}\label{eq:ex2_AD}
A~=~-\frac{\gamma}{2}\mathbb{I}_2+\omega\Omega,
\quad
D~=~\gamma\left(\bar{n}+\frac{1}{2}\right)\mathbb{I}_2,
\end{equation}
where $\Omega$ is the symplectic matrix defined in Eq.~\eqref{eq:sym_m} with $N=1$. The eigenvalues of $A$, $-\gamma/2\pm i\omega$, have negative real parts, so $A$ is Hurwitz stable and the system relaxes to the unique steady state $\bm{\mu}_{ss}=0$ with $\Sigma_{ss}=\nu_{ss}\mathbb{I}_2=(\bar{n}+1/2)\mathbb{I}_2$, that is, a thermal state, which solves the Lyapunov equation of Eq.~\eqref{eq:stationarity}.

We prepare the mode in the squeezed vacuum state $\ket{\zeta_0}=\mathcal{S}(\zeta_0)\ket{0}$, where $\ket{0}$ denotes the vacuum state and $\mathcal{S}(\zeta_0)=\exp[(\zeta_0^*\hat{a}^2-\zeta_0\,(\hat{a}^{\dagger})^2)/2]$ is the squeezing operator with complex parameter $\zeta_0 = |\zeta_0|e^{i\theta} \in \mathbb{C}$, so that
\begin{equation}\label{eq:ex2_init}
\bm{\mu}_0~=~0,
\quad
\Sigma_0~=~\frac{1}{2}\,R^T\left(\frac{\theta}{2}\right)
\begin{bmatrix}
e^{-2|\zeta_0|} &0 \\ 0 &e^{2|\zeta_0|}
\end{bmatrix}R\left(\frac{\theta}{2}\right).
\end{equation}
The definition of the rotation matrix $R$ can be found below Eq.~(\ref{eq:ex1_sol}). Solving the moment equations of Eq.~\eqref{eq:moments} under the above initial conditions gives 
\begin{equation}\label{eq:ex2_sol}
\bm\mu_t~=~0,\quad
\Sigma_t~=~\Sigma_{ss} + e^{-\gamma t} R(\omega t)\left[\Sigma_0-\Sigma_{ss}\right]R^T(\omega t).
\end{equation}
The mean displacement of this model therefore remains zero at all times, while its covariance relaxes from the squeezed vacuum toward the thermal steady state.

\begin{figure}[t!]
 \centering
\includegraphics[width=1\columnwidth]{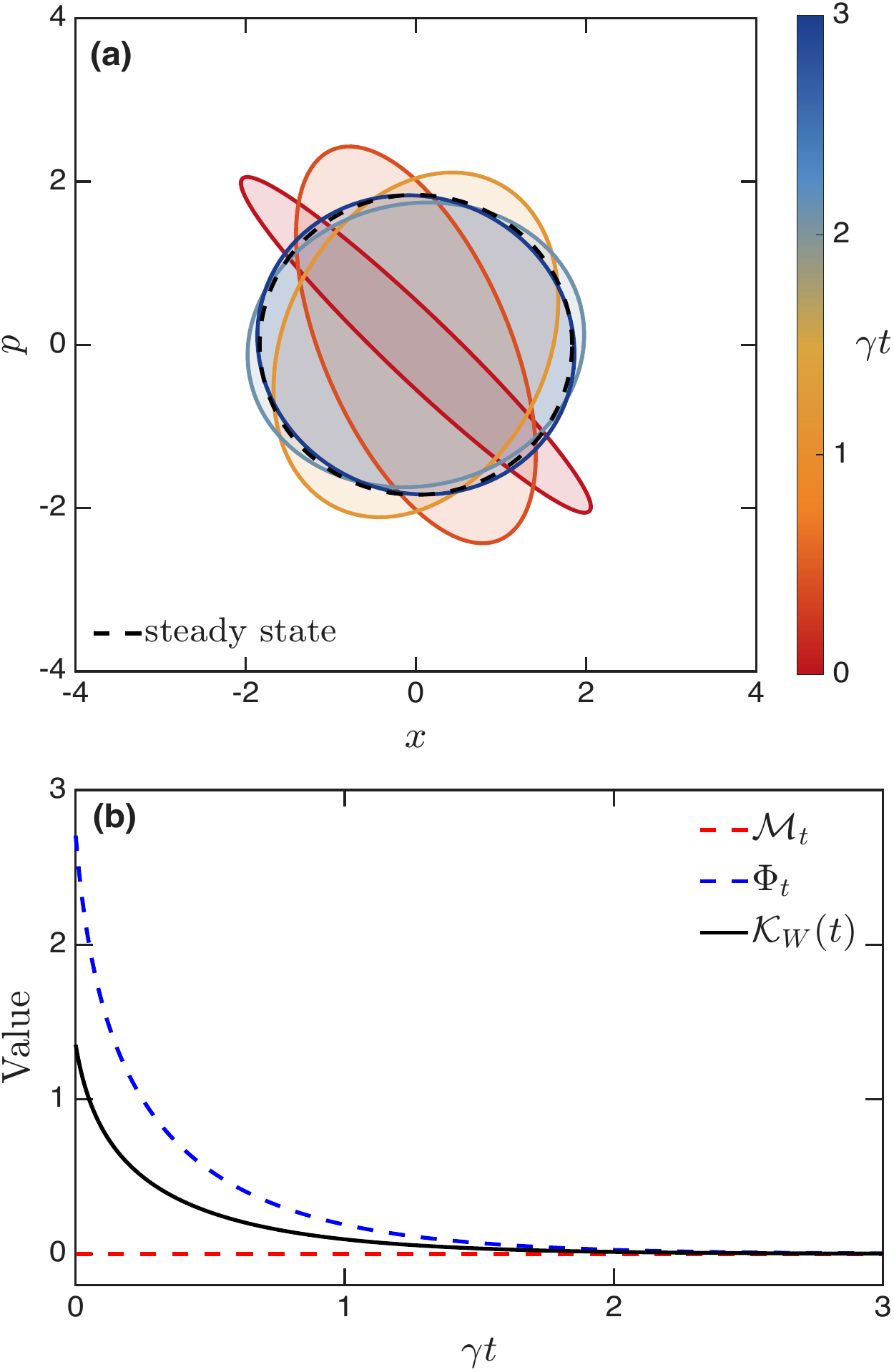} 
\caption{Evolution of single mode coupled to a thermal reservoir. (a) Evolution of the Wigner function $W_{t}$ in phase space [cf. Eq.~(\ref{eq:Wigner})], with the color bar denoting the evolution time. The dashed black circle marks the steady state $W_{ss}$. (b) Dynamics of the Wigner relative entropy $\mathcal{K}_W(t)$ (black solid curve), together with the contributions $\mathcal{M}_t$ (red dashed curve) and $\Phi_t$ (blue dashed curve). We adopt an initial squeezed vacuum state $\ket{\zeta_0}$ with $|\zeta_0| = 1$ and $\theta =\pi/2$. Other parameters are $\omega=\gamma=1$ and $\bar n=1$.}
\protect\label{fig:ExampleII_A}
\end{figure}

To visualize these results, we present the dynamical behavior in Fig.~\ref{fig:ExampleII_A}. Figure~\ref{fig:ExampleII_A} (a) shows the evolution of the Wigner function $W_t$ in phase space. Since the initial squeezed vacuum state satisfies $\bm{\mu}_0=0=\bm{\mu}_{ss}$, the first-order moment remains fixed throughout the evolution. Consequently, the centroid of the Wigner function remains fixed and only its shape is deformed, as seen in Fig.~\ref{fig:ExampleII_A} (a). Figure~\ref{fig:ExampleII_A} (b) depicts the dynamics of the Wigner relative entropy and its two geometric contributions. We observe that the contribution from the first-order moment vanishes identically, in accordance with the analytical analysis above, so the relaxation is determined entirely by the deformation of the shape of the Wigner function.

Since $\Sigma_{ss}^{-1/2}=\nu_{ss}^{-1/2}\,\mathbb{I}_2$, the whitening transformation reduces to a scaling transformation, $\tilde{\bm{r}}=\nu_{ss}^{-1/2}\bm{r}$. The initial whitened covariance is
\begin{equation}
    \tilde{\Sigma}_0~=~\frac{1}{2\nu_{ss}}\,R^T\left(\frac{\theta}{2}\right)
    \begin{bmatrix}
    e^{-2|\zeta_0|} &0 \\ 0 &e^{2|\zeta_0|}
    \end{bmatrix}R\left(\frac{\theta}{2}\right),
\end{equation}
and at time $t$ it becomes
\begin{equation}
    \tilde{\Sigma}_t~=~\mathbb{I}_2+e^{-\gamma t}R(\omega t)\left[\tilde{\Sigma}_0-\mathbb{I}_2\right]R^T(\omega t).
\end{equation}
Since the rotations $R(\theta)$ and $R(\omega t)$ do not change the spectrum, the eigenvalues of $\tilde{\Sigma}_t$ are
\begin{equation}\label{eq:ex2_lam}
\lambda_\pm(t)~=~1+e^{-\gamma t}\left(\frac{e^{\pm 2|\zeta_0|}}{2\nu_{ss}}-1\right),
\end{equation}
which are independent of $\omega$ and of the squeezing phase $\theta$. The two geometric contributions of Eq.~\eqref{eq:decomposition} therefore read
\begin{equation}\label{eq:ex2_M}
\mathcal{M}_t~=~\bm{\mu}_t^T\Sigma_{ss}^{-1}\bm{\mu}_t~=~0,
\end{equation}
and
\begin{equation}\label{eq:ex2_Phi_explicit}
    \begin{aligned}
    \Phi_t ~&=~ \sum_{m=\pm}\left[\lambda_m(t)-\ln\lambda_m(t)-1\right] \\
    &=~ e^{-\gamma t}\left(\frac{\cosh(2|\zeta_0|)}{\nu_{ss}}-2\right) \\
    &\quad -\ln\Biggl[
    1+e^{-\gamma t}\left(\frac{\cosh(2|\zeta_0|)}{\nu_{ss}}-2\right) \\
    &\qquad\qquad+e^{-2\gamma t}\left(1+\frac{1}{4\nu_{ss}^{2}}
    -\frac{\cosh(2|\zeta_0|)}{\nu_{ss}}\right)
    \Biggr].
    \end{aligned}
\end{equation}
From these results, it is clear that the centroid of the Wigner function remains fixed and that the Gaussian irreversibility is induced solely by the deformation of its shape, with $\mathcal{K}_W(t)=\Phi_t/2$. Since the displacement channel is never activated, the survival probability of the total relative entropy is the same as that of the deformation channel, $p_W(t)=p_{\Phi}(t)=\Phi_t/\Phi_0$, which together with Eq.~\eqref{eq:mean_time_p} gives $\mathcal{T}_W=\mathcal{T}_{\Phi}$. The corresponding relaxation rate is time dependent and is given by $r_W(t)=r_{\Phi}(t)=\Pi_\Phi (t)/\Phi_t$. In this example, the explicit forms of $r_\Phi(t)$ and $\mathcal{T}_\Phi$ are more involved but can be evaluated numerically.

\begin{figure}[tbh!]
\centering
\includegraphics[width=1\columnwidth]{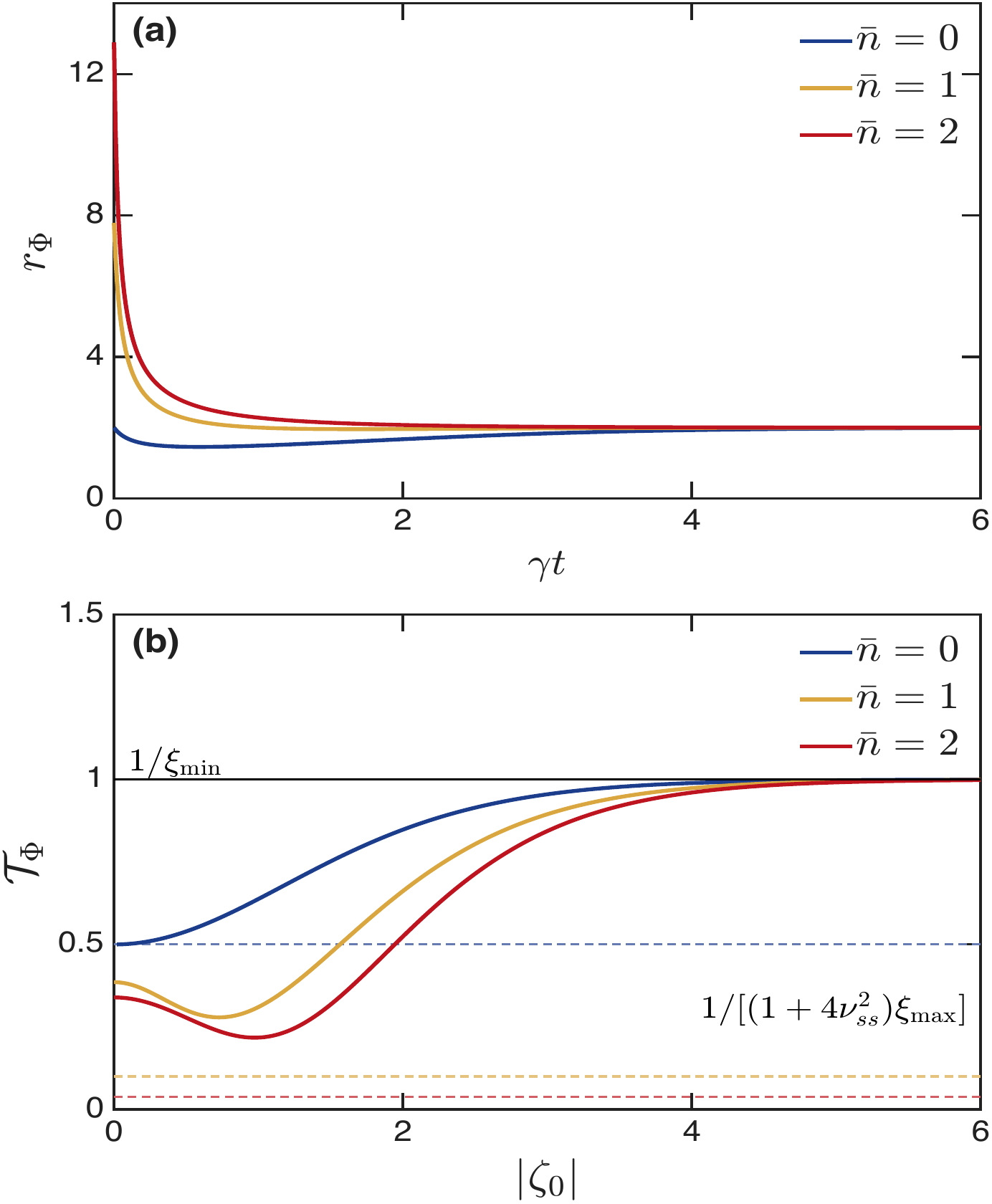}
\caption{Instantaneous rates and mean relaxation times of a single mode coupled to a thermal reservoir. (a) Instantaneous rates $r_\Phi$ (colored solid lines) as functions of $\gamma t$ for different mean occupation numbers $\bar{n}=0, 1, 2$. (b) Mean times $\mathcal{T}_\Phi$ (colored solid lines) versus $|\zeta_0|$, together with the upper bound $1/\xi_{\min}$ (black solid line) and the lower bounds $1/[(1+4\nu_{ss}^2)\xi_{\max}]$ (colored dashed lines), for different mean occupation numbers $\bar{n}=0, 1, 2$. We adopt the squeezed vacuum state $\ket{\zeta_0}$ with $|\zeta_0| = 1$ and $\theta =\pi/2$. The remaining parameters are set to $\omega = \gamma=1$.}
\protect\label{fig:ExampleII_B}
\end{figure}

To further visualize these results, we present in Fig.~\ref{fig:ExampleII_B} the instantaneous rates and mean relaxation times for different thermal occupations. Figure~\ref{fig:ExampleII_B} (a) displays $r_\Phi$ as a function of $\gamma t$ for $\bar{n}=0,1,2$. In all cases, $r_\Phi$ decreases rapidly from its initial value and then approaches a long-time stable value; a larger $\bar{n}$ mainly enhances the initial rate, while the long-time values remain close. This indicates that the thermal occupation primarily affects the initial relaxation stage. Figure~\ref{fig:ExampleII_B} (b) shows the mean times $\mathcal{T}_\Phi$ versus $|\zeta_0|$, together with the upper bound $1/\xi_{\min}$ and the lower bounds $1/[(1+4\nu_{ss}^2)\xi_{\max}]$. Since $\tilde{D}=\Sigma_{ss}^{-1/2}D\,\Sigma_{ss}^{-1/2}=\gamma\mathbb{I}_2$, we have $\xi_{\min}=\xi_{\max}=\gamma$. Moreover, using $\Sigma_{ss}=\nu_{ss}\mathbb{I}_2=(\bar{n}+1/2)\mathbb{I}_2$, we have $1 + 4\nu_{ss}^2~=~ 4\bar{n}^2 + 4\bar{n} +2$, so the upper and lower bounds of the mean time become
\begin{equation}
    \frac{1}{\xi_{\min}}~=~\frac{1}{\gamma},\quad
    \frac{1}{(1+4\nu_{ss}^2)\xi_{\max}}~=~\frac{1}{(4\bar n^2+4\bar n+2)\gamma}.
\end{equation}
The numerical curves of $\mathcal{T}_\Phi$ lie between these bounds and approach the upper bound $1/\xi_{\min}=1/\gamma$ as $|\zeta_0|$ increases; in particular, for $\bar n=0$, $\mathcal{T}_\Phi$ tends to the lower bound as $|\zeta_0|\to0$. Increasing $\bar n$ lowers the lower bound and generally reduces $\mathcal{T}_\Phi$ at fixed $|\zeta_0|$, while the upper bound remains unchanged.

\subsection{Example III: Coupled two-mode thermal damping model}\label{Example_III}
Finally, we consider a two-mode system coupled locally to two thermal reservoirs at the same temperature. Its dynamics is described by the quantum Lindblad master equation~\cite{Chiara.NJP.18,Rivas.NJP.10}
\begin{equation}\label{eq:lindblad3}
    \frac{d\hat{\rho}_t}{dt}~=~-i[\hat{H},\hat{\rho}_t]+\gamma(\bar{n}+1)\sum_{k=1}^{2}\mathcal{D}[\hat{a}_k]\hat{\rho}_t+\gamma\bar{n}\sum_{k=1}^{2}\mathcal{D}[\hat{a}_k^{\dagger}]\hat{\rho}_t,
\end{equation}
with the system Hamiltonian
\begin{equation}\label{eq:ex3_H}
\hat{H}~=~\omega\sum_{k=1}^{2}\left(\hat{a}_k^{\dagger}\hat{a}_k+\frac{1}{2}\right)+g\left(\hat{a}_1^{\dagger}\hat{a}_2+\hat{a}_2^{\dagger}\hat{a}_1\right),
\end{equation}
where $\hat{a}_k$ is the annihilation operator of the $k$th mode, $\omega$ is the bare mode frequency, $g$ is the coupling strength, $\gamma$ is the damping rate of each mode, and $\bar{n}=[\exp(\beta\omega)-1]^{-1}$ is the mean occupation number of the two reservoirs at inverse temperature $\beta=1/T$. For the quadrature vector $\hat{\bm{r}}=[\hat x_1,\hat p_1,\hat x_2,\hat p_2]^T$ with $\hat a_k=(\hat x_k+i\hat p_k)/\sqrt2$, the drift and diffusion matrices in Eq.~\eqref{eq:AD} read
\begin{equation}\label{eq:ex3_AD}
A~=~-\frac{\gamma}{2}\mathbb{I}_4+\begin{bmatrix}\omega\Omega_2&g\Omega_2\\ g\Omega_2&\omega\Omega_2\end{bmatrix},
\quad
D~=~\gamma\left(\bar{n}+\frac{1}{2}\right)\mathbb{I}_4,
\end{equation}
where $\mathbb{I}_4$ is the $4\times 4$ identity matrix and $\Omega_2$ is the symplectic matrix defined in Eq.~\eqref{eq:sym_m} with $N=1$. The eigenvalues of $A$ form two complex-conjugate pairs, $-\frac{\gamma}{2}\pm i(\omega+g)$ and $-\frac{\gamma}{2}\pm i(\omega-g)$, all with negative real parts, so $A$ is Hurwitz stable. Moreover, the steady-state mean vanishes, $\bm{\mu}_{ss}=0$, and the Lyapunov equation of Eq.~\eqref{eq:stationarity} is solved exactly by $\Sigma_{ss}=\nu_{ss}\mathbb{I}_4$ with $\nu_{ss}=\bar{n}+1/2$. Each mode therefore relaxes to the same thermal state as in Sec.~\ref{Example_II}, independently of the coupling $g$, because the inter-mode interaction only exchanges excitations between the modes and does not affect the thermal populations set by the reservoirs.

We prepare the two modes in the displaced two-mode squeezed state~\cite{Olivares.TEPJST.12}
\begin{equation}\label{eq:ex3_state}
    \ket{\psi_0}~=~\mathcal{U}_1(\alpha_1)\,\mathcal{U}_2(\alpha_2)\,\mathcal{S}_1(\zeta_1)\,\mathcal{S}_2(\zeta_2)\,\mathcal{S}_{12}(\zeta_{12})\ket{00},
\end{equation}
where $\ket{00}=\ket{0}\otimes\ket{0}$ denotes the two-mode vacuum state. The explicit definitions of the squeezing and displacement operators, together with the resulting first-order moment and covariance matrix, are collected in Appendix~\ref{app:ExampleIII_details}. Solving the moment equations of Eq.~\eqref{eq:moments} gives
\begin{equation}\label{eq:ex3_mu}
\bm{\mu}_t~=~e^{-\gamma t/2}O_t\,\bm{\mu}_0
\end{equation}
and
\begin{equation}\label{eq:ex3_sol}
\Sigma_t~=~\Sigma_{ss}+e^{-\gamma t}O_t\left[\Sigma_0-\Sigma_{ss}\right]O_t^T,
\end{equation}
where $O_t=\exp(\Omega Gt)$ is an orthogonal matrix, and the explicit forms of $O_t$, $\bm{\mu}_0$, and $\Sigma_0$ are given in Appendix~\ref{app:ExampleIII_details}. Here, $G$ is the matrix form of the Hamiltonian in Eq.~\eqref{eq:ex3_H}, and $\Omega$ is the symplectic matrix defined in Eq.~\eqref{eq:sym_m} with $N=2$.

\begin{figure}[t!]
 \centering
\includegraphics[width=1\columnwidth]{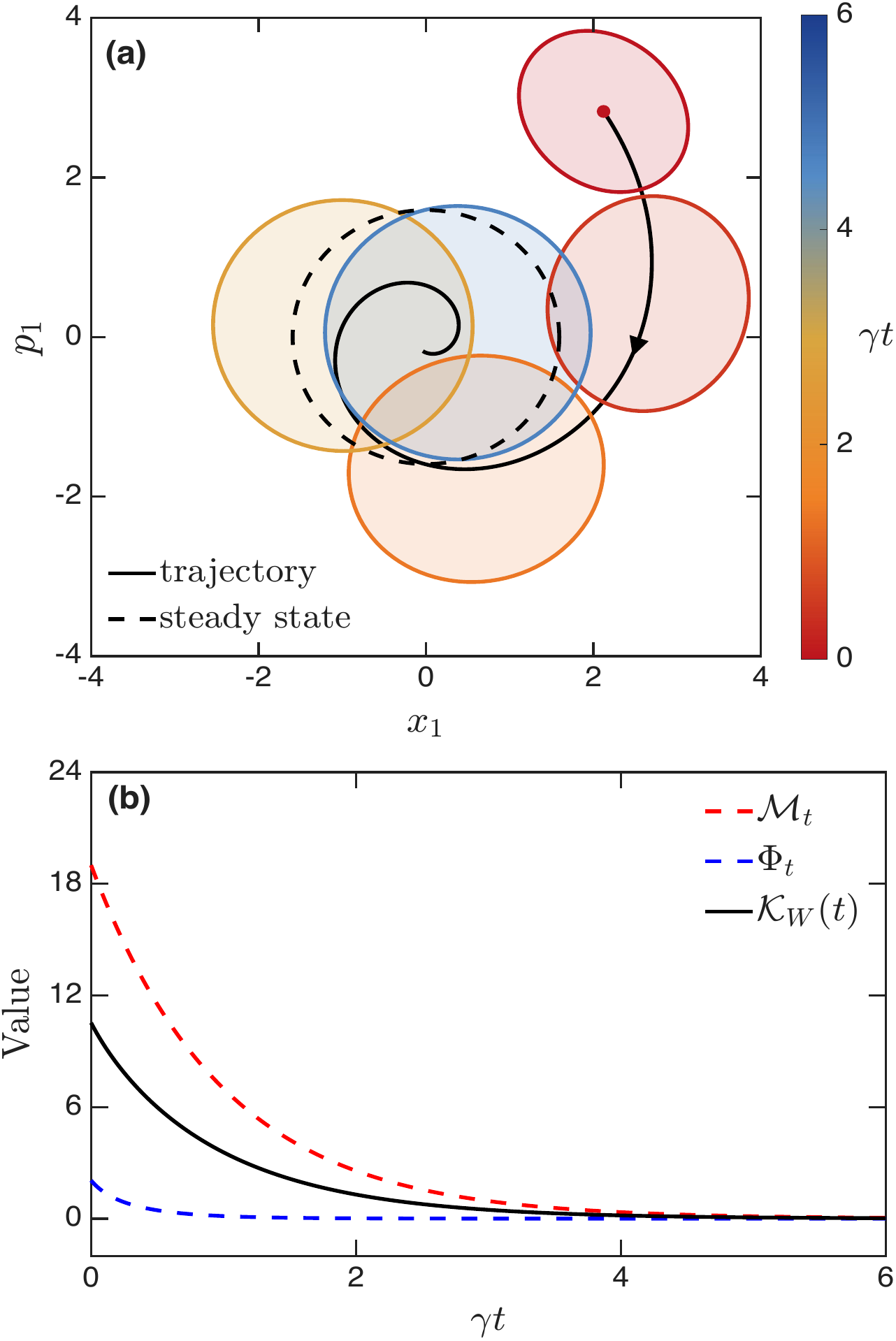} 
\caption{Evolution of coupled two modes, with each mode damped by its own thermal reservoir. (a) Evolution of the marginal Wigner function $W_t^{(1)}$ in the $(x_1,p_1)$ phase-space plane [cf. Eq.~(\ref{eq:Marginal})], with the color bar denoting the evolution time. The solid black curve is the centroid trajectory, and the dashed black circle marks the steady state $W_{ss}$. (b) Dynamics of the Wigner relative entropy $\mathcal{K}_W(t)$ (black solid curve), together with the contributions $\mathcal{M}_t$ (red dashed curve) and $\Phi_t$ (blue dashed curve). We adopt an initial displaced two-mode squeezed state $\ket{\psi_0}$ [cf. Eq.~(\ref{eq:ex3_state})] with $|\zeta_1|=0.1$, $|\zeta_2|=0.2$, $|\zeta_{12}|=0.3$, $\theta_1=\pi/2$, $\theta_2=3\pi/4$, $\theta_{12}=\pi/2$, and $\alpha_1=1.5+2i$, $\alpha_2=2+2i$. Other parameters are $\omega=\gamma=1$, $g=0.5$, and $\bar{n}=1$.}
\protect\label{fig:ExampleIII_A}
\end{figure}

To visualize these results, we present the dynamical behavior in Fig.~\ref{fig:ExampleIII_A}. Figure~\ref{fig:ExampleIII_A} (a) shows the evolution of the marginal Wigner function of mode $1$,
\begin{equation}\label{eq:Marginal}
    W_t^{(1)}(x_1,p_1)~=~\int_{-\infty}^{\infty}\int_{-\infty}^{\infty} W_t(x_1,p_1,x_2,p_2)\mathrm{d}x_2\mathrm{d}p_2
\end{equation}
in the $(x_1,p_1)$ phase-space plane. Since the initial state differs from the steady state in both its first-order and second-order moments, both the centroid and the covariance evolve during the relaxation. Consequently, the Wigner function undergoes both a displacement of its centroid and a deformation of its shape, as seen in Fig.~\ref{fig:ExampleIII_A} (a). Figure~\ref{fig:ExampleIII_A} (b) depicts the dynamics of the Wigner relative entropy and its two geometric contributions. We observe that both geometric contributions are nonvanishing and decay during the evolution, so neither can be neglected. The relaxation is therefore governed jointly by the displacement of the centroid and the deformation of the shape of the Wigner function.

Since $\Sigma_{ss}^{-1/2}=\nu_{ss}^{-1/2}\mathbb{I}_4$, the whitening transformation reduces to a scaling transformation, $\tilde{\bm{r}}=\nu_{ss}^{-1/2}\bm{r}$. The whitened covariance reads
\begin{equation}\label{eq:ex3_whitened}
\tilde{\Sigma}_t~=~\mathbb{I}_4+e^{-\gamma t}O_t\left[\tilde{\Sigma}_0-\mathbb{I}_4\right]O_t^T,
\end{equation}
where $\tilde{\Sigma}_0~=~\Sigma_0/\nu_{ss}$. Since $O_t$ is orthogonal, this transformation leaves the spectrum invariant, and the eigenvalues of $\tilde{\Sigma}_t$ are
\begin{equation}\label{eq:ex3_lam}
\lambda_m(t)~=~1+e^{-\gamma t}\left[\lambda_m(0)-1\right],
\end{equation}
where $m = 1,\dots,4$ and $\lambda_m(0)$ are the eigenvalues of $\tilde{\Sigma}_0$. The spectrum of $\tilde{\Sigma}_t$ is independent of $\omega$ and $g$, since $O_t$ is orthogonal, and carries the entire dependence on the squeezing strengths $|\zeta_1|$, $|\zeta_2|$, $|\zeta_{12}|$, on the phases $\theta_1$, $\theta_2$, $\theta_{12}$, and on the mean occupation number $\bar{n}$. For this model, both geometric contributions are nonvanishing. The two terms in Eq.~\eqref{eq:decomposition} read
\begin{equation}\label{eq:ex3_M}
\mathcal{M}_t~=~\bm{\mu}_t^T\Sigma_{ss}^{-1}\bm{\mu}_t~=~\frac{2e^{-\gamma t}}{\nu_{ss}}\left(|\alpha_1|^2+|\alpha_2|^2\right),
\end{equation}
and
\begin{equation}\label{eq:ex3_Phi}
\Phi_t~=~\sum_{m=1}^{4}\left[\lambda_m(t)-\ln\lambda_m(t)-1\right].
\end{equation}
Unlike the previous two examples, in which one of the two contributions vanishes identically, here both $\mathcal{M}_t$ and $\Phi_t$ are nonvanishing. Consequently, the displacement and deformation channels are both activated, and the Wigner relative entropy is given by $\mathcal{K}_W(t)=(\mathcal{M}_t+\Phi_t)/2$. The relaxation is therefore governed jointly by the two channels, and the corresponding rate and mean time can be evaluated numerically from the survival probability $p_W(t)=\mathcal{K}_W(t)/\mathcal{K}_W(0)$.

\begin{figure*}
\centering
\includegraphics[width=2\columnwidth]{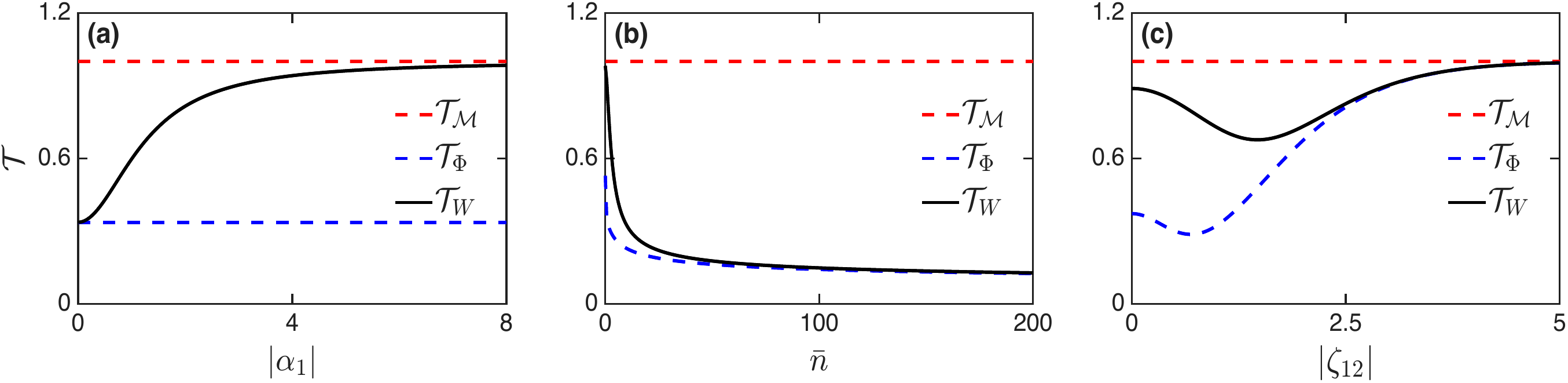} 
\caption{Mean relaxation times $\mathcal{T}_{\mathcal{M}}$ (red dashed), $\mathcal{T}_{\Phi}$ (blue dashed), and $\mathcal{T}_{\mathrm{W}}$ (black solid) as functions of (a) the displacement amplitude $|\alpha_{1}|$, (b) the mean occupation number $\bar{n}$, and (c) the two-mode squeezing strength $|\zeta_{12}|$. We adopt an initial displaced two-mode squeezed state $\ket{\psi_0}$ [cf. Eq.~(\ref{eq:ex3_state})] with $|\zeta_1|=0.1$, $|\zeta_2|=0.2$, $|\zeta_{12}|=0.3$, $\theta_1=\pi/2$, $\theta_2=3\pi/4$, $\theta_{12}=\pi/2$, and $\alpha_1=1.5+2i$, $\alpha_2=0$. Other parameters are $\omega=\gamma=1$, $g=0.5$, and $\bar{n}=1$.}
\protect\label{fig:ExampleIII_B}
\end{figure*}

To examine the parameter dependence of the relaxation, we plot in Fig.~\ref{fig:ExampleIII_B} the mean relaxation times $\mathcal{T}_\mathcal{M}$, $\mathcal{T}_\Phi$, and $\mathcal{T}_W$ as functions of different system parameters. In Fig.~\ref{fig:ExampleIII_B} (a), we show the dependence on the displacement amplitude $|\alpha_1|$. While both relaxation times $\mathcal{T}_\mathcal{M}$ and $\mathcal{T}_\Phi$ remain constant, the total mean time $\mathcal{T}_W$ increases monotonically from the deformation-dominated value $\mathcal{T}_\Phi$ and gradually approaches the displacement-dominated limit $\mathcal{T}_\mathcal{M}$. This indicates that a stronger initial displacement enhances the relative weight of the displacement channel in the total relaxation. Note that the choice between $|\alpha_1|$ and $|\alpha_2|$ makes no difference, as they enter the first-order contribution symmetrically. Figure~\ref{fig:ExampleIII_B} (b) depicts the dependence on the mean occupation number $\bar{n}$. As $\bar{n}$ increases, $\mathcal{T}_\Phi$ decreases rapidly, and $\mathcal{T}_W$ closely follows $\mathcal{T}_\Phi$ before both converge to a lower common value. This shows that thermal noise significantly accelerates the relaxation, with the deformation channel dominating the total behavior in this regime. Figure~\ref{fig:ExampleIII_B} (c) illustrates the dependence on the two-mode squeezing strength $|\zeta_{12}|$. Here, $\mathcal{T}_\Phi$ exhibits a nonmonotonic behavior with a minimum at intermediate squeezing, and $\mathcal{T}_W$ inherits this feature while remaining bounded by the two channel times. Varying $|\zeta_1|$ or $|\zeta_2|$ instead of $|\zeta_{12}|$ yields a similar qualitative dependence.

The bounds on the relaxation rates and times can be derived analytically. Given $\tilde{D}=\Sigma_{ss}^{-1/2}D\,\Sigma_{ss}^{-1/2}=\gamma\mathbb{I}_4$, the rate bounds satisfy $\xi_{\min}=\xi_{\max}=\gamma$. Furthermore, since $\Sigma_{ss}=\nu_{ss}\mathbb{I}_4=(\bar{n}+1/2)\mathbb{I}_4$, we have $1 + 4\nu_{ss}^2=4\bar{n}^2 + 4\bar{n} +2$, yielding the mean-time bounds
\begin{equation}
   \frac{1}{\xi_{\min}}=\frac{1}{\gamma},\quad
    \frac{1}{(1+4\nu_{ss}^2)\xi_{\max}}=\frac{1}{(4\bar{n}^2+4\bar{n}+2)\gamma}.
\end{equation}
We focus directly on the relative weights of $\mathcal{T}_{\mathcal{M}}$ and $\mathcal{T}_\Phi$, which more transparently reveal the intrinsic relaxation mechanism.

\section{Conclusions}\label{sec:conclusion}
In this paper, we have established a geometric description of the irreversibility characterized by the Wigner relative entropy in multimode Gaussian continuous-variable systems. Specifically, we show that the Wigner relative entropy separates into independent contributions determined solely by the first-order moments or by the covariance matrix. Whitening the stationary distribution makes their geometric meaning explicit: they quantify the displacement of the centroid and the deformation of the covariance ellipsoid relative to the steady state. Both contributions decrease monotonically and yield separately nonnegative contributions to the Wigner entropy production rate associated with relaxation.

By interpreting the normalized decay functions as survival functions, we define the instantaneous relaxation rates and mean relaxation times of each channel and of the total relative entropy. We further derive bounds on the instantaneous relaxation rates and mean relaxation times. These bounds are independent of the initial Gaussian preparation and are determined by the spectrum of the whitened diffusion matrix and by the steady-state covariance. Together, these results connect the geometric origins of Gaussian irreversibility to quantitative constraints on relaxation timescales. We demonstrate the results in three representative models showing pure displacement, pure deformation, and relaxation involving both channels.


\section*{Acknowledgments}
J.L. acknowledges support from the National Natural Science Foundation of China (Grant No. 12205179), the Shanghai Pujiang Program (Grant No. 22PJ1403900) and the Shanghai Science and Technology Innovation Action Plan (Grant No. 24LZ1400800).

\appendix

\section{A conserved quantity}\label{app:proof_CQ}
\renewcommand{\theequation}{A\arabic{equation}}
\setcounter{equation}{0}
\renewcommand{\thefigure}{A\arabic{figure}}
\setcounter{figure}{0}
In this appendix we show in detail that the Gaussian dissipative dynamics governed by Eq.~\eqref{eq:lindblad} supports the conserved quantity $\mathcal{Q}_t$ defined in Eq.~\eqref{eq:Qdef}. The derivation proceeds in three steps: (i) we rewrite the moment equations in terms of the deviations from the steady state; (ii) we differentiate $\mathcal{Q}_t$ using the product rule and the derivative of an inverse matrix; and (iii) we show that all terms cancel identically.

We start from the moment equations~\eqref{eq:moments},
\begin{align}
 \frac{d \bm{\mu}_t}{dt} &~=~ A\bm{\mu}_t,\label{eq:app_mu}\\
 \frac{d \Sigma_t}{dt} &~=~ A\Sigma_t + \Sigma_t A^T + D,\label{eq:app_Sigma}
\end{align}
and from the stationarity condition~\eqref{eq:stationarity},
\begin{equation}\label{eq:app_stat}
A\Sigma_{ss} + \Sigma_{ss} A^T + D~=~0.
\end{equation}
Subtracting Eq.~\eqref{eq:app_stat} from Eq.~\eqref{eq:app_Sigma} eliminates the diffusion matrix $D$ and yields the dynamics of the covariance deviation $\Sigma_t-\Sigma_{ss}$,
\begin{equation}\label{eq:app_dSigma}
\frac{d}{dt}\left(\Sigma_t-\Sigma_{ss}\right)
~=~ A\left(\Sigma_t-\Sigma_{ss}\right)+\left(\Sigma_t-\Sigma_{ss}\right)A^T.
\end{equation}
Since the steady-state first moment vanishes, $\bm{\mu}_{ss}=0$, Eq.~\eqref{eq:app_mu} can be written as
\begin{equation}\label{eq:app_dmu}
\frac{d}{dt}\left(\bm{\mu}_t-\bm{\mu}_{ss}\right)
~=~ A\left(\bm{\mu}_t-\bm{\mu}_{ss}\right).
\end{equation}
For notational brevity, we introduce the deviations
\begin{equation}
\delta\bm{\mu}_t\equiv\bm{\mu}_t-\bm{\mu}_{ss},
\quad
\delta\Sigma_t\equiv\Sigma_t-\Sigma_{ss},
\end{equation}
so that Eqs.~\eqref{eq:app_dmu} and \eqref{eq:app_dSigma} become
\begin{align}\label{eq:app_dev}
\frac{d}{dt}\delta\bm{\mu}_t &~=~ A\,\delta\bm{\mu}_t,\\
\frac{d}{dt}\delta\Sigma_t &~=~ A\,\delta\Sigma_t+\delta\Sigma_t\,A^T.
\end{align}
The quantity of interest is
\begin{equation}\label{eq:app_Q}
\mathcal{Q}_t~=~\delta\bm{\mu}_t^T\,\delta\Sigma_t^{-1}\,\delta\bm{\mu}_t,
\end{equation}
which is well defined whenever $\delta\Sigma_t$ is invertible.

We now differentiate Eq.~\eqref{eq:app_Q} with respect to time. Using the product rule,
\bea\label{eq:app_dQ_1}
\frac{d\mathcal{Q}_t}{dt}
 &=& 
\left(\frac{d}{dt}\delta\bm{\mu}_t\right)^T\delta\Sigma_t^{-1}\delta\bm{\mu}_t
+
\delta\bm{\mu}_t^T\left(\frac{d}{dt}\delta\Sigma_t^{-1}\right)\delta\bm{\mu}_t\nonumber\\
&&+
\delta\bm{\mu}_t^T\delta\Sigma_t^{-1}\left(\frac{d}{dt}\delta\bm{\mu}_t\right).
\eea
The derivative of the inverse matrix follows from differentiating $\delta\Sigma_t^{-1}\delta\Sigma_t=\mathbb{I}$,
\begin{equation}\label{eq:app_dinv}
\frac{d}{dt}\delta\Sigma_t^{-1}
~=~
-\delta\Sigma_t^{-1}\left(\frac{d}{dt}\delta\Sigma_t\right)\delta\Sigma_t^{-1}.
\end{equation}
Inserting the covariance dynamics~Eq.~\eqref{eq:app_dev} into Eq.~\eqref{eq:app_dinv} gives
\begin{align}\label{eq:app_dinv2}
\frac{d}{dt}\delta\Sigma_t^{-1}
~&=~
-\delta\Sigma_t^{-1}\left(A\,\delta\Sigma_t+\delta\Sigma_t\,A^T\right)\delta\Sigma_t^{-1}\nonumber\\
~&=~
-\delta\Sigma_t^{-1}A-A^T\delta\Sigma_t^{-1}.
\end{align}
Similarly, inserting the first-order-moment dynamics Eq.~\eqref{eq:app_dev} into the first and third terms of Eq.~\eqref{eq:app_dQ_1} yields
\begin{equation}\label{eq:app_terms}
\left(\frac{d}{dt}\delta\bm{\mu}_t\right)^T\delta\Sigma_t^{-1}\delta\bm{\mu}_t
~=~
\delta\bm{\mu}_t^T A^T\,\delta\Sigma_t^{-1}\,\delta\bm{\mu}_t,
\end{equation}
and
\begin{equation}\label{eq:app_terms2}
\delta\bm{\mu}_t^T\delta\Sigma_t^{-1}\left(\frac{d}{dt}\delta\bm{\mu}_t\right)
~=~
\delta\bm{\mu}_t^T\,\delta\Sigma_t^{-1}A\,\delta\bm{\mu}_t.
\end{equation}
Substituting Eqs.~\eqref{eq:app_dinv2}--\eqref{eq:app_terms2} into Eq.~\eqref{eq:app_dQ_1}, we obtain
\bea\label{eq:app_dQ_2}
\frac{d\mathcal{Q}_t}{dt}
&=&
\delta\bm{\mu}_t^T A^T\,\delta\Sigma_t^{-1}\,\delta\bm{\mu}_t
+
\delta\bm{\mu}_t^T\left(-\delta\Sigma_t^{-1}A-A^T\delta\Sigma_t^{-1}\right)\delta\bm{\mu}_t\nonumber\\
&&+
\delta\bm{\mu}_t^T\,\delta\Sigma_t^{-1}A\,\delta\bm{\mu}_t\nonumber\\
&=&
\delta\bm{\mu}_t^T A^T\,\delta\Sigma_t^{-1}\,\delta\bm{\mu}_t
-
\delta\bm{\mu}_t^T\,\delta\Sigma_t^{-1}A\,\delta\bm{\mu}_t\nonumber\\
&&-
\delta\bm{\mu}_t^T A^T\,\delta\Sigma_t^{-1}\,\delta\bm{\mu}_t
+
\delta\bm{\mu}_t^T\,\delta\Sigma_t^{-1}A\,\delta\bm{\mu}_t\nonumber\\
&=& 0.
\eea
Therefore,
\begin{equation}\label{eq:app_conserved}
\frac{d\mathcal{Q}_t}{dt}~=~0,
\end{equation}
so that $\mathcal{Q}_t$ is conserved along the Gaussian dissipative dynamics and we can drop the subscript $t$. This conservation law shows that, although the first- and second-order moments obey decoupled equations of motion, their deviations from the steady state remain correlated through the conserved quantity $\mathcal{Q}$.

\section{Decomposition of Wigner relative entropy}\label{app:WRE}
\renewcommand{\theequation}{B\arabic{equation}}
\setcounter{equation}{0}
\renewcommand{\thefigure}{B\arabic{figure}}
\setcounter{figure}{0}
For Gaussian states, the Wigner relative entropy can be evaluated in closed form. To this end, we write the normalization factor of the transient Wigner function as $\mathcal{N}_t\equiv(2\pi)^{-N}[\det(\Sigma_t)]^{-1/2}$, so that
\begin{equation}\label{eq:app_Wt}
W_t(\bm{r})~=~\mathcal{N}_t\exp\left[-\frac{1}{2}(\bm{r}-\bm{\mu}_t)^T\Sigma_t^{-1}(\bm{r}-\bm{\mu}_t)\right],
\end{equation}
while the steady-state Wigner function, with $\bm{\mu}_{ss}=0$, reads
\begin{equation}\label{eq:app_Wss}
W_{ss}(\bm{r})~=~\mathcal{N}_{ss}\exp\left[-\frac{1}{2}\bm{r}^T\Sigma_{ss}^{-1}\bm{r}\right],
\end{equation}
with $\mathcal{N}_{ss}\equiv(2\pi)^{-N}[\det(\Sigma_{ss})]^{-1/2}$. Inserting Eqs.~\eqref{eq:app_Wt} and~\eqref{eq:app_Wss} into the definition~\eqref{eq:WRE_def} of the Wigner relative entropy gives
\begin{equation}\label{eq:app_logratio}
\ln\frac{W_t}{W_{ss}}~=~\frac{1}{2}\left[\bm{r}^T\Sigma_{ss}^{-1}\bm{r}-(\bm{r}-\bm{\mu}_t)^T\Sigma_t^{-1}(\bm{r}-\bm{\mu}_t)\right]+\ln\frac{\mathcal{N}_t}{\mathcal{N}_{ss}}.
\end{equation}
Multiplying Eq.~\eqref{eq:app_logratio} by $W_t$ and integrating term by term over $\mathbb{R}^{2N}$, we use three elementary properties of Gaussian distributions: the normalization $\int_{\mathbb{R}^{2N}} W_t\,d^{2N}\bm{r}=1$; the vanishing of the first centered moment, $\int_{\mathbb{R}^{2N}}(\bm{r}-\bm{\mu}_t)W_t\,d^{2N}\bm{r}=0$; and the second-moment identity
\begin{equation}\label{eq:app_quadratic}
\int_{\mathbb{R}^{2N}}(\bm{r}-\bm{\mu}_t)^T\Sigma_t^{-1}(\bm{r}-\bm{\mu}_t)W_t\,d^{2N}\bm{r}
~=~\mathrm{Tr}\left(\Sigma_t^{-1}\Sigma_t\right)~=~2N,
\end{equation}
where the first equality follows from the standard Gaussian expectation $\mathbb{E}[\bm{x}^T A\bm{x}]=\mathrm{Tr}(A\Sigma)$ for a zero-mean Gaussian vector $\bm{x}$ with covariance $\Sigma$, and the second equality uses $\mathrm{Tr}(\mathbb{I}_{2N})=2N$. The remaining integral is
\begin{equation}\label{eq:app_rSigma_ss_r}
\int_{\mathbb{R}^{2N}}\left(\bm{r}^T\Sigma_{ss}^{-1}\bm{r}\right)W_t\,d^{2N}\bm{r}
~=~\bm{\mu}_t^T\Sigma_{ss}^{-1}\bm{\mu}_t+\mathrm{Tr}\left(\Sigma_{ss}^{-1}\Sigma_t\right),
\end{equation}
which follows from writing $\bm{r}=\bm{\mu}_t+(\bm{r}-\bm{\mu}_t)$ and using the vanishing of the first centered moment together with the second-moment identity above. Finally, the normalization ratio contributes
\bea\label{eq:app_normratio}
\ln\frac{\mathcal{N}_t}{\mathcal{N}_{ss}}
 &=& -\frac{1}{2}\ln\det(\Sigma_t)+\frac{1}{2}\ln\det(\Sigma_{ss})\nonumber\\
&=& -\frac{1}{2}\ln\det\left(\Sigma_{ss}^{-1}\Sigma_t\right).
\eea
Assembling Eqs.~\eqref{eq:app_quadratic}--\eqref{eq:app_normratio}, we obtain
\begin{equation}\label{eq:WRE_closed}
\mathcal{K}_W\left[W_t\|W_{ss}\right]~=~\frac{1}{2}\left[\mathcal{M}_t+\Phi_t\right],
\end{equation}
where
\begin{equation}\label{eq:app_M}
\mathcal{M}_t~=~\bm{\mu}_t^T\Sigma_{ss}^{-1}\bm{\mu}_t
\end{equation}
and
\begin{equation}\label{eq:app_Phi}
\Phi_t~=~\mathrm{Tr}\left(\Sigma_{ss}^{-1}\Sigma_t\right)-\ln\det\left(\Sigma_{ss}^{-1}\Sigma_t\right)-2N.
\end{equation}
This completes the derivation of the decomposition in Eq.~\eqref{eq:decomposition}.

\section{Properties of the decomposition in whitened coordinates}\label{app:whitened}
\renewcommand{\theequation}{C\arabic{equation}}
\setcounter{equation}{0}
\renewcommand{\thefigure}{C\arabic{figure}}
\setcounter{figure}{0}
Introducing the whitening transformation $\tilde{\bm{r}}= \Sigma_{ss}^{-1/2}\bm{r}$ of Eq.~\eqref{eq:whitening}, the moment equations of Eq.~\eqref{eq:moments} become
\begin{align}\label{eq:B_moments}
\frac{d\tilde{\bm{\mu}}_t}{dt}&~=~\tilde{A}\tilde{\bm{\mu}}_t,\nonumber\\ 
 \frac{d \tilde{\Sigma}_t}{dt} &~=~ \tilde{A}\tilde{\Sigma}_t+\tilde{\Sigma}_t\tilde{A}^T+\tilde{D},
\end{align}
where $\tilde{A}=\Sigma_{ss}^{-1/2}A\,\Sigma_{ss}^{1/2}$ and $\tilde{D}=\Sigma_{ss}^{-1/2}D\,\Sigma_{ss}^{-1/2}$. The steady-state relation of Eq.~\eqref{eq:stationarity} then reads $\tilde{A}+\tilde{A}^T+\tilde{D}=0$, where we have used $\tilde{\Sigma}_{ss}=\mathbb{I}$.

\subsection{Non-negativity}
Here we show that both contributions are nonnegative.

For the first-order-moment term, in whitened coordinates,
\begin{equation}
\mathcal{M}_t~=~\bm{\mu}_t^T\Sigma_{ss}^{-1}\bm{\mu}_t~=~\|\tilde{\bm{\mu}}_t\|^2~\ge~0,
\end{equation}
where $\|\bm{v}\|^2\equiv\bm{v}^T\bm{v}$ denotes the squared Euclidean norm, with equality only when $\tilde{\bm{\mu}}_t=0$.

For the covariance term, in whitened coordinates,
\begin{equation}
    \begin{aligned}\label{eq:B_Phi}
        \Phi_t ~=&~\mathrm{Tr}(\Sigma_{ss}^{-1}\Sigma_t) -\ln\left[\det (\Sigma_{ss}^{-1}\Sigma_t )\right]-2N  \\
        =&~\mathrm{Tr} (\tilde{\Sigma}_t )-\ln\left[\det (\tilde{\Sigma}_t )\right]-2N.
\end{aligned}
\end{equation}
Diagonalizing $\tilde{\Sigma}_t=R\Lambda R^T$, with $R^TR=\mathbb{I}$ and $\Lambda=\mathrm{diag}(\lambda_1,\dots,\lambda_{2N})$, we obtain
\begin{equation}\label{eq:B_Phi_eigen}
\Phi_t~=~\sum_{m=1}^{2N}\left(\lambda_m-\ln\lambda_m-1\right)~\ge~0,
\end{equation}
since $x-\ln x-1\ge 0$ for $x>0$, with equality if and only if $\lambda_m=1$ for all $m$.

\subsection{Monotonicity}
Here we show that both contributions decrease monotonically. Using the moment equations, we derive the derivatives in Eqs.~\eqref{eq:dMdt} and~\eqref{eq:dPhidt} through a matrix-based proof. For the covariance term, an eigenvalue analysis provides a more detailed proof.

\subsubsection{Matrix-based proof}
For the first-order-moment term, differentiating $\mathcal{M}_t=\|\tilde{\bm{\mu}}_t\|^2$ and using $d\tilde{\bm{\mu}}_t/dt=\tilde{A}\tilde{\bm{\mu}}_t$, we obtain
\begin{equation}
\frac{d\mathcal{M}_t}{dt}~=~\tilde{\bm{\mu}}_t^T\left[\tilde{A}+\tilde{A}^T\right]\tilde{\bm{\mu}}_t .
\end{equation}
Using the steady-state relation $\tilde{A}+\tilde{A}^T+\tilde{D}=0$, this becomes
\begin{equation}
\frac{d\mathcal{M}_t}{dt}~=~-\tilde{\bm{\mu}}_t^T\tilde{D}\tilde{\bm{\mu}}_t~=~-\|\tilde{D}^{1/2}\tilde{\bm{\mu}}_t\|^2~\le~0,
\end{equation}
since $\tilde{D}>0$. The first-order-moment term is therefore nonnegative and decreases monotonically.

For the covariance term, differentiating Eq.~\eqref{eq:B_Phi} and using $d(\ln[\det(\tilde{\Sigma}_t)])/dt=\mathrm{Tr}[\tilde{\Sigma}_t^{-1}\cdot d\tilde{\Sigma}_t/dt]$, we have
\begin{equation}
    \begin{aligned}
        \frac{d\Phi_t}{dt}~&=~\mathrm{Tr}\left[\left(\mathbb{I}-\tilde{\Sigma}_t^{-1}\right)\frac{d\tilde{\Sigma}_t}{dt}\right] \\
        &=~\mathrm{Tr}\left[\left(\mathbb{I}-\tilde{\Sigma}_t^{-1}\right)\left(\tilde{A}\tilde{\Sigma}_t+\tilde{\Sigma}_t\tilde{A}^T+\tilde{D}\right)\right].
    \end{aligned}
\end{equation}
Expanding and using the cyclic property of the trace,
\begin{equation}
    \begin{aligned}
        \frac{d\Phi_t}{dt}~&=~\mathrm{Tr}[\tilde{A}\tilde{\Sigma}_t]+\mathrm{Tr}[\tilde{\Sigma}_t\tilde{A}^T]+\mathrm{Tr}[\tilde{D}]\\
        &~~~-2\mathrm{Tr}[\tilde{A}]-\mathrm{Tr}[\tilde{\Sigma}_t^{-1}\tilde{D}].
    \end{aligned}
\end{equation}
Using the steady-state relation $\tilde{A}+\tilde{A}^T+\tilde{D}=0$ and taking traces after multiplying by the appropriate matrices, we obtain $\mathrm{Tr}[\tilde{A}\tilde{\Sigma}_t]=\mathrm{Tr}[\tilde{\Sigma}_t\tilde{A}^T]=-\mathrm{Tr}[\tilde{D}\tilde{\Sigma}_t]/2$ and $\mathrm{Tr}[\tilde{A}]=-\mathrm{Tr}[\tilde{D}]/2$. Substituting these expressions gives
\begin{equation}
\frac{d\Phi_t}{dt}~=~-\mathrm{Tr}[\tilde{D}\tilde{\Sigma}_t]+2\mathrm{Tr}[\tilde{D}]-\mathrm{Tr}[\tilde{\Sigma}_t^{-1}\tilde{D}].
\end{equation}
This expression can be factored as
\begin{equation}
    \begin{aligned}
        \frac{d\Phi_t}{dt}~&=~-\mathrm{Tr}\left[\left(\tilde{\Sigma}_t^{-1}-\mathbb{I}\right)\tilde{D}\left(\tilde{\Sigma}_t^{-1}-\mathbb{I}\right)\tilde{\Sigma}_t\right]\\
        &=~-\left\|\tilde{D}^{1/2}\left(\tilde{\Sigma}_t^{-1/2}-\tilde{\Sigma}_t^{1/2}\right)\right\|_F^2~\le~0,
    \end{aligned}
\end{equation}
where $\|X\|_F^2\equiv\mathrm{Tr}(X^TX)$ denotes the squared Frobenius norm. The covariance term is therefore nonnegative and decreases monotonically.

\subsubsection{Eigenvalue proof}
Alternatively, monotonicity can be established from the spectral dynamics. Denoting by $\bm{v}_m$ the $m$th eigenvector of $\tilde{\Sigma}_t$, we differentiate $\tilde{\Sigma}_t\bm{v}_m=\lambda_m\bm{v}_m$ and contract with $\bm{v}_m^T$ to obtain
\begin{equation}
\frac{d\lambda_m}{dt}~=~\bm{v}_m^T\frac{d\tilde{\Sigma}_t}{dt}\bm{v}_m,
\end{equation}
where $\bm{v}_m^T\,d\bm{v}_m/dt=0$ follows from the normalization $\bm{v}_m^T\bm{v}_m=1$. Substituting the whitened moment equation gives
\begin{equation}
\frac{d\lambda_m}{dt}~=~\lambda_m\cdot \bm{v}_m^T\left[\tilde{A}+\tilde{A}^T\right]\bm{v}_m+\bm{v}_m^T\tilde{D}\bm{v}_m.
\end{equation}
Using $\tilde{A}+\tilde{A}^T=-\tilde{D}$, this reduces to
\begin{equation}
\frac{d\lambda_m}{dt}~=~\left(1-\lambda_m\right)\cdot \bm{v}_m^T\tilde{D}\bm{v}_m.
\end{equation}
Since $\tilde{D}>0$ and $\bm{v}_m\neq\bm{0}$, it follows that $\bm{v}_m^T\tilde{D}\bm{v}_m>0$. Hence,
\begin{equation}
\frac{d\lambda_m}{dt}~\begin{cases}
<~0,&\mathrm{for}~\lambda_m>1,\\
=~0,&\mathrm{for}~\lambda_m=1,\\
>~0,&\mathrm{for}~\lambda_m<1,
\end{cases}
\end{equation}
so that each eigenvalue approaches unity monotonically. Differentiating Eq.~\eqref{eq:B_Phi} and using $d\lambda_m/dt=(1-\lambda_m)\bm{v}_m^T\tilde{D}\bm{v}_m$ yields
\begin{equation}
    \begin{aligned}
        \frac{d\Phi_t}{dt}~&=~\sum_{m=1}^{2N}\left(1-\frac{1}{\lambda_m}\right)\frac{d\lambda_m}{dt} \\
    &=~-\sum_{m=1}^{2N}\frac{\left(1-\lambda_m\right)^2}{\lambda_m}\,\bm{v}_m^T\tilde{D}\bm{v}_m~\le~0.
    \end{aligned}
\end{equation}
Each term is manifestly nonpositive, confirming the monotonic decay of $\Phi$ from the spectral decomposition.

\section{Bounds on relaxation rates}\label{app:time}
\renewcommand{\theequation}{D\arabic{equation}}
\setcounter{equation}{0}
\renewcommand{\thefigure}{D\arabic{figure}}
\setcounter{figure}{0}
In this appendix, we present a detailed derivation of the bounds on the relaxation rates of the displacement and deformation channels in the main text of Eqs.~\eqref{eq:rM_bound} and~\eqref{eq:rPhi_bound}.

\subsection{Displacement channel}
In the whitened coordinates, the instantaneous rate of displacement is given by
\begin{equation}
    r_{\mathcal{M}}(t)~=~\frac{\Pi_{\mathcal{M}}(t)}{\mathcal{M}_t}
    ~=~\frac{\tilde{\bm{\mu}}_t^T\tilde{D}\tilde{\bm{\mu}}_t}
    {\|\tilde{\bm{\mu}}_t\|^2},
\end{equation}
which is the Rayleigh quotient~\cite{horn.B.12} of $\tilde{D}$ evaluated at $\tilde{\bm{\mu}}_t$. Since $\tilde{D}$ is symmetric with smallest and largest eigenvalues $\xi_{\min}$ and $\xi_{\max}$, every nonzero vector $\bm{v}$ satisfies
\begin{equation}
    \xi_{\min}~\le~\frac{\bm{v}^T\tilde{D}\bm{v}}{\|\bm{v}\|^2}~\le~\xi_{\max}.
\end{equation}
Substituting $\bm{v}=\tilde{\bm{\mu}}_t$ (with $\tilde{\bm{\mu}}_t\neq0$) into this inequality yields the two-sided bound
\begin{equation}
    \xi_{\min}~\le~r_{\mathcal{M}}(t)~\le~\xi_{\max}.
\end{equation}
Equality in the lower bound holds if and only if $\tilde{\bm{\mu}}_t$ lies in the eigenspace of $\tilde{D}$ associated with $\xi_{\min}$, and equality in the upper bound holds if and only if $\tilde{\bm{\mu}}_t$ lies in the eigenspace associated with $\xi_{\max}$. In the degenerate case $\xi_{\min}=\xi_{\max}$, $\tilde{D}$ is a scalar matrix, the Rayleigh quotient is independent of $\tilde{\bm{\mu}}_t$, and both bounds are attained for every nonzero $\tilde{\bm{\mu}}_t$.

\subsection{Deformation channel}
In the whitened coordinates, the instantaneous rate of deformation is given by
\begin{equation}
    r_{\Phi}(t)~=~\frac{\Pi_{\Phi}(t)}{\Phi_t}~=~\frac{1}{\Phi_t}\cdot\mathrm{Tr}\left[\tilde{D}\left(\tilde{\Sigma}_t^{-1/2}
    -\tilde{\Sigma}_t^{1/2}\right)^2\right],
\end{equation}
To analyze this expression, we diagonalize $\tilde{\Sigma}_t$ in an orthonormal eigenbasis $\{\bm{v}_m\}_{m=1}^{2N}$ with positive eigenvalues $\lambda_m$, so that $\tilde{\Sigma}_t=\sum_m\lambda_m\bm{v}_m\bm{v}_m^T$. Here and below, $\sum_m$ denotes $\sum_{m=1}^{2N}$. Although both $\lambda_m$ and $\bm{v}_m$ depend on time through $\tilde{\Sigma}_t$, we omit their explicit time dependence for notational brevity. In this basis, $\tilde{\Sigma}_t^{-1/2}-\tilde{\Sigma}_t^{1/2}$ is diagonal with entries $\lambda_m^{-1/2}-\lambda_m^{1/2}$, and the trace reduces to
\begin{equation}
    r_{\Phi}(t)~=~\frac{\sum_m \varphi_m(t)\,\bm{v}_m^T\tilde{D}\bm{v}_m}{\sum_m\phi_m(t)},
\end{equation}
where $ \varphi_m(t)\equiv\lambda_m+\lambda_m^{-1}-2$ and $\phi_m(t)\equiv\lambda_m-\ln\lambda_m-1$. 

\subsubsection{The lower bound}
Since each eigenvector $\bm{v}_m$ is normalized, the quantity $\bm{v}_m^T\tilde{D}\bm{v}_m$ is the Rayleigh quotient of $\tilde{D}$ evaluated at $\bm{v}_m$, so the spectral bound for $\tilde{D}$ gives $\bm{v}_m^T\tilde{D}\bm{v}_m \ge \xi_{\min}$. Moreover, we have
\begin{equation}
    \varphi_m(t)-\phi_m(t)~=~\ln\lambda_m+\lambda_m^{-1}-1~\ge~0,
\end{equation}
with equality if and only if $\lambda_m=1$, and $\phi_m(t)\ge0$ for all $\lambda_m>0$. Hence $\varphi_m(t)\ge\phi_m(t)\ge0$, and combining these facts yields
\begin{equation}\label{app:rPhi_lowwer}
    r_{\Phi}(t)~\ge~\xi_{\min}\frac{\sum_m\varphi_m(t)}{\sum_m\phi_m(t)}~\ge~\xi_{\min}.
\end{equation}
Equality in this chain of inequalities requires both inequalities to hold as equalities. The first becomes an equality if and only if all $\bm{v}_m$ with $\lambda_m\neq1$ lie in the eigenspace of $\tilde{D}$ associated with $\xi_{\min}$. The second becomes an equality if and only if $\varphi_m(t)=\phi_m(t)$ for all $m$, which means $\lambda_m=1$ for every $m$ and hence $\tilde{\Sigma}_t=\mathbb{I}$. Note that when the second inequality is saturated, $\lambda_m=1$ for all $m$, so no $\bm{v}_m$ with $\lambda_m\neq1$ remains and the equality condition for the first inequality is automatically satisfied. At this point, however, the deformation rate $r_{\Phi}$ is no longer defined, since its denominator vanishes. Equivalently, for the Gaussian dissipative dynamics governed by Eq.~\eqref{eq:lindblad}, the condition $\tilde{\Sigma}_t=\mathbb{I}$, which is equivalent to $\Sigma_t=\Sigma_{ss}$, means that the covariance has reached the steady state, and it is then meaningless to speak of instantaneous relaxation rates. Consequently, whenever the state is away from the steady state, the inequality in Eq.~\eqref{app:rPhi_lowwer} is loose. 

\subsubsection{The upper bound}
Since the spectral bound for $\tilde{D}$ gives $\bm{v}_m^T\tilde{D}\bm{v}_m\le\xi_{\max}$, the instantaneous rate of deformation satisfies
\begin{equation}
    r_{\Phi}(t)~\le~\xi_{\max}\frac{\sum_m\varphi_m(t)}{\sum_m\phi_m(t)}.
\end{equation}
We reorder the eigenvalues of $\tilde{\Sigma}_t$ in non-decreasing order as
\begin{equation}
    0~<~\lambda_{(1)}~\le~\lambda_{(2)}~\le~\cdots~\le~\lambda_{(2N)}.
\end{equation}
As with $\lambda_m$ above, we omit the explicit time dependence of $\lambda_{(m)}$ for notational brevity. The reordered terms $\varphi_{(m)}(t)$ and $\phi_{(m)}(t)$ associated with the ordered eigenvalues $\lambda_{(m)}$ are defined by
\begin{equation}
    \varphi_{(m)}(t)~\equiv~\lambda_{(m)}+\lambda_{(m)}^{-1}-2
\end{equation}
and
\begin{equation}
    \phi_{(m)}(t)~\equiv~\lambda_{(m)}-\ln\lambda_{(m)}-1.
\end{equation}
This reordering leaves the sums $\sum_m\varphi_{(m)}(t)=\sum_m\varphi_m(t)$ and $\sum_m\phi_{(m)}(t)=\sum_m\phi_m(t)=\Phi_t$.

In the following, we present in detail the upper bound on the relaxation rate of the deformation channel,
\begin{equation}
r_{\Phi}(t)~\le~\left[1+4\left(\nu^{ss}_{\max}\right)^2\right]\xi_{\max}.
\end{equation}
The derivation proceeds in three steps: (i) we establish a multiplicative pairing bound on the ordered eigenvalues $\lambda_{(m)}$; (ii) we convert it into the additive pairing bound on the reordered terms $\varphi_{(m)}(t)$ and $\phi_{(m)}(t)$; and (iii) We assemble the results to obtain an upper bound on $r_{\Phi}(t)$ and discuss it.

{\it The multiplicative pairing bound:} We first establish the multiplicative pairing bound, which pairs the $m$-th smallest eigenvalue with the $m$-th largest one,
\begin{equation}
    \lambda_{(m)}\,\lambda_{(2N+1-m)}~\ge~\frac{1}{4(\nu_{\max}^{ss})^{2}},
\end{equation}
where $m=1,\dots,2N$, and $\nu_{\max}^{ss}$ is the largest symplectic eigenvalue of $\Sigma_{ss}$. Owing to the symmetry of the pairing, one may equivalently restrict attention to $m=1,\dots,N$.

Let $S_{ss}$ be a symplectic matrix that brings $\Sigma_{ss}$ to its Williamson normal form~\cite{Adesso.PRA.04},
\begin{equation}
    S_{ss}\Sigma_{ss}S_{ss}^{T}~=~\bigoplus_{k=1}^{N}\nu_{k}^{ss}\,\mathbb{I}_{2}~\le~\nu_{\max}^{ss}\,\mathbb{I},
\end{equation}
where $\mathbb{I}_{2}$ is the $2\times 2$ identity matrix and $\mathbb{I}$ is the $2N\times 2N$ identity matrix, the inequality following from $\nu_{k}^{ss}\le\nu_{\max}^{ss}$ for all $k$. Define $V_t\equiv S_{ss}\Sigma_t S_{ss}^{T}$. Since $S_{ss}$ is symplectic, it preserves the uncertainty relation in Eq.~\eqref{eq:uncertainty}, so $V_t$ is again a physical covariance matrix satisfying $V_t+i\Omega/2\ge0$ and hence admits a Williamson decomposition~\cite{Williamson.AJM.36}
\begin{equation}
    V_t~=~T_t\,\Delta_t\,T_t^{T}~=~T_t\left[\bigoplus_{k=1}^{N}\nu_{k}(t)\,\mathbb{I}_{2}\right]T_t^{T},
\end{equation}
where $T_t$ is the symplectic matrix diagonalizing $V_t$, and the symplectic eigenvalues satisfy $\nu_{k}(t)\ge1/2$. Since $\Delta_t\ge\mathbb{I}/2$, it follows that
\begin{equation}
    V_t~\ge~\frac{1}{2}\,T_t T_t^{T}~\equiv~\frac{1}{2}\,Q_t .
\end{equation}

We now compare the ordinary eigenvalues of $V_t$ and $Q_t$. Let
\begin{equation}
    0<\chi_1(t)\le \chi_2(t)\le\cdots\le\chi_{2N}(t)
\end{equation}
and
\begin{equation}
    0<q_1(t)\le q_2(t)\le\cdots\le q_{2N}(t)
\end{equation}
denote the eigenvalues of $V_t$ and $Q_t$, respectively, arranged in non-decreasing order. From $V_t\ge Q_t/2$ and Weyl's monotonicity~\cite{bhatia.MA.97},
\begin{equation}
    \chi_m(t)~\ge~\frac{1}{2}\,q_m(t),
\end{equation}
where $m=1,\dots,2N$. The matrix $Q_t=T_tT_t^{T}$ is symmetric and positive definite. Since $T_t$ is symplectic, $T_t^{-1}=\Omega^{-1}T_t^{T}\Omega$, which gives
\begin{equation}
    Q_t^{-1}=T_t^{-T}T_t^{-1}=\Omega^{-1}Q_t\Omega .
\end{equation}
Thus $Q_t^{-1}$ is similar to $Q_t$, so the eigenvalues of $Q_t$ occur in reciprocal pairs~\cite{arvind.95.P},
\begin{equation}
    q_i(t)\,q_{2N+1-i}(t)=1,
\end{equation}
where $i=1,\dots,2N$. Owing to the symmetry of the reciprocal pairing, one may equivalently restrict attention to $i=1,\dots,N$. Combining these relations gives
\begin{equation}\label{eq:chi_pairing}
    \chi_m(t)\,\chi_{2N+1-m}(t)~\ge~\frac{q_m(t)\,q_{2N+1-m}(t)}{4}~=~\frac{1}{4},
\end{equation}
where $m=1,\dots,2N$.

It remains to pass from the ordinary eigenvalues $\chi_m(t)$ of $V_t$ to the generalized eigenvalues $\lambda_{(m)}$ of $(\Sigma_t,\Sigma_{ss})$, where as before we omit the explicit time dependence of $\lambda_{(m)}$. The whitened covariance is defined by $\tilde{\Sigma}_t=\Sigma_{ss}^{-1/2}\Sigma_t\Sigma_{ss}^{-1/2}$. Its ordinary eigenvalue problem is
\begin{equation}
\tilde{\Sigma}_t\bm{v}_m~=~\lambda_m\bm{v}_m.
\end{equation}
Substituting the definition of $\tilde{\Sigma}_t$ and multiplying on the left by $\Sigma_{ss}^{1/2}$ yields $\Sigma_t\Sigma_{ss}^{-1/2}\bm{v}_m=\lambda_m\Sigma_{ss}^{1/2}\bm{v}_m$. Setting $\bm{u}_m=\Sigma_{ss}^{-1/2}\bm{v}_m$, this becomes the generalized eigenvalue problem
\begin{equation}
    \Sigma_t\bm{u}_m~=~\lambda_m\,\Sigma_{ss}\bm{u}_m.
\end{equation}
Hence, the ordinary eigenvalues of $\tilde{\Sigma}_t$ coincide with the generalized eigenvalues of $(\Sigma_t,\Sigma_{ss})$. For a fixed $m$, we write $\lambda$ for $\lambda_{(m)}$ and $\bm{u}$ for the corresponding generalized eigenvector, to avoid notational clutter. Writing $\bm{u}=S_{ss}^{T}\bm{w}$ and using $V_t=S_{ss}\Sigma_tS_{ss}^{T}$ together with $\Delta_{ss}=S_{ss}\Sigma_{ss}S_{ss}^{T}$, the generalized problem takes the form
\begin{equation}
    V_t\bm{w}~=~\lambda\,\Delta_{ss}\bm{w}.
\end{equation}
The generalized eigenvalues of $(V_t,\Delta_{ss})$ are exactly the eigenvalues $\lambda_{(m)}$ of $(\Sigma_t,\Sigma_{ss})$, so that
\begin{equation}
    \frac{\bm{w}^TV_t\bm{w}}{\bm{w}^T\Delta_{ss}\bm{w}}~=~\frac{\bm{u}^T\Sigma_t\bm{u}}{\bm{u}^T\Sigma_{ss}\bm{u}}
    ~=~\lambda.
\end{equation}
By the generalized Courant-Fischer principle~\cite{bhatia.MA.97}, when the generalized eigenvalues of $(V_t,\Delta_{ss})$ are arranged in non-decreasing order, the $m$-th one is exactly the min–max value,
\begin{equation}
    \lambda_{(m)}~=~\min_{\substack{\mathcal{S}\subset\mathbb{R}^{2N}\\ \dim\mathcal{S}=m}}
    \max_{\bm{w}\in\mathcal{S}}\frac{\bm{w}^T V_t \bm{w}}{\bm{w}^T \Delta_{ss}\bm{w}}.
\end{equation}
Here, $\mathcal{S}$ ranges over all $m$-dimensional subspaces of $\mathbb{R}^{2N}$. For a fixed $\mathcal{S}$, the inner maximum is taken over all nonzero vectors $\bm{w}\in\mathcal{S}$ and yields the largest generalized Rayleigh quotient $\bm{w}^T V_t \bm{w}/(\bm{w}^T \Delta_{ss}\bm{w})$ attainable within that subspace. Similarly, the ordinary eigenvalues of $V_t$ admit the standard Courant-Fischer principle,
\begin{equation}
    \chi_m(t)~=~\min_{\substack{\mathcal{S}\subset\mathbb{R}^{2N}\\ \dim\mathcal{S}=m}}\max_{\bm{w}\in\mathcal{S}}\frac{\bm{w}^T V_t \bm{w}}{\bm{w}^T \bm{w}}.
\end{equation}
Since $\Delta_{ss}\le\nu^{ss}_{\max}\mathbb{I}$,
\begin{equation}
    \frac{\bm{w}^T V_t \bm{w}}{\bm{w}^T \Delta_{ss}\bm{w}}~\ge~\frac{1}{\nu_{\max}^{ss}}\frac{\bm{w}^T V_t \bm{w}}{\bm{w}^T \bm{w}}.
\end{equation}
Taking the maximum over all nonzero $\bm{w}\in\mathcal{S}$ on both sides and then the minimum over all $m$-dimensional subspaces $\mathcal{S}$, we obtain
\begin{equation}
    \lambda_{(m)}~\ge~\frac{1}{\nu_{\max}^{ss}}\,\chi_m(t).
\end{equation}
Combining this with Eq.~\eqref{eq:chi_pairing} yields the multiplicative pairing bound
\begin{equation}\label{eq:pairing}
    \lambda_{(m)}\,\lambda_{(2N+1-m)}~\ge~
    \frac{1}{4\left(\nu^{ss}_{\max}\right)^2},
\end{equation}
where $m=1,\dots,2N$. Equality holds for all $m$ if and only if the steady state is symplectically isotropic, $\nu_k^{ss}=\nu_{\max}^{ss}$ for all $k$, and at the considered time $t$ the state $\Sigma_t$ is pure, $\nu_k(t)=1/2$ for all $k$.

{\it The additive pairing bound:} We now establish the additive pairing bound, which pairs the reordered terms $\varphi_{(m)}(t)$ and $\phi_{(m)}(t)$ of the $m$-th smallest eigenvalue with those of the $m$-th largest one,
\begin{equation}
    \begin{split}
      \varphi_{(m)}(t)&+\varphi_{(2N+1-m)}(t)
       \\
      &\quad \le\left[1+4\left(\nu^{ss}_{\max}\right)^2\right] \left[\phi_{(m)}(t)+\phi_{(2N+1-m)}(t)\right],
    \end{split}
\end{equation}
where $m=1,\dots,2N$, and $\nu_{\max}^{ss}$ is the largest symplectic eigenvalue of $\Sigma_{ss}$. Owing to the symmetry of the pairing, one may equivalently restrict attention to $m=1,\dots,N$.

To prove this inequality, set $a = \lambda_{(m)}$, $b = \lambda_{(2N+1-m)}$ and $c = 4(\nu^{ss}_{\max})^2\ge 1$, so that the multiplicative pairing bound reads $ab\ge1/c$. Let
\begin{equation}
    M~=~\sqrt{ab}~\ge~\frac{1}{\sqrt{c}},
    \quad
    F~=~\frac{a+b}{2\sqrt{ab}}~\ge~1,
\end{equation}
where $F\ge1$ follows from the inequality of arithmetic and geometric means, $a+b\ge2\sqrt{ab}$. Then $a+b=2FM$,
\begin{equation}
    \varphi_{(m)}(t)+\varphi_{(2N+1-m)}(t)~=~2F\left(M+\frac{1}{M}\right)-4,
\end{equation}
and
\begin{equation}
    \phi_{(m)}(t)+\phi_{(2N+1-m)}(t)~=~2FM-2\ln M-2
\end{equation}
The desired inequality is therefore equivalent to
\begin{equation}\label{eq:D36}
    F\left(cM-\frac{1}{M}\right)-(1+c)\ln M+1-c~\ge~0.
\end{equation}
Since $M\ge1/\sqrt{c}$ gives $cM-1/M\ge0$ and $F\ge1$, the left-hand side is bounded below by
\begin{equation}
    f(M)~\equiv~cM-\frac{1}{M}-(1+c)\ln M+1-c.
\end{equation}
Its derivative is
\begin{equation}
    f'(M)~=~c\,\frac{(M-1)(M-1/c)}{M^2},
\end{equation}
so on $M\ge1/\sqrt{c}$ the function $f$ decreases on $[1/c,1)$ and increases on $(1,\infty)$, attaining its minimum at $M=1$ with $f(1)=0$. Hence $f(M)\ge0$, which proves the inequality. Equality in Eq.~\eqref{eq:D36} requires $M=1$ and $(c-1)(F-1)=0$. Thus, for $c>1$, equality implies $F=1$, hence $a=b=1$, and therefore $\lambda_{(m)}=\lambda_{(2N+1-m)}=1$. For $c=1$, equality holds whenever $ab=1$; in this case $a=b$ is not required, and consequently $\lambda_{(m)}\lambda_{(2N+1-m)}=1$. This completes the proof of the additive pairing bound,
\begin{equation}\label{eq:D39}
    \begin{split}
      \varphi_{(m)}(t)&+\varphi_{(2N+1-m)}(t)
       \\
      &\quad \le\left[1+4\left(\nu^{ss}_{\max}\right)^2\right] \left[\phi_{(m)}(t)+\phi_{(2N+1-m)}(t)\right],
    \end{split}
\end{equation}
where $m=1,\dots,2N$. Equality holds in either of the following cases: (i) $\lambda_{(m)}=\lambda_{(2N+1-m)}=1$, which corresponds to $\tilde{\Sigma}_t=\mathbb{I}$; or (ii) $\Sigma_{ss}=\mathbb{I}/2$ and $\lambda_{(m)}\lambda_{(2N+1-m)}=1$.

{\it Assembling the bound:} We now sum the additive pairing bound over $m=1,\dots,N$, which through the pairing covers all $2N$ indices,
\begin{equation}
    \sum_{m}\varphi_m(t)~\le~\left[1+4\left(\nu^{ss}_{\max}\right)^2\right]\sum_{m}\phi_m(t).
\end{equation}
Therefore, we obtain
\begin{equation}
    r_{\Phi}~\le~\xi_{\max}\frac{\sum_m \varphi_m}{\sum_m \phi_m}~\le~ \left[1+4\left(\nu^{ss}_{\max}\right)^2\right]\xi_{\max}.
\end{equation}
Equality in the first inequality requires all $\bm{v}_m$ with $\varphi_m(t)>0$ to lie in the eigenspace of $\tilde{D}$ associated with $\xi_{\max}$. Equality in the second inequality is governed by the conditions stated below Eq.~\eqref{eq:D39}. As in the discussion of the lower bound in Eq.~\eqref{app:rPhi_lowwer}, whenever the state is away from the steady state, the inequality in Eq.~\eqref{eq:rPhi_bound} is loose.

\section{Derivation details for Example III}\label{app:ExampleIII_details}
\renewcommand{\theequation}{E\arabic{equation}}
\setcounter{equation}{0}
\renewcommand{\thefigure}{E\arabic{figure}}
\setcounter{figure}{0}

For the state in Eq.~\eqref{eq:ex3_state}, the operators act from right to left, so the two-mode squeezing is applied first, the single-mode squeezing of the two modes next, and the displacements last. The two-mode squeezing operator is
\begin{equation}
\mathcal{S}_{12}(\zeta_{12})=\exp(\zeta_{12}^*\hat{a}_1\hat{a}_2-\zeta_{12}\hat{a}_1^\dagger\hat{a}_2^\dagger),
\end{equation}
with complex parameter $\zeta_{12}=|\zeta_{12}|e^{i\theta_{12}}$, and $\mathcal{S}_{12}(\cdot)=\mathcal{S}_{21}(\cdot)$ since $\hat{a}_1$ and $\hat{a}_2$ commute. The single-mode squeezing operator of the $k$-th mode is
\begin{equation}
\mathcal{S}_k(\zeta_k)=\exp\left[\frac{\zeta_k^*\hat{a}_k^2-\zeta_k(\hat{a}_k^\dagger)^2}{2}\right],
\end{equation}
with $\zeta_k=|\zeta_k|e^{i\theta_k}$, and the displacement operator of the $k$-th mode is
\begin{equation}
\mathcal{U}_k(\alpha_k)=\exp(\alpha_k\hat{a}_k^\dagger-\alpha_k^*\hat{a}_k),
\end{equation}
with complex amplitude $\alpha_k\in\mathbb{C}$. For this Gaussian state, the first-order moment and the covariance matrix read
\begin{equation}\label{eq:ex3_mu0}
    \bm{\mu}_0~=~\sqrt{2}\left[\mathrm{Re}(\alpha_1),\mathrm{Im}(\alpha_1),\mathrm{Re}(\alpha_2),\mathrm{Im}(\alpha_2)\right]^T
\end{equation}
and
\begin{equation}\label{eq:ex3_Sigma0}
    \Sigma_0~=~\frac{1}{2}\begin{bmatrix}\cosh 2|\zeta_{12}|\,\mathcal{V}_1\mathcal{V}_1^T&-\sinh 2|\zeta_{12}|\,\mathcal{V}_1\mathcal{Z}\mathcal{V}_2^T \\
    -\sinh 2|\zeta_{12}|\,\mathcal{V}_2\mathcal{Z}\mathcal{V}_1^T&\cosh 2|\zeta_{12}|\,\mathcal{V}_2\mathcal{V}_2^T\end{bmatrix},
\end{equation}
where $\mathcal{V}_k$, given by
\begin{equation}\label{eq:ex3_V}
\mathcal{V}_k~=~R^T\left(\frac{\theta_k}{2}\right)\begin{bmatrix}e^{-|\zeta_k|}&0\\0&e^{|\zeta_k|}\end{bmatrix}R\left(\frac{\theta_k}{2}\right),
\end{equation}
is the symplectic matrix of the squeezing operator $\mathcal{S}_k(\zeta_k)$. Here, $\mathcal{Z}\equiv\mathcal{Z}(\theta_{12})$ with $\mathcal{Z}(\theta)= R^T(\theta/2)\,\sigma_z\,R(\theta/2)$, $\sigma_z$ is the Pauli-$z$ matrix, and $R(\cdot)=\cos(\cdot)\,\mathbb{I}_2+\sin(\cdot)\,\Omega_2$ is the rotation matrix. A direct calculation gives
\begin{equation}
\frac{1}{2}\mathcal{V}_k\mathcal{V}_k^T=\frac{1}{2}\left[ \cosh 2|\zeta_k|\,\mathbb{I}_2-\sinh 2|\zeta_k|\,\mathcal{Z}(\theta_k) \right],
\end{equation}
which is the covariance of the single-mode squeezed vacuum of mode $k$.

To obtain closed-form solutions of the moment equations in Eqs.~\eqref{eq:ex3_mu} and~\eqref{eq:ex3_sol} and to expose the structure of $O_t$, we introduce the normal-mode quadratures
\begin{equation}\label{eq:ex3_coords}
\hat{x}_\pm~=~\frac{\hat{x}_1\pm\hat{x}_2}{\sqrt{2}},\qquad
\hat{p}_\pm~=~\frac{\hat{p}_1\pm\hat{p}_2}{\sqrt{2}},
\end{equation}
which correspond to the orthogonal transformation 
\begin{equation}
    \mathcal{B}~=~\frac{1}{\sqrt{2}}
    \begin{bmatrix}
    \mathbb{I}_2  &\mathbb{I}_2\\ 
    \mathbb{I}_2  &-\mathbb{I}_2
    \end{bmatrix}
\end{equation}
of the quadrature vector, with $\mathcal{B}^T=\mathcal{B}^{-1}=\mathcal{B}$. In this basis, the generator of $O_t = \exp(\Omega G t)$ takes the block-diagonal form $\Omega G=\omega_+\Omega_2\oplus\omega_-\Omega_2$ with $\omega_\pm\equiv\omega\pm g$, so that $O_t$ is block diagonal as well. Returning to the original mode basis, the same operator reads
\begin{equation}\label{eq:ex3_O}
    \begin{aligned}
        O_t~&=~\mathcal{B}^T\left[R(\omega_+t)\oplus R(\omega_-t)\right]\mathcal{B} \\
        &=~\begin{bmatrix}\cos(gt)\,R(\omega t)&\sin(gt)\,R(\omega t)\,\Omega_2\\ \sin(gt)\,R(\omega t)\,\Omega_2&\cos(gt)\,R(\omega t)\end{bmatrix}.
    \end{aligned}
\end{equation}


\begin{thebibliography}{68}%
\makeatletter
\providecommand \@ifxundefined [1]{%
 \@ifx{#1\undefined}
}%
\providecommand \@ifnum [1]{%
 \ifnum #1\expandafter \@firstoftwo
 \else \expandafter \@secondoftwo
 \fi
}%
\providecommand \@ifx [1]{%
 \ifx #1\expandafter \@firstoftwo
 \else \expandafter \@secondoftwo
 \fi
}%
\providecommand \natexlab [1]{#1}%
\providecommand \enquote  [1]{``#1''}%
\providecommand \bibnamefont  [1]{#1}%
\providecommand \bibfnamefont [1]{#1}%
\providecommand \citenamefont [1]{#1}%
\providecommand \href@noop [0]{\@secondoftwo}%
\providecommand \href [0]{\begingroup \@sanitize@url \@href}%
\providecommand \@href[1]{\@@startlink{#1}\@@href}%
\providecommand \@@href[1]{\endgroup#1\@@endlink}%
\providecommand \@sanitize@url [0]{\catcode `\\12\catcode `\$12\catcode
  `\&12\catcode `\#12\catcode `\^12\catcode `\_12\catcode `\%12\relax}%
\providecommand \@@startlink[1]{}%
\providecommand \@@endlink[0]{}%
\providecommand \url  [0]{\begingroup\@sanitize@url \@url }%
\providecommand \@url [1]{\endgroup\@href {#1}{\urlprefix }}%
\providecommand \urlprefix  [0]{URL }%
\providecommand \Eprint [0]{\href }%
\providecommand \doibase [0]{http://dx.doi.org/}%
\providecommand \selectlanguage [0]{\@gobble}%
\providecommand \bibinfo  [0]{\@secondoftwo}%
\providecommand \bibfield  [0]{\@secondoftwo}%
\providecommand \translation [1]{[#1]}%
\providecommand \BibitemOpen [0]{}%
\providecommand \bibitemStop [0]{}%
\providecommand \bibitemNoStop [0]{.\EOS\space}%
\providecommand \EOS [0]{\spacefactor3000\relax}%
\providecommand \BibitemShut  [1]{\csname bibitem#1\endcsname}%
\let\auto@bib@innerbib\@empty
\bibitem [{\citenamefont {Weedbrook}\ \emph {et~al.}(2012)\citenamefont
  {Weedbrook}, \citenamefont {Pirandola}, \citenamefont
  {Garc{\'i}a-Patr{\'o}n}, \citenamefont {Cerf}, \citenamefont {Ralph},
  \citenamefont {Shapiro},\ and\ \citenamefont {Lloyd}}]{Weedbrook.RMP.12}%
  \BibitemOpen
  \bibfield  {author} {\bibinfo {author} {\bibfnamefont {Christian}\
  \bibnamefont {Weedbrook}}, \bibinfo {author} {\bibfnamefont {Stefano}\
  \bibnamefont {Pirandola}}, \bibinfo {author} {\bibfnamefont {Ra{\'u}l}\
  \bibnamefont {Garc{\'i}a-Patr{\'o}n}}, \bibinfo {author} {\bibfnamefont
  {Nicolas~J.}\ \bibnamefont {Cerf}}, \bibinfo {author} {\bibfnamefont
  {Timothy~C.}\ \bibnamefont {Ralph}}, \bibinfo {author} {\bibfnamefont
  {Jeffrey~H.}\ \bibnamefont {Shapiro}}, \ and\ \bibinfo {author}
  {\bibfnamefont {Seth}\ \bibnamefont {Lloyd}},\ }\bibfield  {title} {\enquote
  {\bibinfo {title} {Gaussian quantum information},}\ }\href {\doibase
  10.1103/RevModPhys.84.621} {\bibfield  {journal} {\bibinfo  {journal} {Rev.
  Mod. Phys.}\ }\textbf {\bibinfo {volume} {84}},\ \bibinfo {pages} {621--669}
  (\bibinfo {year} {2012})}\BibitemShut {NoStop}%
\bibitem [{\citenamefont {Braunstein}\ and\ \citenamefont {van
  Loock}(2005)}]{Braunstein.RMP.05}%
  \BibitemOpen
  \bibfield  {author} {\bibinfo {author} {\bibfnamefont {Samuel~L.}\
  \bibnamefont {Braunstein}}\ and\ \bibinfo {author} {\bibfnamefont {Peter}\
  \bibnamefont {van Loock}},\ }\bibfield  {title} {\enquote {\bibinfo {title}
  {Quantum information with continuous variables},}\ }\href {\doibase
  10.1103/RevModPhys.77.513} {\bibfield  {journal} {\bibinfo  {journal} {Rev.
  Mod. Phys.}\ }\textbf {\bibinfo {volume} {77}},\ \bibinfo {pages} {513--577}
  (\bibinfo {year} {2005})}\BibitemShut {NoStop}%
\bibitem [{\citenamefont {Adesso}\ \emph {et~al.}(2014)\citenamefont {Adesso},
  \citenamefont {Ragy},\ and\ \citenamefont {Lee}}]{Adesso.OSID.14}%
  \BibitemOpen
  \bibfield  {author} {\bibinfo {author} {\bibfnamefont {Gerardo}\ \bibnamefont
  {Adesso}}, \bibinfo {author} {\bibfnamefont {Sammy}\ \bibnamefont {Ragy}}, \
  and\ \bibinfo {author} {\bibfnamefont {Antony~R.}\ \bibnamefont {Lee}},\
  }\bibfield  {title} {\enquote {\bibinfo {title} {Continuous variable quantum
  information: Gaussian states and beyond},}\ }\href {\doibase
  10.1142/S1230161214400010} {\bibfield  {journal} {\bibinfo  {journal} {Open
  Systems \& Information Dynamics}\ }\textbf {\bibinfo {volume} {21}},\
  \bibinfo {pages} {1440001} (\bibinfo {year} {2014})}\BibitemShut {NoStop}%
\bibitem [{\citenamefont {Serafini}(2017)}]{Serafini.QCV.17}%
  \BibitemOpen
  \bibfield  {author} {\bibinfo {author} {\bibfnamefont {Alessio}\ \bibnamefont
  {Serafini}},\ }\href@noop {} {\emph {\bibinfo {title} {Quantum Continuous
  Variables: A Primer of Theoretical Methods}}}\ (\bibinfo  {publisher} {CRC
  Press},\ \bibinfo {address} {Boca Raton, FL},\ \bibinfo {year}
  {2017})\BibitemShut {NoStop}%
\bibitem [{\citenamefont {Uola}\ \emph {et~al.}(2020)\citenamefont {Uola},
  \citenamefont {Costa}, \citenamefont {Nguyen},\ and\ \citenamefont
  {G{\"u}hne}}]{Uola.RMP.20}%
  \BibitemOpen
  \bibfield  {author} {\bibinfo {author} {\bibfnamefont {Roope}\ \bibnamefont
  {Uola}}, \bibinfo {author} {\bibfnamefont {Ana C.~S.}\ \bibnamefont {Costa}},
  \bibinfo {author} {\bibfnamefont {H.~Chau}\ \bibnamefont {Nguyen}}, \ and\
  \bibinfo {author} {\bibfnamefont {Otfried}\ \bibnamefont {G{\"u}hne}},\
  }\bibfield  {title} {\enquote {\bibinfo {title} {Quantum steering},}\ }\href
  {\doibase 10.1103/RevModPhys.92.015001} {\bibfield  {journal} {\bibinfo
  {journal} {Rev. Mod. Phys.}\ }\textbf {\bibinfo {volume} {92}},\ \bibinfo
  {pages} {015001} (\bibinfo {year} {2020})}\BibitemShut {NoStop}%
\bibitem [{\citenamefont {Huang}\ \emph {et~al.}(2018)\citenamefont {Huang},
  \citenamefont {Huang}, \citenamefont {Zhang},\ and\ \citenamefont
  {Zeng}}]{Huang.PRA.18}%
  \BibitemOpen
  \bibfield  {author} {\bibinfo {author} {\bibfnamefont {Peng}\ \bibnamefont
  {Huang}}, \bibinfo {author} {\bibfnamefont {Jingzheng}\ \bibnamefont
  {Huang}}, \bibinfo {author} {\bibfnamefont {Zheshen}\ \bibnamefont {Zhang}},
  \ and\ \bibinfo {author} {\bibfnamefont {Guihua}\ \bibnamefont {Zeng}},\
  }\bibfield  {title} {\enquote {\bibinfo {title} {Quantum key distribution
  using basis encoding of gaussian-modulated coherent states},}\ }\href
  {\doibase 10.1103/PhysRevA.97.042311} {\bibfield  {journal} {\bibinfo
  {journal} {Phys. Rev. A}\ }\textbf {\bibinfo {volume} {97}},\ \bibinfo
  {pages} {042311} (\bibinfo {year} {2018})}\BibitemShut {NoStop}%
\bibitem [{\citenamefont {Qi}\ \emph {et~al.}(2018)\citenamefont {Qi},
  \citenamefont {Evans},\ and\ \citenamefont {Grice}}]{Qi.PRA.18}%
  \BibitemOpen
  \bibfield  {author} {\bibinfo {author} {\bibfnamefont {Bing}\ \bibnamefont
  {Qi}}, \bibinfo {author} {\bibfnamefont {Philip~G.}\ \bibnamefont {Evans}}, \
  and\ \bibinfo {author} {\bibfnamefont {Warren~P.}\ \bibnamefont {Grice}},\
  }\bibfield  {title} {\enquote {\bibinfo {title} {Passive state preparation in
  the gaussian-modulated coherent-states quantum key distribution},}\ }\href
  {\doibase 10.1103/PhysRevA.97.012317} {\bibfield  {journal} {\bibinfo
  {journal} {Phys. Rev. A}\ }\textbf {\bibinfo {volume} {97}},\ \bibinfo
  {pages} {012317} (\bibinfo {year} {2018})}\BibitemShut {NoStop}%
\bibitem [{\citenamefont {Hajomer}\ \emph {et~al.}(2024)\citenamefont
  {Hajomer}, \citenamefont {Derkach}, \citenamefont {Filip}, \citenamefont
  {Andersen}, \citenamefont {Usenko},\ and\ \citenamefont
  {Gehring}}]{Hajomer.LSA.24}%
  \BibitemOpen
  \bibfield  {author} {\bibinfo {author} {\bibfnamefont {Adnan A.~E.}\
  \bibnamefont {Hajomer}}, \bibinfo {author} {\bibfnamefont {Ivan}\
  \bibnamefont {Derkach}}, \bibinfo {author} {\bibfnamefont {Radim}\
  \bibnamefont {Filip}}, \bibinfo {author} {\bibfnamefont {Ulrik~L.}\
  \bibnamefont {Andersen}}, \bibinfo {author} {\bibfnamefont {Vladyslav~C.}\
  \bibnamefont {Usenko}}, \ and\ \bibinfo {author} {\bibfnamefont {Tobias}\
  \bibnamefont {Gehring}},\ }\bibfield  {title} {\enquote {\bibinfo {title}
  {Continuous-variable quantum passive optical network},}\ }\href {\doibase
  10.1038/s41377-024-01633-9} {\bibfield  {journal} {\bibinfo  {journal}
  {Light: Science \& Applications}\ }\textbf {\bibinfo {volume} {13}},\
  \bibinfo {pages} {291} (\bibinfo {year} {2024})}\BibitemShut {NoStop}%
\bibitem [{\citenamefont {Pan}\ \emph {et~al.}(2025)\citenamefont {Pan},
  \citenamefont {Bian}, \citenamefont {Li}, \citenamefont {Xu}, \citenamefont
  {Ma}, \citenamefont {Wang}, \citenamefont {Luo}, \citenamefont {Ye},
  \citenamefont {Pi}, \citenamefont {Yang}, \citenamefont {Sun}, \citenamefont
  {Huang}, \citenamefont {Yu}, \citenamefont {Pirandola}, \citenamefont
  {Zhang},\ and\ \citenamefont {Xu}}]{Pan.Optica.25}%
  \BibitemOpen
  \bibfield  {author} {\bibinfo {author} {\bibfnamefont {Yan}\ \bibnamefont
  {Pan}}, \bibinfo {author} {\bibfnamefont {Yiming}\ \bibnamefont {Bian}},
  \bibinfo {author} {\bibfnamefont {Yang}\ \bibnamefont {Li}}, \bibinfo
  {author} {\bibfnamefont {Xuesong}\ \bibnamefont {Xu}}, \bibinfo {author}
  {\bibfnamefont {Li}~\bibnamefont {Ma}}, \bibinfo {author} {\bibfnamefont
  {Heng}\ \bibnamefont {Wang}}, \bibinfo {author} {\bibfnamefont {Yujie}\
  \bibnamefont {Luo}}, \bibinfo {author} {\bibfnamefont {Ting}\ \bibnamefont
  {Ye}}, \bibinfo {author} {\bibfnamefont {Yaodi}\ \bibnamefont {Pi}}, \bibinfo
  {author} {\bibfnamefont {Jie}\ \bibnamefont {Yang}}, \bibinfo {author}
  {\bibfnamefont {Ao}~\bibnamefont {Sun}}, \bibinfo {author} {\bibfnamefont
  {Wei}\ \bibnamefont {Huang}}, \bibinfo {author} {\bibfnamefont {Song}\
  \bibnamefont {Yu}}, \bibinfo {author} {\bibfnamefont {Stefano}\ \bibnamefont
  {Pirandola}}, \bibinfo {author} {\bibfnamefont {Yichen}\ \bibnamefont
  {Zhang}}, \ and\ \bibinfo {author} {\bibfnamefont {Bingjie}\ \bibnamefont
  {Xu}},\ }\bibfield  {title} {\enquote {\bibinfo {title} {High-rate 16-node
  quantum access network based on a passive optical network},}\ }\href
  {\doibase 10.1364/OPTICA.553783} {\bibfield  {journal} {\bibinfo  {journal}
  {Optica}\ }\textbf {\bibinfo {volume} {12}},\ \bibinfo {pages} {953--960}
  (\bibinfo {year} {2025})}\BibitemShut {NoStop}%
\bibitem [{\citenamefont {Navascu{\'e}s}\ \emph {et~al.}(2006)\citenamefont
  {Navascu{\'e}s}, \citenamefont {Grosshans},\ and\ \citenamefont
  {Ac{\'i}n}}]{Navascu.PRL.06}%
  \BibitemOpen
  \bibfield  {author} {\bibinfo {author} {\bibfnamefont {Miguel}\ \bibnamefont
  {Navascu{\'e}s}}, \bibinfo {author} {\bibfnamefont {Fr{\'e}d{\'e}ric}\
  \bibnamefont {Grosshans}}, \ and\ \bibinfo {author} {\bibfnamefont {Antonio}\
  \bibnamefont {Ac{\'i}n}},\ }\bibfield  {title} {\enquote {\bibinfo {title}
  {Optimality of gaussian attacks in continuous-variable quantum
  cryptography},}\ }\href {\doibase 10.1103/PhysRevLett.97.190502} {\bibfield
  {journal} {\bibinfo  {journal} {Phys. Rev. Lett.}\ }\textbf {\bibinfo
  {volume} {97}},\ \bibinfo {pages} {190502} (\bibinfo {year}
  {2006})}\BibitemShut {NoStop}%
\bibitem [{\citenamefont {Zhan}\ \emph {et~al.}(2026)\citenamefont {Zhan},
  \citenamefont {Li}, \citenamefont {Huang}, \citenamefont {Chen},
  \citenamefont {Han}, \citenamefont {Wu}, \citenamefont {Fang}, \citenamefont
  {Yin}, \citenamefont {Zhou}, \citenamefont {Fu}, \citenamefont {Ji},
  \citenamefont {Tan}, \citenamefont {Zhou}, \citenamefont {Jiang},
  \citenamefont {Wang}, \citenamefont {Wu}, \citenamefont {Ye}, \citenamefont
  {Miao}, \citenamefont {Qi},\ and\ \citenamefont {Zeng}}]{Zhan.PRL.26}%
  \BibitemOpen
  \bibfield  {author} {\bibinfo {author} {\bibfnamefont {Tianxiang}\
  \bibnamefont {Zhan}}, \bibinfo {author} {\bibfnamefont {Huasheng}\
  \bibnamefont {Li}}, \bibinfo {author} {\bibfnamefont {Peng}\ \bibnamefont
  {Huang}}, \bibinfo {author} {\bibfnamefont {Haoze}\ \bibnamefont {Chen}},
  \bibinfo {author} {\bibfnamefont {Jiaqi}\ \bibnamefont {Han}}, \bibinfo
  {author} {\bibfnamefont {Zijing}\ \bibnamefont {Wu}}, \bibinfo {author}
  {\bibfnamefont {Hao}\ \bibnamefont {Fang}}, \bibinfo {author} {\bibfnamefont
  {Hanwen}\ \bibnamefont {Yin}}, \bibinfo {author} {\bibfnamefont {Zehao}\
  \bibnamefont {Zhou}}, \bibinfo {author} {\bibfnamefont {Huiting}\
  \bibnamefont {Fu}}, \bibinfo {author} {\bibfnamefont {Feiyu}\ \bibnamefont
  {Ji}}, \bibinfo {author} {\bibfnamefont {Piao}\ \bibnamefont {Tan}}, \bibinfo
  {author} {\bibfnamefont {Yingming}\ \bibnamefont {Zhou}}, \bibinfo {author}
  {\bibfnamefont {Xueqin}\ \bibnamefont {Jiang}}, \bibinfo {author}
  {\bibfnamefont {Tao}\ \bibnamefont {Wang}}, \bibinfo {author} {\bibfnamefont
  {Jincai}\ \bibnamefont {Wu}}, \bibinfo {author} {\bibfnamefont {Cheng}\
  \bibnamefont {Ye}}, \bibinfo {author} {\bibfnamefont {Yajun}\ \bibnamefont
  {Miao}}, \bibinfo {author} {\bibfnamefont {Wei}\ \bibnamefont {Qi}}, \ and\
  \bibinfo {author} {\bibfnamefont {Guihua}\ \bibnamefont {Zeng}},\ }\bibfield
  {title} {\enquote {\bibinfo {title} {Long-distance free-space quantum key
  distribution with continuous variables},}\ }\href {\doibase
  10.1103/hvhx-pdrn} {\bibfield  {journal} {\bibinfo  {journal} {Phys. Rev.
  Lett.}\ }\textbf {\bibinfo {volume} {136}},\ \bibinfo {pages} {100801}
  (\bibinfo {year} {2026})}\BibitemShut {NoStop}%
\bibitem [{\citenamefont {Huang}\ \emph {et~al.}(2021)\citenamefont {Huang},
  \citenamefont {Shen}, \citenamefont {Wang}, \citenamefont {Chen},
  \citenamefont {Xu}, \citenamefont {Yu},\ and\ \citenamefont
  {Guo}}]{Huang.PRApplied.21}%
  \BibitemOpen
  \bibfield  {author} {\bibinfo {author} {\bibfnamefont {Yundi}\ \bibnamefont
  {Huang}}, \bibinfo {author} {\bibfnamefont {Tao}\ \bibnamefont {Shen}},
  \bibinfo {author} {\bibfnamefont {Xiangyu}\ \bibnamefont {Wang}}, \bibinfo
  {author} {\bibfnamefont {Ziyang}\ \bibnamefont {Chen}}, \bibinfo {author}
  {\bibfnamefont {Bingjie}\ \bibnamefont {Xu}}, \bibinfo {author}
  {\bibfnamefont {Song}\ \bibnamefont {Yu}}, \ and\ \bibinfo {author}
  {\bibfnamefont {Hong}\ \bibnamefont {Guo}},\ }\bibfield  {title} {\enquote
  {\bibinfo {title} {Realizing a downstream-access network using
  continuous-variable quantum key distribution},}\ }\href {\doibase
  10.1103/PhysRevApplied.16.064051} {\bibfield  {journal} {\bibinfo  {journal}
  {Phys. Rev. Appl.}\ }\textbf {\bibinfo {volume} {16}},\ \bibinfo {pages}
  {064051} (\bibinfo {year} {2021})}\BibitemShut {NoStop}%
\bibitem [{\citenamefont {Grosshans}\ and\ \citenamefont
  {Grangier}(2002)}]{Grosshans.PRL.02}%
  \BibitemOpen
  \bibfield  {author} {\bibinfo {author} {\bibfnamefont {Fr{\'e}d{\'e}ric}\
  \bibnamefont {Grosshans}}\ and\ \bibinfo {author} {\bibfnamefont {Philippe}\
  \bibnamefont {Grangier}},\ }\bibfield  {title} {\enquote {\bibinfo {title}
  {Continuous variable quantum cryptography using coherent states},}\ }\href
  {\doibase 10.1103/PhysRevLett.88.057902} {\bibfield  {journal} {\bibinfo
  {journal} {Phys. Rev. Lett.}\ }\textbf {\bibinfo {volume} {88}},\ \bibinfo
  {pages} {057902} (\bibinfo {year} {2002})}\BibitemShut {NoStop}%
\bibitem [{\citenamefont {Weedbrook}\ \emph {et~al.}(2004)\citenamefont
  {Weedbrook}, \citenamefont {Lance}, \citenamefont {Bowen}, \citenamefont
  {Symul}, \citenamefont {Ralph},\ and\ \citenamefont
  {Lam}}]{Weedbrook.PRL.04}%
  \BibitemOpen
  \bibfield  {author} {\bibinfo {author} {\bibfnamefont {Christian}\
  \bibnamefont {Weedbrook}}, \bibinfo {author} {\bibfnamefont {Andrew~M.}\
  \bibnamefont {Lance}}, \bibinfo {author} {\bibfnamefont {Warwick~P.}\
  \bibnamefont {Bowen}}, \bibinfo {author} {\bibfnamefont {Thomas}\
  \bibnamefont {Symul}}, \bibinfo {author} {\bibfnamefont {Timothy~C.}\
  \bibnamefont {Ralph}}, \ and\ \bibinfo {author} {\bibfnamefont {Ping~Koy}\
  \bibnamefont {Lam}},\ }\bibfield  {title} {\enquote {\bibinfo {title}
  {Quantum cryptography without switching},}\ }\href {\doibase
  10.1103/PhysRevLett.93.170504} {\bibfield  {journal} {\bibinfo  {journal}
  {Phys. Rev. Lett.}\ }\textbf {\bibinfo {volume} {93}},\ \bibinfo {pages}
  {170504} (\bibinfo {year} {2004})}\BibitemShut {NoStop}%
\bibitem [{\citenamefont {Gehring}\ \emph {et~al.}(2015)\citenamefont
  {Gehring}, \citenamefont {H{\"a}ndchen}, \citenamefont {Duhme}, \citenamefont
  {Furrer}, \citenamefont {Franz}, \citenamefont {Pacher}, \citenamefont
  {Werner},\ and\ \citenamefont {Schnabel}}]{Gehring.NC.15}%
  \BibitemOpen
  \bibfield  {author} {\bibinfo {author} {\bibfnamefont {Tobias}\ \bibnamefont
  {Gehring}}, \bibinfo {author} {\bibfnamefont {Vitus}\ \bibnamefont
  {H{\"a}ndchen}}, \bibinfo {author} {\bibfnamefont {J{\"o}rg}\ \bibnamefont
  {Duhme}}, \bibinfo {author} {\bibfnamefont {Fabian}\ \bibnamefont {Furrer}},
  \bibinfo {author} {\bibfnamefont {Torsten}\ \bibnamefont {Franz}}, \bibinfo
  {author} {\bibfnamefont {Christoph}\ \bibnamefont {Pacher}}, \bibinfo
  {author} {\bibfnamefont {Reinhard~F.}\ \bibnamefont {Werner}}, \ and\
  \bibinfo {author} {\bibfnamefont {Roman}\ \bibnamefont {Schnabel}},\
  }\bibfield  {title} {\enquote {\bibinfo {title} {Implementation of
  continuous-variable quantum key distribution with composable and
  one-sided-device-independent security against coherent attacks},}\ }\href
  {\doibase 10.1038/ncomms9795} {\bibfield  {journal} {\bibinfo  {journal}
  {Nature Communications}\ }\textbf {\bibinfo {volume} {6}},\ \bibinfo {pages}
  {8795} (\bibinfo {year} {2015})}\BibitemShut {NoStop}%
\bibitem [{\citenamefont {Walk}\ \emph {et~al.}(2016)\citenamefont {Walk},
  \citenamefont {Hosseini}, \citenamefont {Geng}, \citenamefont {Thearle},
  \citenamefont {Haw}, \citenamefont {Armstrong}, \citenamefont {Assad},
  \citenamefont {Janousek}, \citenamefont {Ralph}, \citenamefont {Symul},
  \citenamefont {Wiseman},\ and\ \citenamefont {Lam}}]{Walk.Optica.16}%
  \BibitemOpen
  \bibfield  {author} {\bibinfo {author} {\bibfnamefont {Nathan}\ \bibnamefont
  {Walk}}, \bibinfo {author} {\bibfnamefont {Sara}\ \bibnamefont {Hosseini}},
  \bibinfo {author} {\bibfnamefont {Jiao}\ \bibnamefont {Geng}}, \bibinfo
  {author} {\bibfnamefont {Oliver}\ \bibnamefont {Thearle}}, \bibinfo {author}
  {\bibfnamefont {Jing~Yan}\ \bibnamefont {Haw}}, \bibinfo {author}
  {\bibfnamefont {Seiji}\ \bibnamefont {Armstrong}}, \bibinfo {author}
  {\bibfnamefont {Syed~M.}\ \bibnamefont {Assad}}, \bibinfo {author}
  {\bibfnamefont {Jiri}\ \bibnamefont {Janousek}}, \bibinfo {author}
  {\bibfnamefont {Timothy~C.}\ \bibnamefont {Ralph}}, \bibinfo {author}
  {\bibfnamefont {Thomas}\ \bibnamefont {Symul}}, \bibinfo {author}
  {\bibfnamefont {Howard~M.}\ \bibnamefont {Wiseman}}, \ and\ \bibinfo {author}
  {\bibfnamefont {Ping~Koy}\ \bibnamefont {Lam}},\ }\bibfield  {title}
  {\enquote {\bibinfo {title} {Experimental demonstration of gaussian protocols
  for one-sided device-independent quantum key distribution},}\ }\href
  {\doibase 10.1364/OPTICA.3.000634} {\bibfield  {journal} {\bibinfo  {journal}
  {Optica}\ }\textbf {\bibinfo {volume} {3}},\ \bibinfo {pages} {634--642}
  (\bibinfo {year} {2016})}\BibitemShut {NoStop}%
\bibitem [{\citenamefont {Hajomer}\ \emph {et~al.}(2025)\citenamefont
  {Hajomer}, \citenamefont {Derkach}, \citenamefont {Usenko}, \citenamefont
  {Andersen},\ and\ \citenamefont {Gehring}}]{Hajomer.PRL.25}%
  \BibitemOpen
  \bibfield  {author} {\bibinfo {author} {\bibfnamefont {Adnan A.~E.}\
  \bibnamefont {Hajomer}}, \bibinfo {author} {\bibfnamefont {Ivan}\
  \bibnamefont {Derkach}}, \bibinfo {author} {\bibfnamefont {Vladyslav~C.}\
  \bibnamefont {Usenko}}, \bibinfo {author} {\bibfnamefont {Ulrik~L.}\
  \bibnamefont {Andersen}}, \ and\ \bibinfo {author} {\bibfnamefont {Tobias}\
  \bibnamefont {Gehring}},\ }\bibfield  {title} {\enquote {\bibinfo {title}
  {Coexistence of continuous-variable quantum key distribution and classical
  data over 120 km fiber},}\ }\href {\doibase 10.1103/zy2d-m3ch} {\bibfield
  {journal} {\bibinfo  {journal} {Phys. Rev. Lett.}\ }\textbf {\bibinfo
  {volume} {135}},\ \bibinfo {pages} {170804} (\bibinfo {year}
  {2025})}\BibitemShut {NoStop}%
\bibitem [{\citenamefont {Casacio}\ \emph {et~al.}(2021)\citenamefont
  {Casacio}, \citenamefont {Madsen}, \citenamefont {Terrasson}, \citenamefont
  {Waleed}, \citenamefont {Barnscheidt}, \citenamefont {Hage}, \citenamefont
  {Taylor},\ and\ \citenamefont {Bowen}}]{Madsen.Nature.21}%
  \BibitemOpen
  \bibfield  {author} {\bibinfo {author} {\bibfnamefont {Catxere~A.}\
  \bibnamefont {Casacio}}, \bibinfo {author} {\bibfnamefont {Lars~S.}\
  \bibnamefont {Madsen}}, \bibinfo {author} {\bibfnamefont {Alex}\ \bibnamefont
  {Terrasson}}, \bibinfo {author} {\bibfnamefont {Muhammad}\ \bibnamefont
  {Waleed}}, \bibinfo {author} {\bibfnamefont {Kai}\ \bibnamefont
  {Barnscheidt}}, \bibinfo {author} {\bibfnamefont {Boris}\ \bibnamefont
  {Hage}}, \bibinfo {author} {\bibfnamefont {Michael~A.}\ \bibnamefont
  {Taylor}}, \ and\ \bibinfo {author} {\bibfnamefont {Warwick~P.}\ \bibnamefont
  {Bowen}},\ }\bibfield  {title} {\enquote {\bibinfo {title} {Quantum-enhanced
  nonlinear microscopy},}\ }\href {\doibase 10.1038/s41586-021-03528-w}
  {\bibfield  {journal} {\bibinfo  {journal} {Nature}\ }\textbf {\bibinfo
  {volume} {594}},\ \bibinfo {pages} {201--206} (\bibinfo {year}
  {2021})}\BibitemShut {NoStop}%
\bibitem [{\citenamefont {Jia}\ \emph {et~al.}(2025)\citenamefont {Jia},
  \citenamefont {Zhai}, \citenamefont {Zhu}, \citenamefont {You}, \citenamefont
  {Cao}, \citenamefont {Zhang}, \citenamefont {Zheng}, \citenamefont {Fu},
  \citenamefont {Mao}, \citenamefont {Dai} \emph {et~al.}}]{Jia.Nature.25}%
  \BibitemOpen
  \bibfield  {author} {\bibinfo {author} {\bibfnamefont {Xinyu}\ \bibnamefont
  {Jia}}, \bibinfo {author} {\bibfnamefont {Chonghao}\ \bibnamefont {Zhai}},
  \bibinfo {author} {\bibfnamefont {Xuezhi}\ \bibnamefont {Zhu}}, \bibinfo
  {author} {\bibfnamefont {Chang}\ \bibnamefont {You}}, \bibinfo {author}
  {\bibfnamefont {Yunyun}\ \bibnamefont {Cao}}, \bibinfo {author}
  {\bibfnamefont {Xuguang}\ \bibnamefont {Zhang}}, \bibinfo {author}
  {\bibfnamefont {Yun}\ \bibnamefont {Zheng}}, \bibinfo {author} {\bibfnamefont
  {Zhaorong}\ \bibnamefont {Fu}}, \bibinfo {author} {\bibfnamefont {Jun}\
  \bibnamefont {Mao}}, \bibinfo {author} {\bibfnamefont {Tianxiang}\
  \bibnamefont {Dai}},  \emph {et~al.},\ }\bibfield  {title} {\enquote
  {\bibinfo {title} {Continuous-variable multipartite entanglement in an
  integrated microcomb},}\ }\href {\doibase 10.1038/s41586-025-08602-1}
  {\bibfield  {journal} {\bibinfo  {journal} {Nature}\ }\textbf {\bibinfo
  {volume} {639}},\ \bibinfo {pages} {329--336} (\bibinfo {year}
  {2025})}\BibitemShut {NoStop}%
\bibitem [{\citenamefont {Nielsen}\ \emph {et~al.}(2025)\citenamefont
  {Nielsen}, \citenamefont {Kicinski}, \citenamefont {Arge}, \citenamefont
  {Vijayadharan}, \citenamefont {Foldager}, \citenamefont {Borregaard},
  \citenamefont {Meyer}, \citenamefont {Neergaard-Nielsen}, \citenamefont
  {Gehring},\ and\ \citenamefont {Andersen}}]{Nielsen.npj.25}%
  \BibitemOpen
  \bibfield  {author} {\bibinfo {author} {\bibfnamefont {Jens A.~H.}\
  \bibnamefont {Nielsen}}, \bibinfo {author} {\bibfnamefont {Mateusz~J.}\
  \bibnamefont {Kicinski}}, \bibinfo {author} {\bibfnamefont {Tummas~N.}\
  \bibnamefont {Arge}}, \bibinfo {author} {\bibfnamefont {Kannan}\ \bibnamefont
  {Vijayadharan}}, \bibinfo {author} {\bibfnamefont {Jonathan}\ \bibnamefont
  {Foldager}}, \bibinfo {author} {\bibfnamefont {Johannes}\ \bibnamefont
  {Borregaard}}, \bibinfo {author} {\bibfnamefont {Johannes~Jakob}\
  \bibnamefont {Meyer}}, \bibinfo {author} {\bibfnamefont {Jonas~S.}\
  \bibnamefont {Neergaard-Nielsen}}, \bibinfo {author} {\bibfnamefont {Tobias}\
  \bibnamefont {Gehring}}, \ and\ \bibinfo {author} {\bibfnamefont {Ulrik~L.}\
  \bibnamefont {Andersen}},\ }\bibfield  {title} {\enquote {\bibinfo {title}
  {Variational quantum algorithm for enhanced continuous variable optical phase
  sensing},}\ }\href {\doibase 10.1038/s41534-024-00947-1} {\bibfield
  {journal} {\bibinfo  {journal} {npj Quantum Information}\ }\textbf {\bibinfo
  {volume} {11}},\ \bibinfo {pages} {70} (\bibinfo {year} {2025})}\BibitemShut
  {NoStop}%
\bibitem [{\citenamefont {Selim}\ \emph {et~al.}(2025)\citenamefont {Selim},
  \citenamefont {Ehrhardt}, \citenamefont {Ding}, \citenamefont {Dinani},
  \citenamefont {Zhong}, \citenamefont {Perez-Leija}, \citenamefont
  {{\"O}zdemir}, \citenamefont {Heinrich}, \citenamefont {Szameit},
  \citenamefont {Christodoulides},\ and\ \citenamefont
  {Khajavikhan}}]{Mahmoud.Science.25}%
  \BibitemOpen
  \bibfield  {author} {\bibinfo {author} {\bibfnamefont {Mahmoud~A.}\
  \bibnamefont {Selim}}, \bibinfo {author} {\bibfnamefont {Max}\ \bibnamefont
  {Ehrhardt}}, \bibinfo {author} {\bibfnamefont {Yuqiang}\ \bibnamefont
  {Ding}}, \bibinfo {author} {\bibfnamefont {Hediyeh~M.}\ \bibnamefont
  {Dinani}}, \bibinfo {author} {\bibfnamefont {Qi}~\bibnamefont {Zhong}},
  \bibinfo {author} {\bibfnamefont {Armando}\ \bibnamefont {Perez-Leija}},
  \bibinfo {author} {\bibfnamefont {{\c S}ahin~K.}\ \bibnamefont
  {{\"O}zdemir}}, \bibinfo {author} {\bibfnamefont {Matthias}\ \bibnamefont
  {Heinrich}}, \bibinfo {author} {\bibfnamefont {Alexander}\ \bibnamefont
  {Szameit}}, \bibinfo {author} {\bibfnamefont {Demetrios~N.}\ \bibnamefont
  {Christodoulides}}, \ and\ \bibinfo {author} {\bibfnamefont {Mercedeh}\
  \bibnamefont {Khajavikhan}},\ }\bibfield  {title} {\enquote {\bibinfo {title}
  {Selective filtering of photonic quantum entanglement via anti--parity-time
  symmetry},}\ }\href {\doibase 10.1126/science.adu3777} {\bibfield  {journal}
  {\bibinfo  {journal} {Science}\ }\textbf {\bibinfo {volume} {387}},\ \bibinfo
  {pages} {1424--1428} (\bibinfo {year} {2025})}\BibitemShut {NoStop}%
\bibitem [{\citenamefont {Longhi}(2025)}]{Longhi.OptLett.25}%
  \BibitemOpen
  \bibfield  {author} {\bibinfo {author} {\bibfnamefont {Stefano}\ \bibnamefont
  {Longhi}},\ }\bibfield  {title} {\enquote {\bibinfo {title} {Dark-state
  photonic entanglement filters},}\ }\href {\doibase 10.1364/OL.565738}
  {\bibfield  {journal} {\bibinfo  {journal} {Opt. Lett.}\ }\textbf {\bibinfo
  {volume} {50}},\ \bibinfo {pages} {5101--5104} (\bibinfo {year}
  {2025})}\BibitemShut {NoStop}%
\bibitem [{\citenamefont {Millican}\ \emph {et~al.}(2025)\citenamefont
  {Millican}, \citenamefont {Matsos}, \citenamefont {Valahu}, \citenamefont
  {Navickas}, \citenamefont {Bond},\ and\ \citenamefont
  {Tan}}]{Millican.PRL.25}%
  \BibitemOpen
  \bibfield  {author} {\bibinfo {author} {\bibfnamefont {Maverick~J.}\
  \bibnamefont {Millican}}, \bibinfo {author} {\bibfnamefont {Vassili~G.}\
  \bibnamefont {Matsos}}, \bibinfo {author} {\bibfnamefont {Christophe~H.}\
  \bibnamefont {Valahu}}, \bibinfo {author} {\bibfnamefont {Tomas}\
  \bibnamefont {Navickas}}, \bibinfo {author} {\bibfnamefont {Liam~J.}\
  \bibnamefont {Bond}}, \ and\ \bibinfo {author} {\bibfnamefont {Ting~Rei}\
  \bibnamefont {Tan}},\ }\bibfield  {title} {\enquote {\bibinfo {title}
  {Engineering continuous-variable entanglement in mechanical oscillators with
  optimal control},}\ }\href {\doibase 10.1103/2ntn-qh3t} {\bibfield  {journal}
  {\bibinfo  {journal} {Phys. Rev. Lett.}\ }\textbf {\bibinfo {volume} {135}},\
  \bibinfo {pages} {233604} (\bibinfo {year} {2025})}\BibitemShut {NoStop}%
\bibitem [{\citenamefont {Zhu}\ \emph {et~al.}(2018)\citenamefont {Zhu},
  \citenamefont {Zhang}, \citenamefont {Zhuang},\ and\ \citenamefont
  {Liu}}]{Zhu.PRL.18}%
  \BibitemOpen
  \bibfield  {author} {\bibinfo {author} {\bibfnamefont {Han-Jie}\ \bibnamefont
  {Zhu}}, \bibinfo {author} {\bibfnamefont {Guo-Feng}\ \bibnamefont {Zhang}},
  \bibinfo {author} {\bibfnamefont {Lin}\ \bibnamefont {Zhuang}}, \ and\
  \bibinfo {author} {\bibfnamefont {Wu-Ming}\ \bibnamefont {Liu}},\ }\bibfield
  {title} {\enquote {\bibinfo {title} {Universal dissipationless dynamics in
  gaussian continuous-variable open systems},}\ }\href {\doibase
  10.1103/PhysRevLett.121.220403} {\bibfield  {journal} {\bibinfo  {journal}
  {Phys. Rev. Lett.}\ }\textbf {\bibinfo {volume} {121}},\ \bibinfo {pages}
  {220403} (\bibinfo {year} {2018})}\BibitemShut {NoStop}%
\bibitem [{\citenamefont {Goyal}\ and\ \citenamefont
  {Ghosh}(2010)}]{Goyal.PRA.10}%
  \BibitemOpen
  \bibfield  {author} {\bibinfo {author} {\bibfnamefont {Sandeep~K.}\
  \bibnamefont {Goyal}}\ and\ \bibinfo {author} {\bibfnamefont {Sibasish}\
  \bibnamefont {Ghosh}},\ }\bibfield  {title} {\enquote {\bibinfo {title}
  {Quantum-to-classical transition and entanglement sudden death in gaussian
  states under local-heat-bath dynamics},}\ }\href {\doibase
  10.1103/PhysRevA.82.042337} {\bibfield  {journal} {\bibinfo  {journal} {Phys.
  Rev. A}\ }\textbf {\bibinfo {volume} {82}},\ \bibinfo {pages} {042337}
  (\bibinfo {year} {2010})}\BibitemShut {NoStop}%
\bibitem [{\citenamefont {Liu}\ \emph {et~al.}(2024)\citenamefont {Liu},
  \citenamefont {Huang},\ and\ \citenamefont {Ho}}]{Liu.PRL.24}%
  \BibitemOpen
  \bibfield  {author} {\bibinfo {author} {\bibfnamefont {Chang}\ \bibnamefont
  {Liu}}, \bibinfo {author} {\bibfnamefont {Qi~Camm}\ \bibnamefont {Huang}}, \
  and\ \bibinfo {author} {\bibfnamefont {Wen~Wei}\ \bibnamefont {Ho}},\
  }\bibfield  {title} {\enquote {\bibinfo {title} {Deep thermalization in
  gaussian continuous-variable quantum systems},}\ }\href {\doibase
  10.1103/PhysRevLett.133.260401} {\bibfield  {journal} {\bibinfo  {journal}
  {Phys. Rev. Lett.}\ }\textbf {\bibinfo {volume} {133}},\ \bibinfo {pages}
  {260401} (\bibinfo {year} {2024})}\BibitemShut {NoStop}%
\bibitem [{\citenamefont {Spohn}(1978)}]{Spohn.JMP.78}%
  \BibitemOpen
  \bibfield  {author} {\bibinfo {author} {\bibfnamefont {Herbert}\ \bibnamefont
  {Spohn}},\ }\bibfield  {title} {\enquote {\bibinfo {title} {Entropy
  production for quantum dynamical semigroups},}\ }\href {\doibase
  10.1063/1.523789} {\bibfield  {journal} {\bibinfo  {journal} {J. Math.
  Phys.}\ }\textbf {\bibinfo {volume} {19}},\ \bibinfo {pages} {1227--1230}
  (\bibinfo {year} {1978})}\BibitemShut {NoStop}%
\bibitem [{\citenamefont {Landi}\ and\ \citenamefont
  {Paternostro}(2021)}]{Landi.RMP.21}%
  \BibitemOpen
  \bibfield  {author} {\bibinfo {author} {\bibfnamefont {Gabriel~T.}\
  \bibnamefont {Landi}}\ and\ \bibinfo {author} {\bibfnamefont {Mauro}\
  \bibnamefont {Paternostro}},\ }\bibfield  {title} {\enquote {\bibinfo {title}
  {Irreversible entropy production: From classical to quantum},}\ }\href
  {\doibase 10.1103/RevModPhys.93.035008} {\bibfield  {journal} {\bibinfo
  {journal} {Rev. Mod. Phys.}\ }\textbf {\bibinfo {volume} {93}},\ \bibinfo
  {pages} {035008} (\bibinfo {year} {2021})}\BibitemShut {NoStop}%
\bibitem [{\citenamefont {Santos}\ \emph {et~al.}(2017)\citenamefont {Santos},
  \citenamefont {Landi},\ and\ \citenamefont {Paternostro}}]{Santos.PRL.17}%
  \BibitemOpen
  \bibfield  {author} {\bibinfo {author} {\bibfnamefont {Jader~P.}\
  \bibnamefont {Santos}}, \bibinfo {author} {\bibfnamefont {Gabriel~T.}\
  \bibnamefont {Landi}}, \ and\ \bibinfo {author} {\bibfnamefont {Mauro}\
  \bibnamefont {Paternostro}},\ }\bibfield  {title} {\enquote {\bibinfo {title}
  {Wigner entropy production rate},}\ }\href {\doibase
  10.1103/PhysRevLett.118.220601} {\bibfield  {journal} {\bibinfo  {journal}
  {Phys. Rev. Lett.}\ }\textbf {\bibinfo {volume} {118}},\ \bibinfo {pages}
  {220601} (\bibinfo {year} {2017})}\BibitemShut {NoStop}%
\bibitem [{\citenamefont {Malouf}\ \emph {et~al.}(2019)\citenamefont {Malouf},
  \citenamefont {Santos}, \citenamefont {Correa}, \citenamefont {Paternostro},\
  and\ \citenamefont {Landi}}]{malouf.PRA.19}%
  \BibitemOpen
  \bibfield  {author} {\bibinfo {author} {\bibfnamefont {William T.~B.}\
  \bibnamefont {Malouf}}, \bibinfo {author} {\bibfnamefont {Jader~P.}\
  \bibnamefont {Santos}}, \bibinfo {author} {\bibfnamefont {Luis~A.}\
  \bibnamefont {Correa}}, \bibinfo {author} {\bibfnamefont {Mauro}\
  \bibnamefont {Paternostro}}, \ and\ \bibinfo {author} {\bibfnamefont
  {Gabriel~T.}\ \bibnamefont {Landi}},\ }\bibfield  {title} {\enquote {\bibinfo
  {title} {Wigner entropy production and heat transport in linear quantum
  lattices},}\ }\href {\doibase 10.1103/PhysRevA.99.052104} {\bibfield
  {journal} {\bibinfo  {journal} {Phys. Rev. A}\ }\textbf {\bibinfo {volume}
  {99}},\ \bibinfo {pages} {052104} (\bibinfo {year} {2019})}\BibitemShut
  {NoStop}%
\bibitem [{\citenamefont {Belenchia}\ \emph {et~al.}(2020)\citenamefont
  {Belenchia}, \citenamefont {Mancino}, \citenamefont {Landi},\ and\
  \citenamefont {Paternostro}}]{belenchia.npj.20}%
  \BibitemOpen
  \bibfield  {author} {\bibinfo {author} {\bibfnamefont {Alessio}\ \bibnamefont
  {Belenchia}}, \bibinfo {author} {\bibfnamefont {Luca}\ \bibnamefont
  {Mancino}}, \bibinfo {author} {\bibfnamefont {Gabriel~T.}\ \bibnamefont
  {Landi}}, \ and\ \bibinfo {author} {\bibfnamefont {Mauro}\ \bibnamefont
  {Paternostro}},\ }\bibfield  {title} {\enquote {\bibinfo {title} {Entropy
  production in continuously measured gaussian quantum systems},}\ }\href
  {\doibase 10.1038/s41534-020-00334-6} {\bibfield  {journal} {\bibinfo
  {journal} {npj Quantum Information}\ }\textbf {\bibinfo {volume} {6}},\
  \bibinfo {pages} {97} (\bibinfo {year} {2020})}\BibitemShut {NoStop}%
\bibitem [{\citenamefont {Rossi}\ \emph {et~al.}(2020)\citenamefont {Rossi},
  \citenamefont {Mancino}, \citenamefont {Landi}, \citenamefont {Paternostro},
  \citenamefont {Schliesser},\ and\ \citenamefont {Belenchia}}]{rossi.PRL.20}%
  \BibitemOpen
  \bibfield  {author} {\bibinfo {author} {\bibfnamefont {Massimiliano}\
  \bibnamefont {Rossi}}, \bibinfo {author} {\bibfnamefont {Luca}\ \bibnamefont
  {Mancino}}, \bibinfo {author} {\bibfnamefont {Gabriel~T.}\ \bibnamefont
  {Landi}}, \bibinfo {author} {\bibfnamefont {Mauro}\ \bibnamefont
  {Paternostro}}, \bibinfo {author} {\bibfnamefont {Albert}\ \bibnamefont
  {Schliesser}}, \ and\ \bibinfo {author} {\bibfnamefont {Alessio}\
  \bibnamefont {Belenchia}},\ }\bibfield  {title} {\enquote {\bibinfo {title}
  {Experimental assessment of entropy production in a continuously measured
  mechanical resonator},}\ }\href {\doibase 10.1103/PhysRevLett.125.080601}
  {\bibfield  {journal} {\bibinfo  {journal} {Phys. Rev. Lett.}\ }\textbf
  {\bibinfo {volume} {125}},\ \bibinfo {pages} {080601} (\bibinfo {year}
  {2020})}\BibitemShut {NoStop}%
\bibitem [{\citenamefont {Poggi}\ \emph {et~al.}(2021)\citenamefont {Poggi},
  \citenamefont {Campbell},\ and\ \citenamefont {Deffner}}]{Poggi.PRXQ.21}%
  \BibitemOpen
  \bibfield  {author} {\bibinfo {author} {\bibfnamefont {Pablo~M.}\
  \bibnamefont {Poggi}}, \bibinfo {author} {\bibfnamefont {Steve}\ \bibnamefont
  {Campbell}}, \ and\ \bibinfo {author} {\bibfnamefont {Sebastian}\
  \bibnamefont {Deffner}},\ }\bibfield  {title} {\enquote {\bibinfo {title}
  {Diverging quantum speed limits: A herald of classicality},}\ }\href
  {\doibase 10.1103/PRXQuantum.2.040349} {\bibfield  {journal} {\bibinfo
  {journal} {PRX Quantum}\ }\textbf {\bibinfo {volume} {2}},\ \bibinfo {pages}
  {040349} (\bibinfo {year} {2021})}\BibitemShut {NoStop}%
\bibitem [{\citenamefont {Medina}\ \emph {et~al.}(2025)\citenamefont {Medina},
  \citenamefont {Culhane}, \citenamefont {Binder}, \citenamefont {Landi},\ and\
  \citenamefont {Goold}}]{Goold.PRL.25}%
  \BibitemOpen
  \bibfield  {author} {\bibinfo {author} {\bibfnamefont {Ivan}\ \bibnamefont
  {Medina}}, \bibinfo {author} {\bibfnamefont {Ois{\'i}n}\ \bibnamefont
  {Culhane}}, \bibinfo {author} {\bibfnamefont {Felix~C.}\ \bibnamefont
  {Binder}}, \bibinfo {author} {\bibfnamefont {Gabriel~T.}\ \bibnamefont
  {Landi}}, \ and\ \bibinfo {author} {\bibfnamefont {John}\ \bibnamefont
  {Goold}},\ }\bibfield  {title} {\enquote {\bibinfo {title} {Anomalous
  discharging of quantum batteries: The ergotropic mpemba effect},}\ }\href
  {\doibase 10.1103/PhysRevLett.134.220402} {\bibfield  {journal} {\bibinfo
  {journal} {Phys. Rev. Lett.}\ }\textbf {\bibinfo {volume} {134}},\ \bibinfo
  {pages} {220402} (\bibinfo {year} {2025})}\BibitemShut {NoStop}%
\bibitem [{\citenamefont {Rai}\ \emph {et~al.}(2026)\citenamefont {Rai},
  \citenamefont {Facchi},\ and\ \citenamefont {Tamma}}]{Atmadev.26.A}%
  \BibitemOpen
  \bibfield  {author} {\bibinfo {author} {\bibfnamefont {Atmadev}\ \bibnamefont
  {Rai}}, \bibinfo {author} {\bibfnamefont {Paolo}\ \bibnamefont {Facchi}}, \
  and\ \bibinfo {author} {\bibfnamefont {Vincenzo}\ \bibnamefont {Tamma}},\
  }\bibfield  {title} {\enquote {\bibinfo {title} {Geometric bounds on
  multiparameter heisenberg scaling in optical metrology with limited squeezed
  resources},}\ }\href {https://arxiv.org/abs/2607.24657} {\bibfield  {journal}
  {\bibinfo  {journal} {arXiv preprint arXiv:2607.24657}\ } (\bibinfo {year}
  {2026})}\BibitemShut {NoStop}%
\bibitem [{\citenamefont {Breuer}\ and\ \citenamefont
  {Petruccione}(2002)}]{Breuer.02.NULL}%
  \BibitemOpen
  \bibfield  {author} {\bibinfo {author} {\bibfnamefont {Heinz-Peter}\
  \bibnamefont {Breuer}}\ and\ \bibinfo {author} {\bibfnamefont {Francesco}\
  \bibnamefont {Petruccione}},\ }\href@noop {} {\emph {\bibinfo {title} {The
  Theory of Open Quantum Systems}}}\ (\bibinfo  {publisher} {Oxford University
  Press},\ \bibinfo {address} {New York},\ \bibinfo {year} {2002})\BibitemShut
  {NoStop}%
\bibitem [{\citenamefont {Zhao}\ \emph {et~al.}(2026)\citenamefont {Zhao},
  \citenamefont {Liao}, \citenamefont {Mele}, \citenamefont {Chabaud},\ and\
  \citenamefont {Zhuang}}]{Zhao.NC.25}%
  \BibitemOpen
  \bibfield  {author} {\bibinfo {author} {\bibfnamefont {Xiaobin}\ \bibnamefont
  {Zhao}}, \bibinfo {author} {\bibfnamefont {Pengcheng}\ \bibnamefont {Liao}},
  \bibinfo {author} {\bibfnamefont {Francesco~Anna}\ \bibnamefont {Mele}},
  \bibinfo {author} {\bibfnamefont {Ulysse}\ \bibnamefont {Chabaud}}, \ and\
  \bibinfo {author} {\bibfnamefont {Quntao}\ \bibnamefont {Zhuang}},\
  }\bibfield  {title} {\enquote {\bibinfo {title} {Complexity of quantum
  tomography from genuine non-gaussian entanglement},}\ }\href {\doibase
  10.1038/s41467-025-67062-3} {\bibfield  {journal} {\bibinfo  {journal}
  {Nature Communications}\ }\textbf {\bibinfo {volume} {17}},\ \bibinfo {pages}
  {373} (\bibinfo {year} {2026})}\BibitemShut {NoStop}%
\bibitem [{\citenamefont {Mele}\ \emph {et~al.}(2025)\citenamefont {Mele},
  \citenamefont {Mele}, \citenamefont {Bittel}, \citenamefont {Eisert},
  \citenamefont {Giovannetti}, \citenamefont {Lami}, \citenamefont {Leone},\
  and\ \citenamefont {Oliviero}}]{Mele.NP.25}%
  \BibitemOpen
  \bibfield  {author} {\bibinfo {author} {\bibfnamefont {Francesco~A.}\
  \bibnamefont {Mele}}, \bibinfo {author} {\bibfnamefont {Antonio~A.}\
  \bibnamefont {Mele}}, \bibinfo {author} {\bibfnamefont {Lennart}\
  \bibnamefont {Bittel}}, \bibinfo {author} {\bibfnamefont {Jens}\ \bibnamefont
  {Eisert}}, \bibinfo {author} {\bibfnamefont {Vittorio}\ \bibnamefont
  {Giovannetti}}, \bibinfo {author} {\bibfnamefont {Ludovico}\ \bibnamefont
  {Lami}}, \bibinfo {author} {\bibfnamefont {Lorenzo}\ \bibnamefont {Leone}}, \
  and\ \bibinfo {author} {\bibfnamefont {Salvatore F.~E.}\ \bibnamefont
  {Oliviero}},\ }\bibfield  {title} {\enquote {\bibinfo {title} {Learning
  quantum states of continuous-variable systems},}\ }\href {\doibase
  10.1038/s41567-025-03086-2} {\bibfield  {journal} {\bibinfo  {journal}
  {Nature Physics}\ }\textbf {\bibinfo {volume} {21}},\ \bibinfo {pages}
  {2002--2008} (\bibinfo {year} {2025})}\BibitemShut {NoStop}%
\bibitem [{\citenamefont {Feldman}\ \emph {et~al.}(2026)\citenamefont
  {Feldman}, \citenamefont {Volkoff}, \citenamefont {Hong}, \citenamefont
  {Marvinney}, \citenamefont {Holmes}, \citenamefont {Pooser}, \citenamefont
  {Sornborger},\ and\ \citenamefont {Marino}}]{Feldman.PRXQ.26}%
  \BibitemOpen
  \bibfield  {author} {\bibinfo {author} {\bibfnamefont {Matthew~A.}\
  \bibnamefont {Feldman}}, \bibinfo {author} {\bibfnamefont {Tyler}\
  \bibnamefont {Volkoff}}, \bibinfo {author} {\bibfnamefont {Seongjin}\
  \bibnamefont {Hong}}, \bibinfo {author} {\bibfnamefont {Claire~E.}\
  \bibnamefont {Marvinney}}, \bibinfo {author} {\bibfnamefont {Zo{\"e}}\
  \bibnamefont {Holmes}}, \bibinfo {author} {\bibfnamefont {Raphael~C.}\
  \bibnamefont {Pooser}}, \bibinfo {author} {\bibfnamefont {Andrew}\
  \bibnamefont {Sornborger}}, \ and\ \bibinfo {author} {\bibfnamefont
  {Alberto~M.}\ \bibnamefont {Marino}},\ }\bibfield  {title} {\enquote
  {\bibinfo {title} {Variational optical phase learning on a
  continuous-variable quantum compiler},}\ }\href {\doibase 10.1103/7l8z-zn2m}
  {\bibfield  {journal} {\bibinfo  {journal} {PRX Quantum}\ }\textbf {\bibinfo
  {volume} {7}},\ \bibinfo {pages} {010358} (\bibinfo {year}
  {2026})}\BibitemShut {NoStop}%
\bibitem [{\citenamefont {Zhou}\ and\ \citenamefont
  {Chen}(2021)}]{Zhou.PRB.21}%
  \BibitemOpen
  \bibfield  {author} {\bibinfo {author} {\bibfnamefont {Tianci}\ \bibnamefont
  {Zhou}}\ and\ \bibinfo {author} {\bibfnamefont {Xiao}\ \bibnamefont {Chen}},\
  }\bibfield  {title} {\enquote {\bibinfo {title} {Nonunitary entanglement
  dynamics in continuous-variable systems},}\ }\href {\doibase
  10.1103/PhysRevB.104.L180301} {\bibfield  {journal} {\bibinfo  {journal}
  {Phys. Rev. B}\ }\textbf {\bibinfo {volume} {104}},\ \bibinfo {pages}
  {L180301} (\bibinfo {year} {2021})}\BibitemShut {NoStop}%
\bibitem [{\citenamefont {Koga}\ and\ \citenamefont
  {Yamamoto}(2012)}]{Koga.PRA.12}%
  \BibitemOpen
  \bibfield  {author} {\bibinfo {author} {\bibfnamefont {Kei}\ \bibnamefont
  {Koga}}\ and\ \bibinfo {author} {\bibfnamefont {Naoki}\ \bibnamefont
  {Yamamoto}},\ }\bibfield  {title} {\enquote {\bibinfo {title}
  {Dissipation-induced pure gaussian state},}\ }\href {\doibase
  10.1103/PhysRevA.85.022103} {\bibfield  {journal} {\bibinfo  {journal} {Phys.
  Rev. A}\ }\textbf {\bibinfo {volume} {85}},\ \bibinfo {pages} {022103}
  (\bibinfo {year} {2012})}\BibitemShut {NoStop}%
\bibitem [{\citenamefont {Rudnicki}\ and\ \citenamefont
  {Gneiting}(2018)}]{Rudnicki.PRA.18}%
  \BibitemOpen
  \bibfield  {author} {\bibinfo {author} {\bibfnamefont {{\L}ukasz}\
  \bibnamefont {Rudnicki}}\ and\ \bibinfo {author} {\bibfnamefont {Clemens}\
  \bibnamefont {Gneiting}},\ }\bibfield  {title} {\enquote {\bibinfo {title}
  {Stabilizable gaussian states},}\ }\href {\doibase
  10.1103/PhysRevA.98.032120} {\bibfield  {journal} {\bibinfo  {journal} {Phys.
  Rev. A}\ }\textbf {\bibinfo {volume} {98}},\ \bibinfo {pages} {032120}
  (\bibinfo {year} {2018})}\BibitemShut {NoStop}%
\bibitem [{\citenamefont {Linowski}\ \emph {et~al.}(2022)\citenamefont
  {Linowski}, \citenamefont {Teretenkov},\ and\ \citenamefont
  {Rudnicki}}]{Linowski.PRA.22}%
  \BibitemOpen
  \bibfield  {author} {\bibinfo {author} {\bibfnamefont {Tomasz}\ \bibnamefont
  {Linowski}}, \bibinfo {author} {\bibfnamefont {Alexander}\ \bibnamefont
  {Teretenkov}}, \ and\ \bibinfo {author} {\bibfnamefont {{\L}ukasz}\
  \bibnamefont {Rudnicki}},\ }\bibfield  {title} {\enquote {\bibinfo {title}
  {Dissipative evolution of quantum gaussian states},}\ }\href {\doibase
  10.1103/PhysRevA.106.052206} {\bibfield  {journal} {\bibinfo  {journal}
  {Phys. Rev. A}\ }\textbf {\bibinfo {volume} {106}},\ \bibinfo {pages}
  {052206} (\bibinfo {year} {2022})}\BibitemShut {NoStop}%
\bibitem [{\citenamefont {De~Chiara}\ \emph {et~al.}(2018)\citenamefont
  {De~Chiara}, \citenamefont {Landi}, \citenamefont {Hewgill}, \citenamefont
  {Reid}, \citenamefont {Ferraro}, \citenamefont {Roncaglia},\ and\
  \citenamefont {Antezza}}]{Chiara.NJP.18}%
  \BibitemOpen
  \bibfield  {author} {\bibinfo {author} {\bibfnamefont {Gabriele}\
  \bibnamefont {De~Chiara}}, \bibinfo {author} {\bibfnamefont {Gabriel}\
  \bibnamefont {Landi}}, \bibinfo {author} {\bibfnamefont {Adam}\ \bibnamefont
  {Hewgill}}, \bibinfo {author} {\bibfnamefont {Brendan}\ \bibnamefont {Reid}},
  \bibinfo {author} {\bibfnamefont {Alessandro}\ \bibnamefont {Ferraro}},
  \bibinfo {author} {\bibfnamefont {Augusto~J.}\ \bibnamefont {Roncaglia}}, \
  and\ \bibinfo {author} {\bibfnamefont {Mauro}\ \bibnamefont {Antezza}},\
  }\bibfield  {title} {\enquote {\bibinfo {title} {Reconciliation of quantum
  local master equations with thermodynamics},}\ }\href {\doibase
  10.1088/1367-2630/aaecee} {\bibfield  {journal} {\bibinfo  {journal} {New J.
  Phys.}\ }\textbf {\bibinfo {volume} {20}},\ \bibinfo {pages} {113024}
  (\bibinfo {year} {2018})}\BibitemShut {NoStop}%
\bibitem [{\citenamefont {Mancini}\ and\ \citenamefont
  {Wiseman}(2007)}]{Mancini.PRA.07}%
  \BibitemOpen
  \bibfield  {author} {\bibinfo {author} {\bibfnamefont {Stefano}\ \bibnamefont
  {Mancini}}\ and\ \bibinfo {author} {\bibfnamefont {Howard~M.}\ \bibnamefont
  {Wiseman}},\ }\bibfield  {title} {\enquote {\bibinfo {title} {Optimal control
  of entanglement via quantum feedback},}\ }\href {\doibase
  10.1103/PhysRevA.75.012330} {\bibfield  {journal} {\bibinfo  {journal} {Phys.
  Rev. A}\ }\textbf {\bibinfo {volume} {75}},\ \bibinfo {pages} {012330}
  (\bibinfo {year} {2007})}\BibitemShut {NoStop}%
\bibitem [{\citenamefont {Genoni}\ \emph {et~al.}(2016)\citenamefont {Genoni},
  \citenamefont {Lami},\ and\ \citenamefont {Serafini}}]{Genoni.CP.16}%
  \BibitemOpen
  \bibfield  {author} {\bibinfo {author} {\bibfnamefont {Marco~G.}\
  \bibnamefont {Genoni}}, \bibinfo {author} {\bibfnamefont {Ludovico}\
  \bibnamefont {Lami}}, \ and\ \bibinfo {author} {\bibfnamefont {Alessio}\
  \bibnamefont {Serafini}},\ }\bibfield  {title} {\enquote {\bibinfo {title}
  {Conditional and unconditional gaussian quantum dynamics},}\ }\href {\doibase
  10.1080/00107514.2015.1125624} {\bibfield  {journal} {\bibinfo  {journal}
  {Contemporary Physics}\ }\textbf {\bibinfo {volume} {57}},\ \bibinfo {pages}
  {331--349} (\bibinfo {year} {2016})}\BibitemShut {NoStop}%
\bibitem [{\citenamefont {Wigner}(1932)}]{Wigner.PR.32}%
  \BibitemOpen
  \bibfield  {author} {\bibinfo {author} {\bibfnamefont {Eugene}\ \bibnamefont
  {Wigner}},\ }\bibfield  {title} {\enquote {\bibinfo {title} {On the quantum
  correction for thermodynamic equilibrium},}\ }\href {\doibase
  10.1103/PhysRev.40.749} {\bibfield  {journal} {\bibinfo  {journal} {Phys.
  Rev.}\ }\textbf {\bibinfo {volume} {40}},\ \bibinfo {pages} {749--759}
  (\bibinfo {year} {1932})}\BibitemShut {NoStop}%
\bibitem [{\citenamefont {Adesso}\ \emph {et~al.}(2012)\citenamefont {Adesso},
  \citenamefont {Girolami},\ and\ \citenamefont {Serafini}}]{Adesso.PRL.12}%
  \BibitemOpen
  \bibfield  {author} {\bibinfo {author} {\bibfnamefont {Gerardo}\ \bibnamefont
  {Adesso}}, \bibinfo {author} {\bibfnamefont {Davide}\ \bibnamefont
  {Girolami}}, \ and\ \bibinfo {author} {\bibfnamefont {Alessio}\ \bibnamefont
  {Serafini}},\ }\bibfield  {title} {\enquote {\bibinfo {title} {Measuring
  gaussian quantum information and correlations using the r{\'e}nyi entropy of
  order 2},}\ }\href {\doibase 10.1103/PhysRevLett.109.190502} {\bibfield
  {journal} {\bibinfo  {journal} {Phys. Rev. Lett.}\ }\textbf {\bibinfo
  {volume} {109}},\ \bibinfo {pages} {190502} (\bibinfo {year}
  {2012})}\BibitemShut {NoStop}%
\bibitem [{\citenamefont {Nielsen}\ and\ \citenamefont
  {Nock}(2009)}]{Nielsen.SBH.09}%
  \BibitemOpen
  \bibfield  {author} {\bibinfo {author} {\bibfnamefont {Frank}\ \bibnamefont
  {Nielsen}}\ and\ \bibinfo {author} {\bibfnamefont {Richard}\ \bibnamefont
  {Nock}},\ }\enquote {\bibinfo {title} {Clustering multivariate normal
  distributions},}\ in\ \href {\doibase 10.1007/978-3-642-00826-9_7} {\emph
  {\bibinfo {booktitle} {Emerging Trends in Visual Computing: LIX Fall
  Colloquium, ETVC 2008, Palaiseau, France, November 18-20, 2008. Revised
  Invited Papers}}},\ \bibinfo {editor} {edited by\ \bibinfo {editor}
  {\bibfnamefont {Frank}\ \bibnamefont {Nielsen}}}\ (\bibinfo  {publisher}
  {Springer Berlin Heidelberg},\ \bibinfo {address} {Berlin, Heidelberg},\
  \bibinfo {year} {2009})\ pp.\ \bibinfo {pages} {164--174}\BibitemShut
  {NoStop}%
\bibitem [{\citenamefont {Mahalanobis}(2018)}]{Mahalanobis.IndianJS.18}%
  \BibitemOpen
  \bibfield  {author} {\bibinfo {author} {\bibfnamefont {Prasanta~Chandra}\
  \bibnamefont {Mahalanobis}},\ }\bibfield  {title} {\enquote {\bibinfo {title}
  {On the generalized distance in statistics},}\ }\href
  {https://www.jstor.org/stable/48723335} {\bibfield  {journal} {\bibinfo
  {journal} {Sankhy{\=a}: The Indian Journal of Statistics, Series A}\ }\textbf
  {\bibinfo {volume} {80}},\ \bibinfo {pages} {S1--S7} (\bibinfo {year}
  {2018})}\BibitemShut {NoStop}%
\bibitem [{\citenamefont {Itakura}(1968)}]{Itakura.Rep.68}%
  \BibitemOpen
  \bibfield  {author} {\bibinfo {author} {\bibfnamefont {Fumitada}\
  \bibnamefont {Itakura}},\ }\href
  {https://cir.nii.ac.jp/crid/1573950400351247616} {\enquote {\bibinfo {title}
  {Analysis synthesis telephony based on the maximum likelihood method},}\
  }\bibinfo {howpublished} {Reports of the 6th International Congress on
  Acoustics, Tokyo, Japan} (\bibinfo {year} {1968})\BibitemShut {NoStop}%
\bibitem [{\citenamefont {Cichocki}\ \emph {et~al.}(2015)\citenamefont
  {Cichocki}, \citenamefont {Cruces},\ and\ \citenamefont
  {Amari}}]{Cichocki.Entropy.15}%
  \BibitemOpen
  \bibfield  {author} {\bibinfo {author} {\bibfnamefont {Andrzej}\ \bibnamefont
  {Cichocki}}, \bibinfo {author} {\bibfnamefont {Sergio}\ \bibnamefont
  {Cruces}}, \ and\ \bibinfo {author} {\bibfnamefont {Shun-ichi}\ \bibnamefont
  {Amari}},\ }\bibfield  {title} {\enquote {\bibinfo {title} {Log-determinant
  divergences revisited: Alpha-beta and gamma log-det divergences},}\ }\href
  {\doibase 10.3390/e17052988} {\bibfield  {journal} {\bibinfo  {journal}
  {Entropy}\ }\textbf {\bibinfo {volume} {17}},\ \bibinfo {pages} {2988--3034}
  (\bibinfo {year} {2015})}\BibitemShut {NoStop}%
\bibitem [{\citenamefont {Kessy}\ \emph {et~al.}(2018)\citenamefont {Kessy},
  \citenamefont {Lewin},\ and\ \citenamefont {Strimmer}}]{Kessy.TAS.18}%
  \BibitemOpen
  \bibfield  {author} {\bibinfo {author} {\bibfnamefont {Agnan}\ \bibnamefont
  {Kessy}}, \bibinfo {author} {\bibfnamefont {Alex}\ \bibnamefont {Lewin}}, \
  and\ \bibinfo {author} {\bibfnamefont {Korbinian}\ \bibnamefont {Strimmer}},\
  }\bibfield  {title} {\enquote {\bibinfo {title} {Optimal whitening and
  decorrelation},}\ }\href {\doibase 10.1080/00031305.2016.1277159} {\bibfield
  {journal} {\bibinfo  {journal} {The American Statistician}\ }\textbf
  {\bibinfo {volume} {72}},\ \bibinfo {pages} {309--314} (\bibinfo {year}
  {2018})}\BibitemShut {NoStop}%
\bibitem [{\citenamefont {Nagayama}\ \emph {et~al.}(2026)\citenamefont
  {Nagayama}, \citenamefont {Kolchinsky},\ and\ \citenamefont
  {Ito}}]{Ito.26.A}%
  \BibitemOpen
  \bibfield  {author} {\bibinfo {author} {\bibfnamefont {Ryuna}\ \bibnamefont
  {Nagayama}}, \bibinfo {author} {\bibfnamefont {Artemy}\ \bibnamefont
  {Kolchinsky}}, \ and\ \bibinfo {author} {\bibfnamefont {Sosuke}\ \bibnamefont
  {Ito}},\ }\bibfield  {title} {\enquote {\bibinfo {title}
  {Oscillatory-nonnormal decomposition of dissipation in ornstein-uhlenbeck
  processes},}\ }\href {https://arxiv.org/abs/2606.07263} {\bibfield  {journal}
  {\bibinfo  {journal} {arXiv preprint arXiv:2606.07263}\ } (\bibinfo {year}
  {2026})}\BibitemShut {NoStop}%
\bibitem [{\citenamefont {Klein}\ and\ \citenamefont
  {Moeschberger}(2003)}]{klein.B.03}%
  \BibitemOpen
  \bibfield  {author} {\bibinfo {author} {\bibfnamefont {John~P.}\ \bibnamefont
  {Klein}}\ and\ \bibinfo {author} {\bibfnamefont {Melvin~L.}\ \bibnamefont
  {Moeschberger}},\ }\href {\doibase 10.1007/b97377} {\emph {\bibinfo {title}
  {Survival Analysis: Techniques for Censored and Truncated Data}}},\ \bibinfo
  {edition} {2nd}\ ed.,\ Statistics for Biology and Health\ (\bibinfo
  {publisher} {Springer},\ \bibinfo {address} {New York},\ \bibinfo {year}
  {2003})\BibitemShut {NoStop}%
\bibitem [{\citenamefont {Forbes}\ \emph {et~al.}(2011)\citenamefont {Forbes},
  \citenamefont {Evans}, \citenamefont {Hastings},\ and\ \citenamefont
  {Peacock}}]{Forbes.SD.11}%
  \BibitemOpen
  \bibfield  {author} {\bibinfo {author} {\bibfnamefont {Catherine}\
  \bibnamefont {Forbes}}, \bibinfo {author} {\bibfnamefont {Merran}\
  \bibnamefont {Evans}}, \bibinfo {author} {\bibfnamefont {Nicholas}\
  \bibnamefont {Hastings}}, \ and\ \bibinfo {author} {\bibfnamefont {Brian}\
  \bibnamefont {Peacock}},\ }\href@noop {} {\emph {\bibinfo {title}
  {Statistical Distributions}}},\ \bibinfo {edition} {4th}\ ed.\ (\bibinfo
  {publisher} {John Wiley \& Sons},\ \bibinfo {address} {New York},\ \bibinfo
  {year} {2011})\BibitemShut {NoStop}%
\bibitem [{\citenamefont {Falasco}\ and\ \citenamefont
  {Esposito}(2020)}]{Falasco.PRL.20}%
  \BibitemOpen
  \bibfield  {author} {\bibinfo {author} {\bibfnamefont {Gianmaria}\
  \bibnamefont {Falasco}}\ and\ \bibinfo {author} {\bibfnamefont
  {Massimiliano}\ \bibnamefont {Esposito}},\ }\bibfield  {title} {\enquote
  {\bibinfo {title} {Dissipation-time uncertainty relation},}\ }\href {\doibase
  10.1103/PhysRevLett.125.120604} {\bibfield  {journal} {\bibinfo  {journal}
  {Phys. Rev. Lett.}\ }\textbf {\bibinfo {volume} {125}},\ \bibinfo {pages}
  {120604} (\bibinfo {year} {2020})}\BibitemShut {NoStop}%
\bibitem [{\citenamefont {Uhlenbeck}\ and\ \citenamefont
  {Ornstein}(1930)}]{Uhlenbeck.PR.30}%
  \BibitemOpen
  \bibfield  {author} {\bibinfo {author} {\bibfnamefont {G.~E.}\ \bibnamefont
  {Uhlenbeck}}\ and\ \bibinfo {author} {\bibfnamefont {L.~S.}\ \bibnamefont
  {Ornstein}},\ }\bibfield  {title} {\enquote {\bibinfo {title} {On the theory
  of the brownian motion},}\ }\href {\doibase 10.1103/PhysRev.36.823}
  {\bibfield  {journal} {\bibinfo  {journal} {Phys. Rev.}\ }\textbf {\bibinfo
  {volume} {36}},\ \bibinfo {pages} {823--841} (\bibinfo {year}
  {1930})}\BibitemShut {NoStop}%
\bibitem [{\citenamefont {Wang}\ and\ \citenamefont
  {Uhlenbeck}(1945)}]{Uhlenbeck.RMP.45}%
  \BibitemOpen
  \bibfield  {author} {\bibinfo {author} {\bibfnamefont {Ming~Chen}\
  \bibnamefont {Wang}}\ and\ \bibinfo {author} {\bibfnamefont {G.~E.}\
  \bibnamefont {Uhlenbeck}},\ }\bibfield  {title} {\enquote {\bibinfo {title}
  {On the theory of the brownian motion ii},}\ }\href {\doibase
  10.1103/RevModPhys.17.323} {\bibfield  {journal} {\bibinfo  {journal} {Rev.
  Mod. Phys.}\ }\textbf {\bibinfo {volume} {17}},\ \bibinfo {pages} {323--342}
  (\bibinfo {year} {1945})}\BibitemShut {NoStop}%
\bibitem [{\citenamefont {Serafini}\ \emph {et~al.}(2005)\citenamefont
  {Serafini}, \citenamefont {Paris}, \citenamefont {Illuminati},\ and\
  \citenamefont {De~Siena}}]{Serafini.JOB.05}%
  \BibitemOpen
  \bibfield  {author} {\bibinfo {author} {\bibfnamefont {Alessio}\ \bibnamefont
  {Serafini}}, \bibinfo {author} {\bibfnamefont {Matteo G.~A.}\ \bibnamefont
  {Paris}}, \bibinfo {author} {\bibfnamefont {Fabrizio}\ \bibnamefont
  {Illuminati}}, \ and\ \bibinfo {author} {\bibfnamefont {Silvio}\ \bibnamefont
  {De~Siena}},\ }\bibfield  {title} {\enquote {\bibinfo {title} {Quantifying
  decoherence in continuous variable systems},}\ }\href {\doibase
  10.1088/1464-4266/7/4/R01} {\bibfield  {journal} {\bibinfo  {journal}
  {Journal of Optics B: Quantum and Semiclassical Optics}\ }\textbf {\bibinfo
  {volume} {7}},\ \bibinfo {pages} {R19--R36} (\bibinfo {year}
  {2005})}\BibitemShut {NoStop}%
\bibitem [{\citenamefont {Paris}\ \emph {et~al.}(2003)\citenamefont {Paris},
  \citenamefont {Illuminati}, \citenamefont {Serafini},\ and\ \citenamefont
  {De~Siena}}]{Paris.PRA.03}%
  \BibitemOpen
  \bibfield  {author} {\bibinfo {author} {\bibfnamefont {Matteo G.~A.}\
  \bibnamefont {Paris}}, \bibinfo {author} {\bibfnamefont {Fabrizio}\
  \bibnamefont {Illuminati}}, \bibinfo {author} {\bibfnamefont {Alessio}\
  \bibnamefont {Serafini}}, \ and\ \bibinfo {author} {\bibfnamefont {Silvio}\
  \bibnamefont {De~Siena}},\ }\bibfield  {title} {\enquote {\bibinfo {title}
  {Purity of gaussian states: Measurement schemes and time evolution in noisy
  channels},}\ }\href {\doibase 10.1103/PhysRevA.68.012314} {\bibfield
  {journal} {\bibinfo  {journal} {Phys. Rev. A}\ }\textbf {\bibinfo {volume}
  {68}},\ \bibinfo {pages} {012314} (\bibinfo {year} {2003})}\BibitemShut
  {NoStop}%
\bibitem [{\citenamefont {Rivas}\ \emph {et~al.}(2010)\citenamefont {Rivas},
  \citenamefont {Plato}, \citenamefont {Huelga},\ and\ \citenamefont
  {Plenio}}]{Rivas.NJP.10}%
  \BibitemOpen
  \bibfield  {author} {\bibinfo {author} {\bibfnamefont {{\'A}ngel}\
  \bibnamefont {Rivas}}, \bibinfo {author} {\bibfnamefont {A.~Douglas}\
  \bibnamefont {Plato}}, \bibinfo {author} {\bibfnamefont {Susana~F.}\
  \bibnamefont {Huelga}}, \ and\ \bibinfo {author} {\bibfnamefont {Martin~B.}\
  \bibnamefont {Plenio}},\ }\bibfield  {title} {\enquote {\bibinfo {title}
  {Markovian master equations: A critical study},}\ }\href {\doibase
  10.1088/1367-2630/12/11/113032} {\bibfield  {journal} {\bibinfo  {journal}
  {New J. Phys.}\ }\textbf {\bibinfo {volume} {12}},\ \bibinfo {pages} {113032}
  (\bibinfo {year} {2010})}\BibitemShut {NoStop}%
\bibitem [{\citenamefont {Olivares}(2012)}]{Olivares.TEPJST.12}%
  \BibitemOpen
  \bibfield  {author} {\bibinfo {author} {\bibfnamefont {Stefano}\ \bibnamefont
  {Olivares}},\ }\bibfield  {title} {\enquote {\bibinfo {title} {Quantum optics
  in the phase space: A tutorial on gaussian states},}\ }\href {\doibase
  10.1140/epjst/e2012-01532-4} {\bibfield  {journal} {\bibinfo  {journal} {The
  European Physical Journal Special Topics}\ }\textbf {\bibinfo {volume}
  {203}},\ \bibinfo {pages} {3--24} (\bibinfo {year} {2012})}\BibitemShut
  {NoStop}%
\bibitem [{\citenamefont {Horn}\ and\ \citenamefont
  {Johnson}(2012)}]{horn.B.12}%
  \BibitemOpen
  \bibfield  {author} {\bibinfo {author} {\bibfnamefont {Roger~A.}\
  \bibnamefont {Horn}}\ and\ \bibinfo {author} {\bibfnamefont {Charles~R.}\
  \bibnamefont {Johnson}},\ }\href {\doibase 10.1017/CBO9781139020411} {\emph
  {\bibinfo {title} {Matrix Analysis}}},\ \bibinfo {edition} {2nd}\ ed.\
  (\bibinfo  {publisher} {Cambridge University Press},\ \bibinfo {address}
  {Cambridge},\ \bibinfo {year} {2012})\BibitemShut {NoStop}%
\bibitem [{\citenamefont {Adesso}\ \emph {et~al.}(2004)\citenamefont {Adesso},
  \citenamefont {Serafini},\ and\ \citenamefont {Illuminati}}]{Adesso.PRA.04}%
  \BibitemOpen
  \bibfield  {author} {\bibinfo {author} {\bibfnamefont {Gerardo}\ \bibnamefont
  {Adesso}}, \bibinfo {author} {\bibfnamefont {Alessio}\ \bibnamefont
  {Serafini}}, \ and\ \bibinfo {author} {\bibfnamefont {Fabrizio}\ \bibnamefont
  {Illuminati}},\ }\bibfield  {title} {\enquote {\bibinfo {title} {Extremal
  entanglement and mixedness in continuous variable systems},}\ }\href
  {\doibase 10.1103/PhysRevA.70.022318} {\bibfield  {journal} {\bibinfo
  {journal} {Phys. Rev. A}\ }\textbf {\bibinfo {volume} {70}},\ \bibinfo
  {pages} {022318} (\bibinfo {year} {2004})}\BibitemShut {NoStop}%
\bibitem [{\citenamefont {Williamson}(1936)}]{Williamson.AJM.36}%
  \BibitemOpen
  \bibfield  {author} {\bibinfo {author} {\bibfnamefont {John}\ \bibnamefont
  {Williamson}},\ }\bibfield  {title} {\enquote {\bibinfo {title} {On the
  algebraic problem concerning the normal forms of linear dynamical systems},}\
  }\href {\doibase 10.2307/2371062} {\bibfield  {journal} {\bibinfo  {journal}
  {American Journal of Mathematics}\ }\textbf {\bibinfo {volume} {58}},\
  \bibinfo {pages} {141--163} (\bibinfo {year} {1936})}\BibitemShut {NoStop}%
\bibitem [{\citenamefont {Bhatia}(1997)}]{bhatia.MA.97}%
  \BibitemOpen
  \bibfield  {author} {\bibinfo {author} {\bibfnamefont {Rajendra}\
  \bibnamefont {Bhatia}},\ }\href {\doibase 10.1007/978-1-4612-0653-8} {\emph
  {\bibinfo {title} {Matrix Analysis}}},\ \bibinfo {series} {Graduate Texts in
  Mathematics}, Vol.\ \bibinfo {volume} {169}\ (\bibinfo  {publisher}
  {Springer},\ \bibinfo {address} {New York},\ \bibinfo {year}
  {1997})\BibitemShut {NoStop}%
\bibitem [{\citenamefont {Arvind}\ \emph {et~al.}(1995)\citenamefont {Arvind},
  \citenamefont {Dutta}, \citenamefont {Mukunda},\ and\ \citenamefont
  {Simon}}]{arvind.95.P}%
  \BibitemOpen
  \bibfield  {author} {\bibinfo {author} {\bibnamefont {Arvind}}, \bibinfo
  {author} {\bibfnamefont {Biswadeb}\ \bibnamefont {Dutta}}, \bibinfo {author}
  {\bibfnamefont {Narasimhaiengar}\ \bibnamefont {Mukunda}}, \ and\ \bibinfo
  {author} {\bibfnamefont {Rajiah}\ \bibnamefont {Simon}},\ }\bibfield  {title}
  {\enquote {\bibinfo {title} {The real symplectic groups in quantum mechanics
  and optics},}\ }\href {\doibase 10.1007/BF02848172} {\bibfield  {journal}
  {\bibinfo  {journal} {Pramana}\ }\textbf {\bibinfo {volume} {45}},\ \bibinfo
  {pages} {471--497} (\bibinfo {year} {1995})}\BibitemShut {NoStop}%
\end{thebibliography}
%

\end{document}